\documentclass[11pt]{article}
\usepackage{amssymb}
\usepackage{colortbl}
\usepackage{amsfonts,amsmath, longtable}
\usepackage[T1]{fontenc}
\usepackage[utf8]{inputenc}
\usepackage[english]{babel}
\renewcommand{\abstractname}{Abstract}
\renewcommand{\contentsname}{Contents}
\renewcommand{\refname}{References}
\usepackage{cmap}

\usepackage{hyperref}

\newtheorem{theorem}{Theorem}%[section]

        \numberwithin{equation}{section}

\newcommand{\tr}{{\rm tr}}
\newcommand{\ti}[1]{\tilde{#1}}

\newcommand{\mH}{{\mathcal H}}

\newcommand{\mD}{{\mathcal D}}

\newcommand{\om}{\omega}
\newcommand{\vth}{\vartheta}

\newcommand{\Mat}{ {\rm Mat}(N,\mathbb C) }

\newcommand{\mC}{\mathbb C}
\newcommand{\mZ}{\mathbb Z}

\renewcommand{\b}{\mathbf}

\newtheorem{predl}{Proposition}[section]
\newtheorem{lemma}{Lemma}[section]

\newenvironment{proof}{\par\noindent{\bf Proof.}}{\hfill$\scriptstyle\blacksquare$}
\def\beq{\begin{equation}}
\def\eq{\end{equation}}
\def\p{\partial}

\def\res{\mathop{\hbox{Res}}\limits}

\makeatletter
\renewcommand*\l@subsection{\@dottedtocline{2}{1.5em}{3em}}
\makeatother

\begin{document}
\selectlanguage{english}
\fontencoding{T1}\selectfont
\renewcommand{\abstractname}{Abstract}
\renewcommand{\contentsname}{Contents}
\renewcommand{\refname}{References}

\setcounter{page}{1}

\begin{center}
\vspace{0mm}

{\Large{\bf Classical integrability of the Koroteev--Shakirov system}}

\vspace{3mm}

{\Large{\bf with elliptic dependence on momenta and}}

\vspace{3mm}

{\Large{\bf trigonometric or rational dependence on coordinates}}

\vspace{12mm}

{\Large {Andrei Zotov}}

\vspace{8mm}

{\em Steklov Mathematical Institute of the Russian Academy of Sciences,\\
8 Gubkina St., Moscow 119991, Russia}

%{\em ITEP, National Research Centre ``Kurchatov Institute'', Moscow 123182, Russia}

%{\em Institute for Theoretical and Mathematical Physics, Moscow State University, Moscow 119991, Russia}

{\small\rm {E-mail: zotov@mi-ras.ru}}
\end{center}

\vspace{0mm}

\begin{abstract}
We prove classical integrability of the Koroteev--Shakirov many-body system
with elliptic dependence on momenta and rational or trigonometric dependence
on the coordinates. The generating functions of Hamiltonians are represented
as ratios of determinants of matrices whose entries are theta functions
and their derivatives. We establish Poisson commutativity of these generating functions
for an arbitrary number of particles. The proof is based on constructing a function
with analytic properties that yield identities
for polynomials with theta-functional coefficients.
It is constructed explicitly in terms of the elliptic Kronecker function.
\end{abstract}

\bigskip

{\small{ \tableofcontents }}

\bigskip

%\newpage
%%%%%%%%%%%%%%%%%%%%%%%%%%%%%%%%%%%%%%%%%%%%%%%%%%%%%%%%%%%%%%%%%%%%%%%%%%%%%%%%%%%%%%%%%%%%%%%%%
\section{Introduction}\label{sec1}
\setcounter{equation}{0}
\paragraph{Systems with elliptic dependence on momenta.}
The idea of a many-body integrable system with elliptic dependence on momenta
arose in \cite{BMMM,FGNR} from the study of Ruijsenaars duality \cite{RuijsDual}.
The well-known Calogero--Moser \cite{CM,Krich} and Ruijsenaars--Schneider
\cite{RS} integrable particle systems fall into three broad classes according
to the coordinate dependence of the interaction potential: rational,
trigonometric and elliptic. The momentum dependence is polynomial (rational)
for Calogero--Moser systems and trigonometric for Ruijsenaars--Schneider systems.
Ruijsenaars duality interchanges the types of dependence on momenta and
coordinates. For example, the system dual to the elliptic Calogero--Moser
model is elliptic in momenta and rational in coordinates. The rational
Calogero--Moser model and the trigonometric Ruijsenaars--Schneider system
are self-dual. Based on this observation, the original papers
\cite{BMMM,FGNR} formulated the problem of extending the Calogero--Moser and
Ruijsenaars--Schneider systems to elliptic dependence on momenta.
The most general model, elliptic in both momenta and coordinates and again
self-dual, was called the double-elliptic system (DELL). The DELL system has
been extensively studied in connection with Seiberg--Witten geometry
\cite{MM2,MM3} and generalizations of Sklyanin algebras \cite{BGOR}.
Another geometric construction of systems with elliptic dependence on
momenta was proposed in \cite{BH}. The description of the DELL system
remains largely implicit, as its Hamiltonians are ratios of higher-genus
theta functions \cite{ABMMZ,MM2}.

In this paper, we study the more explicit formulation of a system with
elliptic dependence on momenta proposed by Koroteev and Shakirov in \cite{KS}.
Following \cite{AKMM}, we call it the bi-elliptic Koroteev--Shakirov system
to distinguish it from the self-dual DELL model. The Koroteev--Shakirov system was
defined at the quantum level, and most subsequent work has focused on the
quantum problem \cite{AKMM,GKKS,GN,GZ,GZ2,YZ}.
The explicit construction of a self-dual DELL model for arbitrary $N$ and its
relation to the bi-elliptic Koroteev--Shakirov Hamiltonians remain open
questions \cite{MM2024}.

\paragraph{The quantum Koroteev--Shakirov system.}
We use the following normalization of the generating function of
difference operators from \cite{KS}.\footnote{Our convention is
$\widehat{\mathcal O}(\lambda)=\Delta^{-1}\widehat{\mathcal O}^{\rm KS}(\lambda)$,
where $\Delta=\prod_{i<j}\theta_{\mathfrak p}(x_i/x_j)$
and $\mathfrak p=p_{\rm KS}^2$ in the notation of \cite[Eq.~(3.3)]{KS}.}
 \beq\label{q001}
 \begin{array}{c}
  \displaystyle{
\widehat{\mathcal O}(\lambda)
=\sum_{n_1,\ldots,n_N\in\mZ}
\omega^{\sum_{i=1}^N n_i(n_i-1)/2}(-\lambda)^{\sum_{i=1}^N n_i}
\prod_{i<j}^N
\frac{\theta_{\mathfrak p}(t^{n_i-n_j}x_i/x_j)}
{\theta_{\mathfrak p}(x_i/x_j)}
\prod_{i=1}^N\mathsf q^{n_i x_i\p_{x_i}}=
\sum_{n\in\mZ}\lambda^n\widehat{\mathcal O}_n\,.
  }
 \end{array}
 \eq
Here $\theta_{\mathfrak p}(x)
=\sum_{k\in\mZ}(-x)^k\mathfrak p^{k(k-1)/2}$,
$\mathfrak p=e^{2\pi\imath\tau}$ and
$\omega=e^{2\pi\imath\tilde\tau}$ are the two elliptic parameters associated
with the coordinate and momentum dependence, respectively.
We assume that $0<|\mathfrak p|,|\omega|<1$.
The parameter $t$ is the coupling constant, $\mathsf q$ determines the
quantum shift, and $\lambda\neq0$ is a spectral parameter.
The operator $\mathsf q^{x_i\p_{x_i}}$ replaces $x_i$ by $\mathsf q x_i$.
In each summand, functions of the coordinates stand to the left of the
shift operators.
% The notation $\mathfrak p,\mathsf q$ distinguishes the parameters
% of the original quantum model from the canonical variables $p_j,q_j$.
%
For $N=1$, expression (\ref{q001}) is the operator
$\theta_{\omega}(\lambda\mathsf q^{x\p_{x}})$.
As in the original paper by Koroteev and Shakirov \cite{KS}, the bi-elliptic
generating functions are understood formally. In particular, they can be
viewed as formal series in $\omega$, each coefficient containing only
finitely many shift operators.
%In this paper, we study classical systems.
%Their generating functions of Hamiltonians will be defined below in terms
%of ordinary theta functions and their derivatives, thereby resolving the
%convergence issue.
In this paper, we study the classical systems with rational or
trigonometric dependence on coordinates. Their generating functions
are expressed as ratios of finite determinants whose entries involve
Jacobi theta functions and their derivatives, thereby avoiding formal expansions in $\omega$.
The commutativity identities are proved as identities of meromorphic
functions for fixed $\operatorname{Im}\tilde\tau>0$.

The coefficients $\widehat{\mathcal O}_n$ themselves do not commute in general.
On the full phase space we use the normalized operators
 \beq\label{q002}
 \begin{array}{c}
  \displaystyle{
\widehat H_n=\widehat{\mathcal O}_0^{-1}\widehat{\mathcal O}_n\,,
\qquad n=1,\ldots,N\,.
  }
 \end{array}
 \eq
Equation (3.7) of \cite{KS} lists the $N-1$ relative Hamiltonians.
In our convention the simultaneous shift $n_j\rightarrow n_j+1$ in
(\ref{q001}) gives $\widehat H_N=(-1)^N\prod_{j=1}^N\mathsf q^{x_j\p_{x_j}}$.
The latter operator commutes with every $\widehat H_n$ because all
coordinate factors depend only on ratios $x_i/x_j$.
The conjecture of \cite{KS} therefore reads
 \beq\label{q0021}
 \begin{array}{c}
  \displaystyle{
[\widehat H_n,\widehat H_m]=0\,,
  }
 \end{array}
 \eq
thus defining a quantum integrable system with elliptic dependence on both
momenta and coordinates. In the limit ${\rm Im}(\ti\tau)\rightarrow+\infty$
($\omega\rightarrow0$), one can show that $\widehat H_n$ reduce to the quantum
Hamiltonians of the elliptic Ruijsenaars--Schneider system
(the elliptic generalization of the Macdonald operators), up to the sign
$(-1)^n$ from the expansion in powers of $\lambda$ and the choice of gauge.
For the Ruijsenaars--Schneider system, commutativity of the quantum
Hamiltonians was established in the original paper \cite{RS}.
%In the limit $\om\rightarrow 0$, $\widehat{\mathcal O}(\lambda)$ turns into the generating
%function of the elliptic Ruijsenaars commuting Hamiltonians.
Commutativity of $\widehat H_n$ remains conjectural, although it has been
checked in some special cases and numerically to certain orders of expansion.
The limit ${\rm Im}(\tau)\rightarrow+\infty$ (${\mathfrak p}\rightarrow0$),
which gives trigonometric and, subsequently, rational dependence on coordinates,
will be considered below.

\paragraph{Purpose of the paper.}
We consider degenerations of the classical bi-elliptic system (\ref{q0082})
that retain elliptic dependence on momenta, while their dependence on the
coordinates $q_i$ is trigonometric or rational. The trigonometric case
corresponds to the limit ${\rm Im}(\tau)\rightarrow+\infty$.

%Using the results of \cite{GZ}, Poisson commutativity of the classical
%Koroteev--Shakirov Hamiltonians can be written as

The determinant representations obtained in \cite{GZ} provide an explicit
description of the generating functions of Hamiltonians.
%Poisson commutativity of the normalized determinants requires a separate
%argument. In particular, the change of normalization in \cite{GZ}
%preserves commutativity under the assumption that the original
%Hamiltonians commute.
Here we give a direct proof of the corresponding
classical statement for rational and trigonometric dependence on
coordinates. Using these determinant representations, the commutativity
problem for the classical
Koroteev--Shakirov Hamiltonians takes the form
 \beq\label{q011}
 \begin{array}{c}
  \displaystyle{
\{\mathcal H(u),\mathcal H(v)\}=0
  }
 \end{array}
 \eq
with respect to the canonical Poisson bracket
 \beq\label{q0111}
 \begin{array}{c}
  \displaystyle{
\{p_i,q_j\}=\delta_{ij}\,,\qquad \{p_i,p_j\}=\{q_i,q_j\}=0\,,
  }
 \end{array}
 \eq
where $u$ and $v$ are auxiliary spectral parameters and $\mH(u)$ is the
generating function of Hamiltonians given by
 \beq\label{q012}
 \begin{array}{c}
  \displaystyle{
\mathcal H(u)=\frac{D(u)}{D(0)}\,,\qquad D(u)=\det T(u)
  }
 \end{array}
 \eq
Here $T(u)$ is the $N\times N$ matrix
 \beq\label{q013}
 \begin{array}{c}
  \displaystyle{
T_{ij}(u)=(q_j-\eta\p_u)^{i-1}\vth\Big(u+\frac{p_j}{c}\Big)
  }
 \end{array}
 \eq
for rational dependence on coordinates, and
 \beq\label{q014}
 \begin{array}{c}
  \displaystyle{
T_{ij}(u)=e^{(i-1)q_j}\vth\Big(u-(i-1)\eta+\frac{p_j}{c}\Big)
  }
 \end{array}
 \eq
for trigonometric dependence on coordinates.
For both matrices, we prove (\ref{q011}) for an arbitrary number
of particles $N$. We also establish the existence of $N$
functionally independent Hamiltonians.
% on a nonempty open subset of phase space.
Together, these results prove classical integrability
of the rational and trigonometric Koroteev--Shakirov systems.
Let us also remark another construction \cite{ER} of Poisson-commuting families
(associated with linear systems) as ratios of determinants.
More recently, Gaiur and Roubtsov \cite{GR} obtain commuting differential operators from
a theta-interpolation determinant on the coordinate elliptic curve. They determine
the correction contributed by the sum of the particle coordinates and express the
commutators with the second-order relative operator using
Fay identities. Their finite-shift construction
recovers the elliptic Ruijsenaars operators.
Possible relations between their construction and the results
of this paper deserve further elucidation.
Models of the Ruijsenaars type are being actively studied from various perspective \cite{Arut,AKMM,Grekov,Feher,GN,Lam,MuZ,MM2024}.
Generalizing them to include an elliptic dependence on the momenta opens up a
wealth of interesting and important problems.

%The main purpose of this paper
%is to prove (\ref{q011}).
%
The proof of (\ref{q011}) proceeds as
follows\footnote{Here we discuss the rational in coordinates case, and the trigonometric is
performed similarly.}. First, we show that
(\ref{q011}) is equivalent to\footnote{The bracket is taken at fixed $u,v$ before the values $u=u_0$ and $v=v_0$ are substituted.
 The zeros $u_0,v_0$ are assumed to be simple and distinct modulo $\widetilde\Lambda$.}
 \beq\label{q015}
 \begin{array}{c}
  \displaystyle{
\{D(u),D(v)\}\Big|_{u=u_0,\,v=v_0}=0
  }
 \end{array}
 \eq
for each pair of distinct zeros $D(u_0)=D(v_0)=0$ of the determinant.
Define a family of functions $\psi_k$ associated with the matrices $T$.
In the rational case,
$\psi_k(x,u)=\left(x-\eta\p_u\right)^k \vartheta(u)$,
$0\leq k\leq N-1$, so that
$T_{ij}(u)=\psi_{i-1}\left(q_j,u+\frac{p_j}{c}\right)$.
These functions define a pair of functions
 \beq\label{q016}
 \begin{array}{c}
  \displaystyle{
A(x,u)=\sum_{k=0}^{N-1}a_k\psi_k(x,u)\,,
  }
\qquad
  \displaystyle{
B(x,u)=\sum_{k=0}^{N-1}b_k\psi_k(x,u+v_0-u_0)\,,
  }
 \end{array}
 \eq
where $a=(a_0,\ldots,a_{N-1})^{\mathsf t}$ and
$b=(b_0,\ldots,b_{N-1})^{\mathsf t}$ are left null vectors of $T$ at zeros
of its determinant:
$a^{\mathsf t}T(u_0)=0$, $b^{\mathsf t}T(v_0)=0$.
Thus $A(q_j,{p}_j/c+u_0)=B(q_j,{p}_j/c+u_0)=0$ for $1\leq j\leq N$.
Then equality (\ref{q015}) takes the form
 \beq\label{q017}
 \begin{array}{c}
  \displaystyle{
\sum_{j=1}^N r_js_j
\left.\Bigl(\p_uA(x,u)\p_xB(x,u)-\p_xA(x,u)\p_uB(x,u)\Bigr)\right|_{x=q_j,\,u={p}_j/c+u_0}=0\,,
  }
 \end{array}
 \eq
where $r_j,s_j$ are the components of right null vectors $r,s$ satisfying
$T(u_0)r=0$, $T(v_0)s=0$, numbered from $1$ to $N$. Thus
 \beq\label{q0171}
 \begin{array}{c}
  \displaystyle{
\sum_{j=1}^N r_j\psi_k(q_j,{p}_j/c+u_0)=0\,,\qquad
\sum_{j=1}^N s_j\psi_k(q_j,{p}_j/c+v_0)=0\,,\qquad
0\leq k\leq N-1\,.
  }
 \end{array}
 \eq
At each marked point with $A_x(q_j,p_j/c+u_0)\neq0$, the function $\Phi_A(x,u)$
constructed below satisfies
 \beq\label{q018}
 \begin{array}{c}
  \displaystyle{
\lim_{u\rightarrow {p}_j/c+u_0}\Phi_A(x^{(j)}(u),u)B(x^{(j)}(u),u)
=r_j\left.\bigl(\p_uA\p_xB-\p_xA \p_uB\bigr)(x,u)\right|_{x=q_j,\,u={p}_j/c+u_0}\,,
  }
 \end{array}
 \eq
where $x^{(j)}(u)$ are roots of the polynomial equation $A(x,u)=0$:
$A(x^{(j)}(u),u)=0$ and $x^{(j)}(p_j/c+u_0)=q_j$.
The same function must also satisfy
 \beq\label{q019}
 \begin{array}{c}
  \displaystyle{
\lim_{u\rightarrow {p}_j/c+u_0}\Phi_A(x^{(j)}(u),u)B(x^{(j)}(u),u)
=\sum_{k=0}^{N-1}d_k\psi_k(q_j,{ p}_j/c+v_0)\,,
  }
 \end{array}
 \eq
where the coefficients $d_k$ are independent\footnote{For fixed dynamical variables and fixed zeros $u_0,v_0$,
coefficients $d_k$ are independent of $u$ and are the same
on all branches of roots of $A(x,u)=0$.
Polynomial interpolation at a fixed value of $u$ would in general
produce coefficients depending on $u$.} of the choice of root
(and of the index $j$). It follows that
 \beq\label{q020}
 \begin{array}{c}
  \displaystyle{
r_j\left.\bigl(\p_uA\p_xB-\p_xA \p_uB\bigr)(x,u)\right|_{x=q_j,\,u={p}_j/c+u_0}
=\sum_{k=0}^{N-1}d_k\psi_k(q_j,{ p}_j/c+v_0)\,.
  }
 \end{array}
 \eq
It remains to multiply (\ref{q020}) by $s_j$ and sum over $j$.
Using (\ref{q0171}), we obtain (\ref{q017}) and hence (\ref{q015}),
which proves (\ref{q011}). That is,
the resulting identity (\ref{q020}) expresses the quantities entering the Poisson
bracket in the shifted basis annihilated by the right null vector $s$.
These steps extend directly to the case of
trigonometric dependence on coordinates. An essential part of the proof
is the construction of $\Phi_A(x,u)$ and the verification of its required
analytic properties. The construction uses the elliptic Kronecker function
(defined through the first Jacobi theta function) \cite{Weil}:
 \beq\label{q021}
 \begin{array}{c}
  \displaystyle{
\phi(z,w)=\frac{\vth'(0)\vth(z+w)}{\vth(z)\vth(w)}\,.
  }
 \end{array}
 \eq
This function plays a central role in elliptic integrable systems
\cite{Krich,RS,DP}. In this paper it emerges again but it is applied in a different way.
In fact, we prove a polynomial identity that implies (\ref{q020}):
 \beq\label{q0201}
 \begin{array}{c}
  \displaystyle{
\Phi_A(x,u)B(x,u)-A(x,u)\Phi^{(v_0-u_0)}_B(x,u)=\sum_{k=0}^{N-1} d_k\psi_k(x,u+v_0-u_0)
  }
 \end{array}
 \eq
with
 \beq\label{q0202}
 \begin{array}{c}
  \displaystyle{
\Phi^{(\sigma)}_B(x,u)=-\sum_{j=1}^{N}r_j
%\mathcal K^{(\sigma)}_B(x,u;q_j,p_j/c+u_0)\,,\qquad
% \mathcal K^{(\sigma)}_B(x,u;y,v)=
 \Big[(\Delta_yB)(x-\eta\partial_z,v)\phi(u-v,z)\Big]_{\substack{z=\sigma\ \ \ \ \ \ \ \,\\ y=q_j\, \ \ \ \ \ \ \\ v=p_j/c+u_0}}
  }
 \end{array}
 \eq
and
 \beq\label{q0203}
 \begin{array}{c}
  \displaystyle{
(\Delta_yP)(x,v)=\frac{P(x,v)-P(y,v)}{x-y}
  }
 \end{array}
 \eq
is a divided difference for any polynomial $P(x,v)$ in $x$. The right-hand side of (\ref{q0203})
is again a polynomial in both variables $x$ and $y$.

The paper is organized as follows.
Section~\ref{sec2} recalls the results of \cite{GZ} that express Poisson
commutativity in terms of determinants, as in (\ref{q011})--(\ref{q014}).
In Section~\ref{sec3}, the main identity (\ref{q011}) is reduced to
(\ref{q017}). In Section~\ref{sec4}, the Kronecker function is used to
construct an interpolation kernel and the auxiliary function $\Phi_A$.
We prove the interpolation formula (\ref{q503}).
Section~\ref{sec5} uses this formula to complete the proof of
commutativity in the rational case. In Section~\ref{sec6}, the construction
is extended to trigonometric dependence on coordinates, and its rational
limit is considered. The concluding section establishes the existence
of $N$ independent Hamiltonians and discusses a possible extension to the
bi-elliptic system, with elliptic dependence on both momenta and coordinates.
Appendices A and B give detailed examples for two and three particles.
Appendix C contains explicit expressions for the Hamiltonians of the
rational and trigonometric models.
A list of notation is provided before the appendices.

%%%%%%%%%%%%%%%%%%%%%%%%%%%%%%%%%%%%%%%%%%%%%%%%%%%%%%%%%%%%%%%%%%%%%%%%%%%%%%%%%%%%%%%%%%
\section{Determinant representation of the generating function}\label{sec2}
\setcounter{equation}{0}
In this section, we recall the results of \cite{GZ} that express the
generating function of Hamiltonians in a convenient determinant form.
\subsection{Normally ordered determinants}
In \cite{GZ}, the generating function (\ref{q001}) was slightly modified by
introducing a spectral parameter $z$:
 \beq\label{q003}
 \begin{array}{c}
  \displaystyle{
\widehat{\mathcal O}'(z,\lambda)
=\sum_{k\in\mZ}\lambda^k
\frac{\theta_\tau(z-k\gamma)}{\theta_\tau(z)}
\widehat{\mathcal O}'_k=
  }
 \\ \ \\
  \displaystyle{
=\sum_{n_1,\ldots,n_N\in\mZ}
\omega^{\sum_i n_i(n_i-1)/2}(-\lambda)^{\sum_i n_i}
\frac{\theta_\tau(z-\gamma\sum_i n_i)}{\theta_\tau(z)}\,
\prod_{i<j}^N
\frac{\theta_\tau(q_i-q_j+\gamma(n_i-n_j))}{\theta_\tau(q_i-q_j)}
\prod_i^N e^{n_i\hbar\p_{q_i}}\,.
  }
 \end{array}
 \eq
We have also passed to additive variables
$x_j=e^{2\pi\imath q_j}$,
$t=e^{2\pi\imath\gamma}$, $\mathsf q=e^{2\pi\imath\hbar}$.
Then $\mathsf q^{n x_j\p_{x_j}}=e^{n\hbar\p_{q_j}}$.
The coupling constant is temporarily denoted by $\gamma$.
Its relation to the parameter $\eta$ used in this paper will be specified below.
Here $\theta_\tau(x)=\vartheta(x|\tau)$ is the odd theta function
(the first Jacobi theta function). It is easy to show that the operators
$\widehat{\mathcal O}_n$ in (\ref{q001}) and $\widehat{\mathcal O}'_n$
in (\ref{q003}) are conjugate. Thus commutativity (\ref{q0021}) is equivalent
to commutativity of
$\widehat H'_n=\widehat{\mathcal O}{'}_0^{-1}\widehat{\mathcal O}'_n$.
More importantly, $\widehat{\mathcal O}'(z,\lambda)$ admits the determinant
representation
 \beq\label{q005}
 \begin{array}{c}
  \displaystyle{
\widehat{\mathcal O}'(z,\lambda)
=:\det\widehat{\mathcal L}(z,\lambda):\,,
  }
 \\ \ \\
  \displaystyle{
\widehat{\mathcal L}(z,\lambda)
=\sum_{n\in\mZ}(-\lambda)^n\omega^{n(n-1)/2}
\widehat L^{\rm RS}(z;n\gamma,n\hbar)\,,
  }
 \end{array}
 \eq
where $\widehat L^{\rm RS}$ is the quantum Lax matrix of the elliptic
Ruijsenaars--Schneider system,
 \beq\label{q004}
 \begin{array}{c}
  \displaystyle{
\widehat L^{\rm RS}_{ij}(z;\gamma,\hbar)
=\frac{\theta_\tau(-\gamma)\theta_\tau(z+q_i-q_j-\gamma)}
{\theta_\tau(z)\theta_\tau(q_i-q_j-\gamma)}
\prod_{k\neq j}\frac{\theta_\tau(q_j-q_k+\gamma)}
{\theta_\tau(q_j-q_k)}\,e^{\hbar\p_{q_j}}\,,
  }
 \end{array}
 \eq
and the colons in (\ref{q005}) denote normal ordering: when the determinant
is expanded, all shift operators are placed on the right and do not act
on the coefficients of the other factors. The term with $n=0$ is defined
by continuity and equals the identity matrix.

Another useful observation from \cite{GZ} is that commutativity
(\ref{q0021}) of the operators $\widehat H_n$ in (\ref{q002}) is equivalent to
 \beq\label{q0051}
 \begin{array}{c}
  \displaystyle{
[\widehat H(\lambda),\widehat H(\mu)]=0
  }
 \end{array}
 \eq
where
 \beq\label{q006}
 \begin{array}{c}
  \displaystyle{
\widehat H(\lambda)=\widehat{\mathcal O}(1)^{-1}\widehat{\mathcal O}(\lambda)\,.
  }
 \end{array}
 \eq
The main difference from (\ref{q002}) is that the left factor
$\widehat{\mathcal O}_0^{-1}$ is replaced by
$\widehat{\mathcal O}(1)^{-1}$ in $\widehat H(\lambda)$.
The analogous statement holds for
$\widehat{\mathcal O}'(z,\lambda)$ in (\ref{q003}).
Thus the original conjecture (\ref{q0021}) takes the form
 \beq\label{q007}
 \begin{array}{c}
  \displaystyle{
[\widehat \mH(z,\lambda),\widehat \mH(w,\mu)]=0
  }
 \end{array}
 \eq
where
\begin{equation}\label{q0071}
 \widehat\mH(z,\lambda)
 =\widehat{\mathcal O}{'}(z,1)^{-1}\widehat{\mathcal O}{'}(z,\lambda)=
  \Big[:\det\widehat{\mathcal L}(z,1):\Big]^{-1}\,
 :\det\widehat{\mathcal L}(z,\lambda):\,.
 \end{equation}

\subsection{The classical Koroteev--Shakirov system and factorization}
The classical Koroteev--Shakirov system was also discussed in \cite{GZ}
(see also \cite{Grekov}). The classical counterpart of (\ref{q004}) is
the Lax matrix of the elliptic Ruijsenaars--Schneider system,
 \beq\label{q0073}
 \begin{array}{c}
  \displaystyle{
L^{\rm RS}_{ij}(z;\gamma,c)
=\frac{\theta_\tau(-\gamma)\theta_\tau(z+q_i-q_j-\gamma)}
{\theta_\tau(z)\theta_\tau(q_i-q_j-\gamma)}
\prod_{k\neq j}\frac{\theta_\tau(q_j-q_k+\gamma)}
{\theta_\tau(q_j-q_k)}\,e^{2\pi\imath p_j/c}\,,
  }
 \end{array}
 \eq
where $p_j$ are particle momenta and $c\in\mC\setminus\{0\}$ is a constant
(the speed of light). The canonical Poisson brackets have the standard form
 \beq\label{q0074}
 \begin{array}{c}
  \displaystyle{
\{p_i,q_j\}=\delta_{ij}\,,\qquad \{p_i,p_j\}=\{q_i,q_j\}=0\,.
  }
 \end{array}
 \eq
Normal ordering in (\ref{q0071}) is no longer needed in the classical case.
The generating function of Hamiltonians is then
 \beq\label{q008}
 \begin{array}{c}
  \displaystyle{
\mathcal H(z,\lambda)
=\frac{\det\mathcal L(z,\lambda)}{\det\mathcal L(z,1)}
=\det\Big(\mathcal L(z,1)^{-1}\mathcal L(z,\lambda)\Big)\,,
  }
 \end{array}
 \eq
where
 \beq\label{q0081}
 \begin{array}{c}
  \displaystyle{
{\mathcal L}(z,\lambda)
=\sum_{n\in\mZ}(-\lambda)^n\omega^{n(n-1)/2}
 L^{\rm RS}(z;n\gamma,c/n)\,.
  }
 \end{array}
 \eq
The term with $n=0$ is understood to be the identity matrix.
As in the quantum case,
 \beq\label{q0082}
 \begin{array}{c}
  \displaystyle{
\det\mathcal L(z,\lambda)={\mathcal O}'(z,\lambda)
=\sum_{k\in\mZ}\lambda^k
\frac{\theta_\tau(z-k\gamma)}{\theta_\tau(z)}\,
{\mathcal O}'_k=
  }
 \end{array}
 \eq
$$
  \displaystyle{
=\sum_{n_1,\ldots,n_N\in\mZ}
\omega^{\sum_i n_i(n_i-1)/2}(-\lambda)^{\sum_i n_i}
\frac{\theta_\tau(z-\gamma\sum_i n_i)}{\theta_\tau(z)}\,
\prod_{i<j}^N
\frac{\theta_\tau(q_i-q_j+\gamma(n_i-n_j))}{\theta_\tau(q_i-q_j)}
\prod_i^N e^{2\pi\imath n_i p_i/c}\,.
  }
$$
Thus the classical counterpart of conjecture (\ref{q002})--(\ref{q0021})
takes the form
 \beq\label{q0083}
 \begin{array}{c}
  \displaystyle{
\{\mathcal H(z,\lambda),\mathcal H(w,\mu)\}=0\,.
  }
 \end{array}
 \eq

An equivalent formulation of Poisson commutativity (\ref{q0083}) follows
from the factorization of the Ruijsenaars--Schneider Lax operator, obtained
by K. Hasegawa in the elliptic case \cite{Has} and in \cite{AASZ} in the
rational and trigonometric cases. A review and applications of this
factorization can be found in \cite{VZ}. The result of \cite{Has} states
that the Lax matrix (\ref{q0073}) can be written as
  \begin{equation}\label{q0061}
  \begin{array}{l}
  \displaystyle{
 L^{\rm RS}(z;\gamma,c)=g^{-1}(z)g(z-N\gamma)\,e^{2\pi\imath\,{\rm diag}(p_1/c,...,p_N/c)}\,,
 }
 \end{array}
 \end{equation}
where $g(z)\in\Mat$ is the matrix of the IRF--Vertex correspondence between
dynamical and non-dynamical $R$-matrices \cite{Baxter-Jimbo}.
The matrix $g(z)$ depends only on the coordinates and has the form
$g(z)=\Xi(z,q)D^{-1}(q)$, where $\Xi(z,q)$ is an elliptic analogue of the
Vandermonde matrix (see, e.g., \cite{Baxter-Jimbo,Has,GZ,VZ}) and $D(q)$ is
a diagonal matrix. In fact, (\ref{q0061}) is an elliptic analogue of the
well-known representation of a Cauchy-type matrix in terms of Vandermonde
matrices. This familiar version of (\ref{q0061}) is sufficient for our
purposes. The main consequence is that, after substituting (\ref{q0061})
into (\ref{q0081}) and (\ref{q008}), the contributions of $g^{-1}(z)$ from (\ref{q0061}) cancel
between the numerator and denominator of (\ref{q008}). The contributions
of $D^{-1}(q)$ also cancel in the determinants. As a result,
 \beq\label{q0062}
 \begin{array}{c}
  \displaystyle{
\mathcal H(z,\lambda)
=\frac{D(z,\lambda)}{D(z,1)}\,,\qquad D(z,\lambda)=\det_{1 \leq i,j \leq N} {\mathcal T}_{ij}(z,\lambda)
  }
 \end{array}
 \eq
where
 \beq\label{q0063}
 \begin{array}{c}
  \displaystyle{
{\mathcal T}_{ij}(z,\lambda)=\sum_{n\in\mZ}(-\lambda)^n\omega^{n(n-1)/2} \Xi_{ij}(z-Nn\gamma,q) e^{2\pi\imath n p_j/c}\,.
  }
 \end{array}
 \eq
This formulation is also useful in the quantum case, see \cite{GZ,GZ2}.

\subsection{Systems with rational and trigonometric dependence on coordinates}
In the rational and trigonometric cases, the Calogero--Moser and
Ruijsenaars--Schneider systems admit Lax representations both with and
without a spectral parameter. This follows by taking $z\rightarrow\infty$
in the rational case and ${\rm Im}(z)\rightarrow+\infty$ in the trigonometric case. No analogous limit exists on
a compact elliptic curve. In the main part of this paper, we use ordinary
Vandermonde matrices without the additional spectral parameter $z$.

\underline{In the rational limit} of the coordinate dependence, together
with $z\rightarrow\infty$, expression (\ref{q0082}) becomes
 \begin{equation}\label{q0064}
 \displaystyle{
O'_{\rm rat}(u)= \sum_{n_1,...,n_N \in\, \mathbb{Z}} e^{2\pi\imath{\ti\tau}\sum_i\frac{n_i^2 - n_i}{2}}
 (-e^{2\pi\imath u})^{\sum_i n_i}\prod_{i < j}^N \frac{q_i-q_j+\gamma(n_i - n_j) }{q_i-q_j} \prod_i^N e^{2\pi\imath n_i p_i/c}\,,
 }
 \end{equation}
Here we have also passed to the additive variable $u$ by setting
$\lambda=e^{2\pi\imath u}$ and $\om=e^{2\pi\imath{\ti\tau}}$.
In this case, the ordinary Vandermonde matrix
$\Xi_{ij}(q)=q_j^{i-1}$ is used, with the shift
$q_j\rightarrow q_j+n\gamma$ in its $j$-th column \cite{GZ}. Then
 \begin{equation}\label{q0065}
 \displaystyle{
O'_{\rm rat}(u)=\frac{\det\mathcal T_{\rm rat}(u)}{\Delta_{\rm rat}(q)}\,,\qquad
\Delta_{\rm rat}(q)=\prod_{i<j}(q_j-q_i)\,,
 }
 \end{equation}
 \beq\label{q0066}
 \begin{array}{c}
  \displaystyle{
\mathcal T_{{\rm rat},ij}(u)=\sum_{n\in\mZ}(-1)^n\omega^{n(n-1)/2}
e^{2\pi\imath n(u+p_j/c)}(q_j+\gamma n)^{i-1}\,,
  }
 \end{array}
 \eq
and the generating function of Hamiltonians takes the form
 \beq\label{q0067}
 \begin{array}{c}
  \displaystyle{
\mH_{\rm rat}(u)=\frac{\det\mathcal T_{\rm rat}(u)}{\det\mathcal T_{\rm rat}(0)}\,.
  }
 \end{array}
 \eq
We will prove that
 \beq\label{q0068}
 \begin{array}{c}
  \displaystyle{
\boxed{\phantom{\Big|}\quad\{\mH_{\rm rat}(u),\mH_{\rm rat}(v)\}=0\,.\quad\phantom{\Big|}}
  }
 \end{array}
 \eq

\underline{In the trigonometric case}, denote the variables and parameters
in (\ref{q0082}) by $p_j^{(0)},q_j^{(0)},c_0,\gamma_0,\lambda_0$. Set
\[
 q_j=2\pi\imath q_j^{(0)}\,,\qquad p_j=\frac{p_j^{(0)}}{2\pi\imath}\,,\qquad
 c=\frac{c_0}{2\pi\imath}\,,\qquad \gamma=2\pi\imath\gamma_0\,.
\]
Then $\{p_i,q_j\}=\delta_{ij}$ and $p_j/c=p_j^{(0)}/c_0$.
We write $x_j=e^{q_j}$ and $t=e^\gamma$.
In the limit ${\rm Im}(\tau)\rightarrow+\infty$, we have
$
\frac{\sin\pi(q_i^{(0)}-q_j^{(0)}+\gamma_0(n_i-n_j))}
     {\sin\pi(q_i^{(0)}-q_j^{(0)})}
=
t^{-(n_i+n_j)/2}
\frac{t^{n_i}x_i-t^{n_j}x_j}{x_i-x_j}\,.
$
Writing $r=\sum_{j=1}^N n_j$, we obtain the factor $t^{-(N-1)r/2}$
from the product over pairs. Taking ${\rm Im}(z)\rightarrow+\infty$
then gives
$
\frac{\sin\pi(z-\gamma_0 r)}{\sin\pi z}
\ \longrightarrow\ t^{r/2}\,.
$
Thus the total factor is $\kappa^r$, where
$\kappa=e^{(2-N)\gamma/2}$. Since
$(-\lambda_0)^r\kappa^r=(-\kappa\lambda_0)^r$,
we introduce the trigonometric spectral parameter by
$
e^{2\pi\imath u}=\kappa\lambda_0
$
.
The analogue of (\ref{q0064}) is \cite{GZ}
 \beq\label{q0069}
 \begin{array}{c}
  \displaystyle{
O'_{\rm trig}(u)=\sum_{n_1,\ldots,n_N\in\mZ}
\omega^{\sum_i n_i(n_i-1)/2}(-e^{2\pi\imath u})^{\sum_i n_i}
\prod_{i<j}\frac{t^{n_i}x_i-t^{n_j}x_j}{x_i-x_j}
\prod_i e^{2\pi\imath n_i p_i/c}\,.
  }
 \end{array}
 \eq
For the trigonometric Vandermonde matrix $\Xi_{ij}=x_j^{i-1}$,
we obtain the representation
 \beq\label{q00691}
 \begin{array}{c}
  \displaystyle{
O'_{\rm trig}(u)=\frac{\det\mathcal T_{\rm trig}(u)}{\Delta_{\rm trig}(x)}\,,
\qquad \Delta_{\rm trig}(x)=\prod_{i<j}(x_j-x_i)\,,
  }
 \end{array}
 \eq
where
 \beq\label{q00692}
 \begin{array}{c}
  \displaystyle{
\mathcal T_{{\rm trig},ij}(u)=\sum_{n\in\mZ}(-1)^n\omega^{n(n-1)/2}
e^{2\pi\imath n(u+p_j/c)}(t^n x_j)^{i-1}\,.
  }
% \\ \ \\
%  \displaystyle{
%=x_j^{i-1}\Theta\left(e^{2\pi\imath(u+p_j/c-(i-1)\eta)}\right)\,.
%  }
 \end{array}
 \eq
%
%The generating function of Hamiltonians is given by the ratio
We normalize the trigonometric generating function at $u=0$.
In terms of the original spectral parameter, this amounts to choosing
$\lambda_0=\kappa^{-1}$ as the normalization point in (\ref{q008}).
With this choice, the generating function is given by the ratio
 \beq\label{q00693}
 \begin{array}{c}
  \displaystyle{
\mH_{\rm trig}(u)=\frac{O'_{\rm trig}(u)}{O'_{\rm trig}(0)}
=\frac{\det\mathcal T_{\rm trig}(u)}{\det\mathcal T_{\rm trig}(0)}\,.
  }
 \end{array}
 \eq
As in (\ref{q0068}), we will prove that, for the canonical brackets
(\ref{q0074}),
 \beq\label{q00694}
 \begin{array}{c}
  \displaystyle{
\boxed{\phantom{\Big|}\quad
\{\mH_{\rm trig}(u),\mH_{\rm trig}(v)\}=0\,.\phantom{\Big|}
\quad}
  }
 \end{array}
 \eq
Below, the determinant representation will be modified slightly so that
the momentum dependence is expressed in terms of the first Jacobi theta
function.

For each fixed momentum modulus and coupling, Section~\ref{sec7} proves
functional independence of $N$ integrals by taking a limit in the coordinates.
Together with (\ref{q0068}) and (\ref{q00694}) this gives Liouville integrability.

%%%%%%%%%%%%%%%%%%%%%%%%%%%%%%%%%%%%%%%%%%%%%%%%%%%%%%%%%%%%%%%%%%%%%%%%%%%%%%%%%%%%%%%%%%
\section{A polynomial identity}\label{sec3}
\setcounter{equation}{0}
\subsection{A precise formulation for the elliptic--rational model}\label{sec31}

Let $\gamma=-2\pi\imath\eta$ and
 $\omega=e^{2\pi\imath\tilde\tau}$, where
$\operatorname{Im}\tilde\tau>0$ (so that $0<|\omega|<1$), and
 \beq\label{q1010}
 \begin{array}{c}
  \displaystyle{
{\tilde\Lambda}=\mZ+\tilde\tau\mZ\,.
  }
 \end{array}
 \eq
%, $c\neq0$.
%
The original theta function of the multiplicative variable $\lambda\neq0$
is given by
 \beq\label{q101}
 \begin{array}{c}
  \displaystyle{
\Theta(\lambda)=\sum_{n\in\mZ}(-1)^n\omega^{n(n-1)/2}\lambda^n\,.
  }
 \end{array}
 \eq
Introduce an additive parameter $u$ and the corresponding odd theta function:
 \beq\label{q102}
 \begin{array}{c}
  \displaystyle{
\lambda=e^{2\pi\imath u}\,,\qquad
\vartheta(u)=\imath e^{\pi\imath\tilde\tau/4-\pi\imath u}
\Theta\left(e^{2\pi\imath u}\right)\,.
  }
 \end{array}
 \eq
We use the standard first Jacobi theta function
$\vartheta(u)=\theta_1(u|\tilde\tau)$.
Its zero lattice is ${\tilde\Lambda}$, and
$\vartheta(u+1)=-\vartheta(u)$.
% Primes on $\vartheta$ denote derivatives
% with respect to its additive argument.

A simple but important step is to apply the binomial formula to
(\ref{q0066}). This gives
 \beq\label{q104}
 \begin{array}{c}
  \displaystyle{
(\mathcal T_{{\rm rat}})_{ij}(u)
=\sum_{n\in\mZ}(-1)^n\omega^{n(n-1)/2}
e^{2\pi\imath n(u+p_j/c)}(q_j-2\pi\imath\eta n)^{i-1}=
  }
 \\ \ \\
  \displaystyle{
=\sum_{l=0}^{i-1}\binom{i-1}{l}q_j^{i-1-l}
(-\eta)^l
\p_u^l\Theta\left(e^{2\pi\imath(u+p_j/c)}\right)
\,,\qquad 1\leq i,j\leq N\,,
  }
 \end{array}
 \eq
where powers of $n$ have been replaced by derivatives.

It is more convenient to work with the theta function $\vth(u)$ in
(\ref{q102}) than with $\Theta(\lambda)$ in (\ref{q101}).
Denote the matrix expressed in terms of the odd theta function by $T$:
 \beq\label{q1040}
 \begin{array}{c}
  \displaystyle{
T_{ij}(u)=\sum_{l=0}^{i-1}\binom{i-1}{l}q_j^{i-1-l}
(-\eta)^l
\vartheta^{(l)}\left(u+\frac{p_j}{c}\right)\,,
  }
 \end{array}
 \eq
Introduce the functions
 \beq\label{q1051}
 \begin{array}{c}
  \displaystyle{
  \boxed{\phantom{\Big|}\quad
\psi_k(x,u)=\left(x-\eta\p_u\right)^k
\vartheta(u)\,,\qquad 0\leq k\leq N-1\,.
  \quad\phantom{\Big|}}
  }
 \end{array}
 \eq
For example, the first three functions $\psi_k$ are
 \beq\label{q107}
 \begin{array}{c}
  \displaystyle{
\psi_0(x,u)=\vartheta(u)\,,
  }
 \\ \ \\
  \displaystyle{
\psi_1(x,u)=x\vartheta(u)-\eta\vartheta'(u)\,,
  }
 \\ \ \\
  \displaystyle{
\psi_2(x,u)=x^2\vartheta(u)-2\eta x\vartheta'(u)
+\eta^2\vartheta''(u)\,.
  }
 \end{array}
 \eq
Then the matrix $T(u)$ in (\ref{q1040}) takes the form
 \beq\label{q1052}
 \begin{array}{c}
  \displaystyle{
\boxed{\phantom{\Bigg|}\quad
T_{ij}(u)=\psi_{i-1}\left(q_j,u+\frac{p_j}{c}\right)=(q_j-\eta\p_u)^{i-1}\vth\Big(u+\frac{p_j}{c}\Big)\,.
  \quad\phantom{\Bigg|}}
  }
 \end{array}
 \eq
Denote its determinant by
 \beq\label{q1053}
 \begin{array}{c}
  \displaystyle{
  \boxed{\phantom{\Big|}\quad  D(u)=\det T(u)  \,.\quad\phantom{\Big|}}
  }
 \end{array}
 \eq
Equation (\ref{q102}) gives the relation between the determinants\footnote{
When passing from $\Theta$ to $\vartheta$, the derivatives also produce
a common shift $q_j\rightarrow q_j-\pi\imath\eta$:
$\mathcal T_{{\rm rat},ij}(u)
=-\imath e^{\pi\imath (u+p_j/c)-\pi\imath\tilde\tau/4}
\psi_{i-1}(q_j-\pi\imath\eta,u+p_j/c)$.
This shift acts on the rows of $T$ by a unitriangular matrix and hence
does not change its determinant.}
 \beq\label{q108}
 \begin{array}{c}
  \displaystyle{
\det \mathcal T_{\rm rat}(u)=(-\imath)^N
e^{\pi\imath(Nu+P/c-N\tilde\tau/4)}D(u)\,,\qquad P=\sum_jp_j\,.
  }
 \end{array}
 \eq
It is therefore convenient to normalize the generating function
$\mH_{\rm rat}(u)$ in (\ref{q0067}) as follows:
 \beq\label{q010}
 \begin{array}{c}
  \displaystyle{
\mH(u)=e^{-\pi\imath Nu}\mH_{\rm rat}(u)
=e^{-\pi\imath Nu}\frac{O'_{\rm rat}(u)}{O'_{\rm rat}(0)}
=\frac{D(u)}{D(0)}\,.
  }
 \end{array}
 \eq
The main statements use the canonical Poisson bracket (\ref{q0074}):
 \beq\label{q103}
 \begin{array}{c}
  \displaystyle{
\{f,g\}=\sum_{j=1}^N
\left(\p_{p_j}f\,\p_{q_j}g-\p_{q_j}f\,\p_{p_j}g\right)\,.
  }
 \end{array}
 \eq
Thus, to prove (\ref{q0068}), it is sufficient to establish the following
statement.

\begin{theorem}\label{thm1}
For any $N\geq1$ and any fixed $u,v$, the generating functions of Hamiltonians
% meromorphic
are in involution, $\{\mH(u),\mH(v)\}=0$. Equivalently, the following
meromorphic identity holds:
 \beq\label{q109}
 \begin{array}{c}
  \displaystyle{
\boxed{\ \left\{\frac{D(u)}{D(0)},\frac{D(v)}{D(0)}\right\}=0\,.\ }
  }
 \end{array}
 \eq
\end{theorem}
An equivalent formulation, which does not require choosing a normalization
point, uses an arbitrary fixed third spectral parameter $w$:
 \beq\label{q110}
 \begin{array}{c}
  \displaystyle{
D(w)\{D(u),D(v)\}+D(u)\{D(v),D(w)\}
+D(v)\{D(w),D(u)\}=0\,.
  }
 \end{array}
 \eq

We now proceed to prove Theorem~\ref{thm1}. The proof is completed at the
end of Section~\ref{sec5}.

\subsection{An identity at zeros of the determinant}
It turns out that, instead of (\ref{q109}), it is sufficient to prove that the
bracket vanishes at each pair of distinct zeros of the determinant:
 \beq\label{q201}
   \boxed{\phantom{\Big|}\quad
 \begin{array}{c}
  \displaystyle{
\{D(u),D(v)\}\Big|_{u=u_0,\,v=v_0}=0
  }
 \end{array}
   \quad\phantom{\Big|}}
 \eq
where $u_0$ and $v_0$ satisfy
 \beq\label{q2013}
 \begin{array}{c}
  \displaystyle{
D(u_0)=D(v_0)=0\,,\qquad
u_0\neq v_0\pmod{\tilde\Lambda}\,.
  }
 \end{array}
 \eq
Here $u_0,v_0$ are the values of the zeros depending on the phase space point.
 This statement will be proved below using the
quasiperiodicity properties of the functions $\psi_k$ in (\ref{q1051}):
 \beq\label{q202}
 \boxed{\phantom{\Big|}\quad
 \begin{array}{c}
  \displaystyle{
\psi_k(x-2\pi\imath\eta,u+\tilde\tau)
=-e^{-2\pi\imath u-\pi\imath\tilde\tau}\psi_k(x,u)\,,
  }
 \\ \ \\
  \displaystyle{
\psi_k(x,u+1)=-\psi_k(x,u)\,.
  }
 \end{array}
 \quad\phantom{\Big|}}
 \eq
A common shift of all $q_j$ acts on the rows of $T$ by a unitriangular
matrix and therefore leaves $D$ unchanged.
Together with (\ref{q202}), this gives
 \beq\label{q203}
 \begin{array}{c}
  \displaystyle{
D(u+1)=(-1)^ND(u)\,,
  }
 \\ \ \\
  \displaystyle{
D(u+\tilde\tau)
=(-1)^Ne^{-2\pi\imath(Nu+P/c)-\pi\imath N\tilde\tau}D(u)\,,\quad P=\sum\limits_{j=1}^N p_j\,.
  }
 \end{array}
 \eq
The quasiperiodicity factors of $D$ depend on the dynamical variables only
through $P$. Moreover, $\{P,D(u)\}=0$, since $D(u)$ depends only on coordinate
differences. Hence $\{P,\mH(v)\}=0$ as well.
% This allows
% elliptic functions to be used after normalization.

Simplicity of the zeros of $D(u)$ is a genericity condition.
This is readily seen in the limit where $T(u)$ becomes the product of the
Vandermonde matrix $q_j^{i-1}$ and the diagonal matrix of theta functions
${\rm diag}(\vth(u+p_1/c),...,\vth(u+p_N/c))$:
 \beq\label{q2031}
 \begin{array}{c}
  \displaystyle{
\lim_{R\rightarrow\infty}R^{-N(N-1)/2}
D(u;Rq_1,\ldots,Rq_N;p_1,\ldots,p_N)
=\prod_{1\leq i<j\leq N}(q_j-q_i)
\prod_{j=1}^N\vartheta\left(u+\frac{p_j}{c}\right)\,.
  }
 \end{array}
 \eq

\begin{predl}\label{prop_reduction}
Under the genericity assumptions, Poisson commutativity (\ref{q109})
is equivalent to condition (\ref{q201}).
\end{predl}

\begin{proof}
Necessity follows from the Leibniz rule: at a point where
$D(u_0)=D(v_0)=0$, we have\footnote{We work on the open set where $D(0)\neq 0$ and all zeros of $D$ are simple. The
resulting identity extends meromorphically beyond this set.}
 \beq\label{q204}
 \begin{array}{c}
  \displaystyle{
\{\mH(u),\mH(v)\}\Big|_{u=u_0,\,v=v_0}=\frac{1}{D(0)^2}\,\{D(u),D(v)\}\Big|_{u=u_0,\,v=v_0}\,.
  }
 \end{array}
 \eq
To prove sufficiency, assume (\ref{q201}) and fix a phase space point
and the value of one zero $u_0$. Consider the following function of the
spectral parameter $v$:
 \beq\label{q205}
 \begin{array}{c}
  \displaystyle{
\mathcal R_{u_0}(v)
=\left.\frac{\{D(u),D(v)\}}{D(v)}\right|_{u=u_0}\,.
  }
 \end{array}
 \eq
By (\ref{q203}), this function is doubly periodic in $v$: the additional
term arising from the bracket with the quasiperiodicity factor vanishes
because $\left.\{D(u),P\}\right|_{u=u_0}=0$.
Under the genericity assumptions, $\mathcal R_{u_0}(v)$ can have only simple
poles at the zeros of $D(v)$. At zeros distinct from $u_0$ modulo
${\tilde\Lambda}$, its numerator vanishes by (\ref{q201}).
At $v=u_0$, it vanishes by antisymmetry of the bracket.
Thus all poles are removable, and $\mathcal R_{u_0}$ is constant.
Comparing its values at $v$ and $0$ gives
 \beq\label{q206}
 \begin{array}{c}
  \displaystyle{
\{D(u),\mH(v)\}\Big|_{u=u_0}
=\left.\left(
\frac{\{D(u),D(v)\}}{D(0)}
-\frac{D(v)\{D(u),D(0)\}}{D(0)^2}
\right)\right|_{u=u_0}=
  }
 \\ \ \\
  \displaystyle{
=\mH(v)\bigl(\mathcal R_{u_0}(v)-\mathcal R_{u_0}(0)\bigr)=0\,.
  }
 \end{array}
 \eq
Thus the bracket $\{D(u),\mH(v)\}$, computed with independent spectral
parameters $u,v$, vanishes after any zero of $D$ is substituted for $u$.
For an arbitrary fixed $v$, consider
 \beq\label{q207}
 \begin{array}{c}
  \displaystyle{
\mathcal C_v(u)=\frac{\{D(u),\mH(v)\}}{D(u)}\,.
  }
 \end{array}
 \eq
This function is doubly periodic in $u$, since $\{P,\mH(v)\}=0$.
All its possible poles are removable by (\ref{q206}).
Therefore $\mathcal C_v$ is constant, and the Leibniz rule gives
 \beq\label{q208}
 \begin{array}{c}
  \displaystyle{
\{\mH(u),\mH(v)\}
=\mH(u)\bigl(\mathcal C_v(u)-\mathcal C_v(0)\bigr)=0\,.
  }
 \end{array}
 \eq
This proves sufficiency of (\ref{q201}).
\end{proof}

\subsection{Null vectors of \texorpdfstring{$T$}{T} and the polynomials \texorpdfstring{$A$}{A} and \texorpdfstring{$B$}{B}}
It remains to prove (\ref{q201}).
Fix an arbitrary pair of distinct simple zeros $u_0,v_0$ and choose
nonzero left and right null vectors:
 \beq\label{q209}
 \begin{array}{c}
  \displaystyle{
a^{\mathsf t}T(u_0)=0\,,\quad b^{\mathsf t}T(v_0)=0\,,
 }
 \\ \ \\
  \displaystyle{
T(u_0)r=0\,,
\quad T(v_0)s=0\,.
  }
 \end{array}
 \eq
Here $a=(a_0,\ldots,a_{N-1})^{\mathsf t}$,
$b=(b_0,\ldots,b_{N-1})^{\mathsf t}$, and the components of $r,s$ are
numbered from $1$ to $N$. Generically, the normalization $a_{N-1}=1$
is admissible. Introduce the variables
 \beq\label{q210}
 \begin{array}{c}
  \displaystyle{
{\tilde p}_j=u_0+\frac{p_j}{c}\,,\qquad 1\leq j\leq N\,,
  }
 \end{array}
 \eq
 \beq\label{q2101}
 \begin{array}{c}
  \displaystyle{
\sigma=v_0-u_0\notin{\tilde\Lambda}
  }
 \end{array}
 \eq
and the following functions, polynomial in $x$:
 \beq\label{q211}
 {\boxed{
 \begin{array}{l}
  \displaystyle{
A(x,u)=\sum_{k=0}^{N-1}a_k\psi_k(x,u)\,,\qquad a_{N-1}=1\,,
  }
 \\ \ \\
  \displaystyle{
B(x,u)=\sum_{k=0}^{N-1}b_k\psi_k(x,u+\sigma)\,.
  }
 \end{array}
 }}
 \eq
For $u\notin{\tilde\Lambda}$, the polynomial $A$ has degree $N-1$ in $x$
and leading coefficient $\vartheta(u)$.
Equivalently, $A(x,u)$ admits the following operator representation\footnote{The same theta-differential
expression occurs in the D’Hoker–Phong parametrization of the elliptic Calogero–Moser spectral curve \cite{DP}.}
 \beq\label{q21101}
 \begin{array}{l}
  \displaystyle{
A(x,u)=\vth(u-\eta\p_x)\sum\limits_{k=0}^{N-1}a_k x^k
  }
 \end{array}
 \eq
since $
\vartheta(u-\eta\partial_x)x^k
=\sum_{\ell=0}^{k}\binom{k}{\ell}
  x^{k-\ell}(-\eta)^\ell\vartheta^{(\ell)}(u)
=(x-\eta\partial_u)^k\vartheta(u)
=\psi_k(x,u)$.
The degree of $B$ does not exceed $N-1$.
The coefficients $a_k,b_k$ are functions of the dynamical variables.
Relations (\ref{q209}) take the form
 \beq\label{q212}
 {\boxed{
 \begin{array}{c}
  \displaystyle{
A(q_j,{\tilde p}_j)=B(q_j,{\tilde p}_j)=0\,,\qquad 1\leq j\leq N\,,
  }
 \\ \ \\
  \displaystyle{
\sum_{j=1}^N r_j\psi_k(q_j,{\tilde p}_j)=0\,,\qquad
\sum_{j=1}^N s_j\psi_k(q_j,{\tilde p}_j+\sigma)=0\,,\qquad
0\leq k\leq N-1\,.
  }
 \end{array}
 }}
 \eq
\paragraph{Remark on genericity assumptions.}
For $N\geq2$ and $\eta\neq0$ we work on the open set used in
Proposition~\ref{prop_reduction} and take $(p_i-p_j)/c\notin\widetilde\Lambda$
for $i\neq j$. By (\ref{q210}) the pole positions $\widetilde p_j$ are then
distinct modulo $\widetilde\Lambda$. To check the normalization $a_{N-1}=1$ in (\ref{q211}),
choose distinct $q_j$ and divide row $i$ of $T$ by $R^{i-1}$ in the
Vandermonde limit (\ref{q2031}). At the limiting zero $u=-p_a/c$,
the left null vector is given by the coefficients of $\prod_{j\neq a}(x-q_j)$.
This polynomial is monic, so the normalization is admissible at each nearby
zero for sufficiently large $R$. Identity (\ref{q109}) then extends from this
nonempty open set by meromorphic continuation.

\subsection{An identity for the polynomials and right null vectors}

Simplicity of a zero of the determinant ($D(u_0)=0$, $D'(u_0)\neq 0$)
implies that $T(u_0)$ has rank $N-1$.
Therefore its adjugate at $u_0$ and $v_0$ is a rank-one matrix\footnote{
Since $T(u_0)\,\operatorname{adj}T(u_0)=\operatorname{adj}T(u_0)T(u_0)=(\det T)(u_0)1_N=0$,
each column (row) of $\operatorname{adj}T(u_0)$ belongs to the right (left)
nullspace of $T(u_0)$. These nullspaces are one-dimensional, and hence
$\operatorname{rank}\operatorname{adj}T(u_0)=1$.}
 \beq\label{q213}
 \begin{array}{c}
  \displaystyle{
\operatorname{adj}T(u_0)=\kappa r\otimes a^{\mathsf t}\,,\qquad
\operatorname{adj}T(v_0)=\kappa' s \otimes b^{\mathsf t}
  }
 \end{array}
 \eq
with nonzero coefficients $\kappa,\kappa'$.
Using the differentiation formula
$\p_\zeta \det T(u)
=\tr\Big(\operatorname{adj}T(u)\,\p_\zeta T(u)\Big)$, we obtain
 \beq\label{q2131}
 \begin{array}{c}
  \displaystyle{
\left.\p_\zeta D(u)\right|_{u=u_0}
=\kappa a^{\mathsf t}\Big(\left.\p_\zeta T(u)\right|_{u=u_0}\Big)r\,,
\qquad
\left.\p_\zeta D(v)\right|_{v=v_0}
=\kappa' b^{\mathsf t}\Big(\left.\p_\zeta T(v)\right|_{v=v_0}\Big)s\,,
  }
 \end{array}
 \eq
where we used $\tr(r a^{\mathsf t}M)=a^{\mathsf t}Mr$.
For a fixed spectral parameter, the variables $p_j,q_j$ enter only the
$j$-th column of $T$. The values $u=u_0$ or $v=v_0$ are substituted after
differentiation. Thus (\ref{q2131}) gives
 \beq\label{q214}
 \begin{array}{c}
  \displaystyle{
\left.\p_{q_j}D(u)\right|_{u=u_0}
=\kappa r_j\left.A_x(x,u)\right|_{x=q_j,\,u={\tilde p}_j}\,,
\qquad
\left.\p_{p_j}D(u)\right|_{u=u_0}=\frac{\kappa r_j}{c}
\left.A_u(x,u)\right|_{x=q_j,\,u={\tilde p}_j}\,,
  }
 \\ \ \\
  \displaystyle{
\left.\p_{q_j}D(v)\right|_{v=v_0}
=\kappa' s_j\left.B_x(x,u)\right|_{x=q_j,\,u={\tilde p}_j}\,,
\qquad
\left.\p_{p_j}D(v)\right|_{v=v_0}=\frac{\kappa' s_j}{c}
\left.B_u(x,u)\right|_{x=q_j,\,u={\tilde p}_j}\,,
  }
 \end{array}
 \eq
where $A_x,A_u,B_x,B_u$ denote partial derivatives with respect to the
independent variables $x,u$.
Substitution of (\ref{q214}) into the definition of the bracket
(\ref{q103}) gives
 \beq\label{q215}
 \begin{array}{c}
  \displaystyle{
\{D(u),D(v)\}\Big|_{u=u_0,\,v=v_0}
=\sum_{j=1}^N\Big(
\p_{p_j}D(u)\,\p_{q_j}D(v)-\p_{q_j}D(u)\,\p_{p_j}D(v)
\Big)\Big|_{u=u_0,\,v=v_0}=
  }
 \\ \ \\
  \displaystyle{
=\frac{\kappa\kappa'}{c}\sum_{j=1}^N r_js_j
\left.\bigl(A_u(x,u)B_x(x,u)-A_x(x,u)B_u(x,u)\bigr)\right|_{x=q_j,\,u={\tilde p}_j}\,.
  }
 \end{array}
 \eq
Thus, under the genericity assumptions, the original Poisson commutativity
statement is reduced to the following identity for $A,B,r,s$ defined by
(\ref{q209})--(\ref{q212}):
 \beq\label{q216}
 \begin{array}{c}
  \displaystyle{
\boxed{\quad
\sum_{j=1}^N r_js_j
\left.\Bigl(A_u(x,u)B_x(x,u)-A_x(x,u)B_u(x,u)\Bigr)\right|_{x=q_j,\,u={\tilde p}_j}=0\,.
\quad}
  }
 \end{array}
 \eq
This identity is equivalent to (\ref{q201}) and hence, by
Proposition~\ref{prop_reduction}, to (\ref{q109}).

%%%%%%%%%%%%%%%%%%%%%%%%%%%%%%%%%%%%%%%%%%%%%%%%%%%%%%%%%%%%%%%%%%%%%%%%%%%%%%%%%%%%%%%%%%
\section{Construction of the function \texorpdfstring{$\Phi_A$}{Phi\_A}}\label{sec4}
\setcounter{equation}{0}
The problem has thus been reduced to (\ref{q216}). We now derive
(\ref{q216}) from conditions (\ref{q212}). These conditions already suggest
an interpolation method: summation with weights $s_j$ annihilates any
linear combination of $\psi_k(q_j,{\tilde p}_j+\sigma)$.
The aim is therefore to express the summand in (\ref{q216}) in this form.

The function $\Phi_A$ will be constructed so that its principal parts contain
the coefficients $r_j$ and the derivative $A_x$. After restriction to
$A=0$ and multiplication by $B$, the singularities at the pole positions
of $\Phi_A$ will cancel. The value of the product at each such point will
give the expression $r_j(A_uB_x-A_xB_u)$ appearing in (\ref{q216}).
We will then show that this product is a linear combination of the
shifted functions $\psi_k$.

\subsection{A formula for \texorpdfstring{$\Phi_A$}{Phi\_A} in terms of the Kronecker function}
\paragraph{The interpolation kernel.}
To construct the kernel explicitly, we use the elliptic Kronecker
function \cite{Weil}:
 \beq\label{q303}
 \begin{array}{c}
  \displaystyle{
\phi(u,\xi)=\frac{\vartheta'(0)\vartheta(u+\xi)}{\vartheta(u)\vartheta(\xi)}\,,
\qquad E_1(u)=\frac{\vartheta'(u)}{\vartheta(u)}\,,\qquad
E_1'(u)=-\wp(u)+\frac{\vartheta'''(0)}{3\vartheta'(0)}\,.
  }
 \end{array}
 \eq
All functions correspond to the lattice ${\tilde\Lambda}$.
Define $K_k(\delta,u)$ as the coefficients of the Laurent expansion of
$e^{\delta \xi/\eta}\phi(u,-\xi)$ in $\xi$:
 \beq\label{q304}
 \begin{array}{c}
  \displaystyle{
e^{\delta \xi/\eta}\phi(u,-\xi)=-\frac{1}{\xi}+\sum\limits_{j=0}^\infty \xi^j K_j(\delta,u)\,.
  }
 \end{array}
 \eq
In particular, writing $X=\delta/\eta-E_1(u)$, we have
 \beq\label{q305}
 \begin{array}{c}
  \displaystyle{
K_0=-X\,,\qquad K_1=\frac{\wp(u)-X^2}{2}\,,\qquad
K_2=\frac{-X^3+3X\wp(u)-\wp'(u)}{6}\,.
  }
 \end{array}
 \eq
All subsequent $K_j$ are also finite polynomials in $X,\wp,\wp'$ and the
invariants $g_2,g_3$ of the equation $\wp'^2=4\wp^3-g_2\wp-g_3$.

The relation between (\ref{q304}) and the functions $\psi_k$ in
(\ref{q1051}) is
 \beq\label{q3051}
 \begin{array}{c}
  \displaystyle{
\left.
\eta^{k}\partial_\xi^k
\Bigl(e^{x\xi/\eta}\vartheta(u-\xi)\Bigr)
\right|_{\xi=0}
=
(x-\eta\partial_u)^k\vartheta(u)
=
\psi_k(x,u)\,,
  }
  \\ \ \\
   \displaystyle{
e^{\delta\xi/\eta}\phi(u,-\xi)
=
-\frac{\vartheta'(0)}
{\vartheta(u)\vartheta(\xi)}
\,e^{\delta\xi/\eta}\vartheta(u-\xi)\,.
  }
 \end{array}
 \eq

Define the following function, which will be called the interpolation
kernel by analogy with the Cauchy kernel and the Lagrange interpolation
formula:
 \beq\label{q306}
 \begin{array}{c}
  \displaystyle{
\boxed{\quad
\mathcal K_A(x,u;y,v)=
\sum_{j=0}^{N-2}\frac{\eta^j}{j+1}\,
A_y^{(j+1)}(y,v)\,K_j(x-y,u-v)\,,
\quad}
  }
 \end{array}
 \eq
where $A_y^{(j+1)}(y,v)=\p_y^{j+1}A(y,v)$.
Explicit examples of the polynomials and kernel for $N=2$ and $N=3$ are
given in Appendices~A and B, see (\ref{a2040}),
(\ref{a205}) and (\ref{q309}), (\ref{q310}).

The roots of $A(x,u)=0$ will be denoted by $x_\alpha(u)$ and regarded as
locally chosen functions of $u$. Near a point $(y,v)$ with $A(y,v)=0$
and $A_x(y,v)\neq0$, the corresponding root depends holomorphically on $u$.
Analytic continuation may permute the roots, so their numbering is
in general local.

\paragraph{Properties of the kernel.}
We will show that $\mathcal K_A$ has the following properties.
\begin{enumerate}
\item It is polynomial in $x$ of degree at most $N-1$ and meromorphic in $u$.
For fixed $x$, its possible poles in $u$ are simple and lie in
$v+{\tilde\Lambda}$.
\item If $A(y_0,v)=0$, then near $u=v$ it has the expansion
 \beq\label{q301}
 \begin{array}{c}
  \displaystyle{
\mathcal K_A(x,u;y_0,v)
=\frac{1}{u-v}\frac{A(x,v)}{x-y_0}+O(1)\,.
  }
 \end{array}
 \eq
Since $A(y_0,v)=0$, the ratio $A(x,v)/(x-y_0)$ is a polynomial.
Its value at $x=y_0$ is $\left.A_x(x,v)\right|_{x=y_0}$, while it vanishes
at the other roots of $A(x,v)$. Thus, after substituting $x=x_\alpha(u)$,
the principal part survives only on the branch satisfying
$x_\alpha(v)=y_0$.
% This property allows the principal parts of $\Phi_A$
% to be prescribed independently at selected points, as in (\ref{q324}).
\item For any fixed $y,v$, without assuming $A(y,v)=0$, we have
 \beq\label{q302}
 \begin{array}{c}
  \displaystyle{
\mathcal K_A(x-2\pi\imath\eta,u+\tilde\tau;y,v)=\mathcal K_A(x,u;y,v)\,,
  }
 \\ \ \\
  \displaystyle{
\mathcal K_A(x,u+1;y,v)=\mathcal K_A(x,u;y,v)\,.
  }
 \end{array}
 \eq
These properties agree with the quasiperiodicity of $\psi_k$ in
(\ref{q202}).
\end{enumerate}

Formula (\ref{q306}) contains exactly $N-1$ terms. By definition
(\ref{q304}), the coefficient $K_j$ is polynomial in its first argument
of degree at most $j+1$. Hence the degree of the kernel in $x$ does not
exceed $N-1$.

Definition (\ref{q304}) and the properties of the Kronecker function give
 \beq\label{q311}
 \begin{array}{c}
  \displaystyle{
K_k(\delta-2\pi\imath\eta,u+\tilde\tau)=K_k(\delta,u)\,,\qquad
K_k(\delta,u+1)=K_k(\delta,u)\,,
  }
 \\ \ \\
  \displaystyle{
\res_{u=0}K_k(\delta,u)=\frac{\delta^k}{\eta^k k!}\,.
  }
 \end{array}
 \eq
The first two equalities in (\ref{q311}) imply (\ref{q302}).
For the residue, use
$\res\limits_{u=0}e^{\delta \xi/\eta}\phi(u,-\xi)=e^{\delta \xi/\eta}$.
Thus
 \beq\label{q313}
 \begin{array}{c}
  \displaystyle{
\res_{u=v}\mathcal K_A(x,u;y,v)
=\sum_{k=0}^{N-2}\frac{\eta^k}{k+1}\,A_y^{(k+1)}(y,v)
\frac{(x-y)^k}{\eta^k k!}
=\sum_{k=0}^{N-2}\frac{A_y^{(k+1)}(y,v)}{(k+1)!}(x-y)^k\,.
  }
 \end{array}
 \eq
The factor $\eta^k/(k+1)$ in (\ref{q306}) is chosen so that taking the
residue produces the coefficient $1/(k+1)!$.
Since $A(x,v)$ is a polynomial of degree at most $N-1$, its Taylor
expansion in the first argument is finite and exact:
 \beq\label{q314}
 \begin{array}{c}
  \displaystyle{
A(x,v)
=A(y,v)+\sum_{l=1}^{N-1}
\frac{\p_y^l A(y,v)}{l!}(x-y)^l\,,
  }
 \\ \ \\
  \displaystyle{
\frac{A(x,v)-A(y,v)}{x-y}
=\sum_{k=0}^{N-2}\frac{\p_y^{k+1}A(y,v)}{(k+1)!}(x-y)^k\stackrel{(\ref{q313})}{=}\res_{u=v}\mathcal K_A(x,u;y,v)\,.
  }
 \end{array}
 \eq
Choose a root $y_0$ satisfying $A(y_0,v)=0$ and substitute $y=y_0$:
 \beq\label{q315}
 \begin{array}{c}
  \displaystyle{
\res_{u=v}\mathcal K_A(x,u;y_0,v)
=\sum_{k=0}^{N-2}\frac{1}{(k+1)!}
\left.\p_y^{k+1}A(y,v)\right|_{y=y_0}(x-y_0)^k
=\frac{A(x,v)}{x-y_0}\,.
  }
 \end{array}
 \eq
In (\ref{q315}), $x$ is an independent variable. The residue is the
coefficient of $(u-v)^{-1}$ and does not depend on $u$.
Together with the absence of higher-order poles, (\ref{q315}) proves
the required expansion (\ref{q301}).

Let us explain the substitution of roots of $A(x,u)=0$.
Write $r(x)=A(x,v)/(x-y_0)$, still assuming $A(y_0,v)=0$.
This is a polynomial satisfying
 \beq\label{q316}
 \begin{array}{c}
  \displaystyle{
r(y_0)=\left.A_x(x,v)\right|_{x=y_0}\,,\qquad
r(x)=0\quad\text{if }A(x,v)=0\,,\quad x\neq y_0\,.
  }
 \end{array}
 \eq
The first equality follows by expanding $A(x,v)$ at $y_0$.
The apparent singularity of the ratio at $x=y_0$ is removable.
If the roots of $A(x,v)$ are simple, the corresponding roots $x_\alpha(u)$
depend holomorphically on $u$ near $v$. Substituting $x=x_\alpha(u)$
into (\ref{q301}) gives
 \beq\label{q317}
 \begin{array}{c}
  \displaystyle{
\mathcal K_A(x_\alpha(u),u;y_0,v)
=\frac{r(x_\alpha(v))}{u-v}+O(1)\,.
  }
 \end{array}
 \eq
Thus, on the branch with $x_\alpha(v)=y_0$, the residue is
$\left.A_x(x,v)\right|_{x=y_0}$, whereas on the other branches the function
is regular at $u=v$. This is the property used in the construction of
$\Phi_A$.
Explicit examples for $N=2$ and $N=3$ are given in
Appendices~A and B, see (\ref{q319}) and (\ref{q321}).

\paragraph{Relation to Lagrange interpolation.}
The construction of $\mathcal K_A$ is related to ordinary Lagrange
interpolation. Suppose that, for fixed $v$, the polynomial $A(x,v)$ has
simple roots $y_1,\ldots,y_{N-1}$. Then
 \beq\label{q3241}
 \begin{array}{c}
  \displaystyle{
L_\beta(y_\alpha)=\delta_{\alpha\beta}\quad\text{for}\quad
L_\beta(x)=
\frac{A(x,v)}{(x-y_\beta)A_x(y_\beta,v)}\,.
  }
 \end{array}
 \eq
Hence a polynomial $f$ of degree at most $N-2$ is recovered from its values
at these roots:
 \beq\label{q3242}
 \begin{array}{c}
  \displaystyle{
f(x)=\sum_{\beta=1}^{N-1}f(y_\beta)L_\beta(x).
  }
 \end{array}
 \eq
Our kernel has an analogous property for residues. By construction,
 \beq\label{q3243}
 \begin{array}{c}
  \displaystyle{
\mathcal K_A(x,u;y_\beta,v)
=\frac{A(x,v)}{(x-y_\beta)(u-v)}+O(1)
=\frac{A_x(y_\beta,v)L_\beta(x)}{u-v}+O(1).
  }
 \end{array}
 \eq
Let $x_\alpha(u)$ be the roots of $A(x,u)=0$, holomorphic in $u$ near $v$
and satisfying $x_\alpha(v)=y_\alpha$. Then
 \beq\label{q3244}
 \begin{array}{c}
  \displaystyle{
\frac{\mathcal K_A(x_\alpha(u),u;y_\beta,v)}
{A_x(y_\beta,v)}
=\frac{\delta_{\alpha\beta}}{u-v}+O(1)
  }
 \end{array}
 \eq
or
 \beq\label{q3245}
 \begin{array}{c}
  \displaystyle{
\res\limits_{u=v}
\frac{\mathcal K_A(x,u;y_\beta,v)}
{A_x(x,v)|_{x=y_\beta}}
=
\frac{A(x,v)}
{(x-y_\beta)A_x(x,v)|_{x=y_\beta}}
=
L_\beta(x)\,.
  }
 \end{array}
 \eq
Thus, after substituting $x=x_\beta(u)$, the
normalized
 kernel has residue
$1$ at $u=v$. On substituting $x=x_\alpha(u)$ with $\alpha\neq\beta$,
it is regular at $u=v$.

\paragraph{The function \texorpdfstring{$\Phi_A$}{Phi\_A}.}
We now use the points $(q_j,{\tilde p}_j)$ and coefficients $r_j$ from
(\ref{q212}). Define the following polynomial in $x$:
 \beq\label{q323}
 \begin{array}{c}
  \displaystyle{
\boxed{\quad \Phi_A(x,u)=-\sum_{j=1}^N r_j
\mathcal K_A(x,u;q_j,{\tilde p}_j)\,.\quad}
  }
 \end{array}
 \eq
If $A_x(q_j,\widetilde p_j)\neq0$, the implicit function theorem gives a
unique holomorphic root $x^{(j)}(u)$ of $A(x,u)=0$ near $\widetilde p_j$
with $x^{(j)}(\widetilde p_j)=q_j$.
Substitute $y_0=q_j$ and $v={\tilde p}_j$ into (\ref{q315}).
Since the remaining ${\tilde p}_i$ are distinct from ${\tilde p}_j$
modulo ${\tilde\Lambda}$, we obtain
 \beq\label{q324}
 \begin{array}{c}
  \displaystyle{
\Phi_A(x^{(j)}(u),u)
=-\frac{r_j\left.A_x(x,{\tilde p}_j)\right|_{x=q_j}}{u-{\tilde p}_j}+O(1)\,.
  }
 \end{array}
 \eq
On the other finite branches of $A(x,u)=0$, $\Phi_A$ is regular above
$u=\widetilde p_j$.

\subsection{Main properties of the function \texorpdfstring{$\Phi_A$}{Phi\_A}}\label{sec42}
For a polynomial $P$ in its first argument, define its divided difference by
\beq\label{q4210}
 \begin{array}{c}
 \displaystyle{
 (\Delta_yP)(X,v)=\frac{P(X,v)-P(y,v)}{X-y}\,.}
 \end{array}
\eq
The quotient is polynomial in $X,y$. With this notation, (\ref{q314}) reads
%In $P(x-\eta\partial_z,v)f(z)$,
%the derivatives act only on $f(z)$.
%
\beq\label{q42101}
 \begin{array}{c}
 \displaystyle{
\res_{u=v}\mathcal K_A(x,u;y,v)=\Delta_y A(x,v)\,.
 }
 \end{array}
\eq
The following observation will be applied to each pair of arguments of a kernel.
\begin{lemma}\label{l421}
Fix $\beta\in\mathbb C$ and let $P(x,u)$ be a polynomial of degree at most
$m$ in $x$, with coefficients entire in $u$. If
\beq\label{q4214}
 \begin{array}{c}
 \displaystyle{
 P(x,u+1)=-P(x,u)\,,}
 \\ \ \\
 \displaystyle{
 P(x-2\pi\imath\eta,u+\tilde\tau)
 =-e^{-\pi\imath\tilde\tau-2\pi\imath(u+\beta)}P(x,u)\,,}
 \end{array}
\eq
then $P(x,u)=\sum_{k=0}^{m}c_k\psi_k(x,u+\beta)$ with constants $c_k$
independent of $x,u$. Here $\psi_k=(x-\eta\partial_u)^k\vartheta(u)$ for every $k\geq0$.
\end{lemma}
\begin{proof}
The coefficient of $x^m$ divided by $\vartheta(u+\beta)$ is doubly periodic
(this is the highest power in $x$, and it does not
change under $x\to x-2\pi\imath\eta$).
Its only possible pole modulo $\tilde\Lambda$ is simple, so its residue
vanishes and the quotient is constant. Subtract this constant times
$\psi_m(x,u+\beta)$, whose leading coefficient is $\vartheta(u+\beta)$.
By (\ref{q202}) the difference still satisfies (\ref{q4214}).
Descending induction gives the expansion.
\end{proof}

\begin{predl}\label{lem2}
Under (\ref{q212}) there are constants $d_0,\ldots,d_{N-1}$, independent
of $x,u$, such that
\beq\label{q503}
 \begin{array}{c}
 \displaystyle{
 \Phi_A(x,u)B(x,u)=\sum_{k=0}^{N-1}d_k\psi_k(x,u+\sigma)
 \quad\bmod A(x,u)\,,\qquad d_{N-1}=0\,.}
 \end{array}
\eq
The congruence is in the polynomial variable $x$ over the field of
meromorphic functions of $u$. More explicitly,
\beq\label{q504}
\boxed{
 \begin{array}{c}
 \displaystyle{
 \Phi_A(x,u)B(x,u)=\sum_{k=0}^{N-2}d_k\psi_k(x,u+\sigma)
                        +A(x,u)\Phi^{(\sigma)}_B(x,u)\,,}
 \end{array}
 }
\eq
where
\beq\label{q5041}
 \begin{array}{c}
 \displaystyle{
\Phi^{(\sigma)}_B(x,u)=-\sum_{j=1}^{N}r_j\,\mathcal K^{(\sigma)}_B(x,u;q_j,\tilde p_j)
}
 \end{array}
\eq
and
\beq\label{q4220}
 \begin{array}{c}
 \displaystyle{
 \mathcal K^{(\sigma)}_B(x,u;y,v)=
 \Big[(\Delta_yB)(x-\eta\partial_z,v)\phi(u-v,z)\Big]_{z=\sigma}\,.}
 \end{array}
\eq
\end{predl}
\begin{proof}
Consider the polynomial
\beq\label{q4215}
 \begin{array}{c}
 \displaystyle{
 R(x,u;y,v)=B(x,u)\mathcal K_A(x,u;y,v)-A(x,u)\mathcal K^{(\sigma)}_B(x,u;y,v)\,.}
 \end{array}
\eq
Its only possible poles are simple and lie on $u-v\in\tilde\Lambda$.
By (\ref{q42101}), $\res_{u=v}\mathcal K_A=(\Delta_yA)(x,v)$.
The corresponding residue of $\mathcal K^{(\sigma)}_B$ is
$(\Delta_yB)(x,v)$ by (\ref{q4220}), since $\res_{u=v}\phi(u-v,z)=1$ is independent of $z$.
Consequently,
\beq\label{q4216}
 \boxed{
 \phantom{\Bigg|}
 \begin{array}{c}
 \displaystyle{
 \res_{u=v}R(x,u;y,v)
 =\frac{A(x,v)B(y,v)-B(x,v)A(y,v)}{x-y}\,.}
 \end{array}
 \phantom{\Bigg|}
 }
\eq
The numerator vanishes at $x=y$, so the right-hand side has degree
at most $N-2$ in $x$. At $(y,v)=(q_j,\tilde p_j)$ it vanishes identically
in $x$ by (\ref{q212}).

We record the quasiperiodicity in both pairs of variables. A unit shift
of either $u$ or $v$ changes the sign of $R$, and
\beq\label{q4217}
 \begin{array}{c}
 \displaystyle{
 R(x-2\pi\imath\eta,u+\tilde\tau;y,v)
 =-e^{-\pi\imath\tilde\tau-2\pi\imath(u+\sigma)}R(x,u;y,v)\,,}
 \\ \ \\
 \displaystyle{
 R(x,u;y-2\pi\imath\eta,v+\tilde\tau)
 =-e^{-\pi\imath\tilde\tau-2\pi\imath v}R(x,u;y,v)\,.}
 \end{array}
\eq
Indeed, both shifts preserve $K_\ell(x-y,u-v)$ by (\ref{q311}). In (\ref{q306})
the multiplier of $\partial_y^{\ell+1}A(y,v)$ equals that of $A(y,v)$,
since it is independent of $y$. Thus the two multipliers of $\mathcal K_A$
are $1$ and $-e^{-\pi\imath\tilde\tau-2\pi\imath v}$.
For $\mathcal K^{(\sigma)}_B$ we use the shift of the divided difference, obtained
from (\ref{q202}) and (\ref{q4210}), together with
\beq\label{q42171}
 \begin{array}{c}
 \displaystyle{
 (\Delta_{y-2\pi\imath\eta}B)(X,v+\tilde\tau)
 =-e^{-\pi\imath\tilde\tau-2\pi\imath(v+\sigma)}
   (\Delta_yB)(X+2\pi\imath\eta,v)\,,}
 \\ \ \\
 \displaystyle{
 (x\pm2\pi\imath\eta-\eta\partial_z)\bigl(e^{\pm2\pi\imath z}f(z)\bigr)
 =e^{\pm2\pi\imath z}(x-\eta\partial_z)f(z)\,.}
 \end{array}
\eq
Under the shift $u\to u+\ti\tau$, $\phi(u-v,z)$ acquires the factor
$e^{-2\pi\imath z}$. The lower signs in the second line then give the
multiplier $e^{-2\pi\imath\sigma}$ at $z=\sigma$. Under the shift in $v$,
the factor is $e^{2\pi\imath z}$ and the upper signs apply. The multiplier is
$-e^{-\pi\imath\tilde\tau-2\pi\imath(v+\sigma)}e^{2\pi\imath\sigma}
=-e^{-\pi\imath\tilde\tau-2\pi\imath v}$. Both products
$B\mathcal K_A$ and $A\mathcal K^{(\sigma)}_B$ therefore have the multipliers
in (\ref{q4217}).

At each point $(q_j,\tilde p_j)$ the vanishing residue in (\ref{q4216})
removes the simple pole in $u$ for every $x$:
$
\operatorname*{res}_{u=\widetilde p_j}R(x,u;q_j,\widetilde p_j)=0
$.
 The shift laws in $x,u$
give the same cancellation at every translate of $\tilde p_j$.
Consequently, the polynomial
\beq\label{q4218}
 \begin{array}{c}
 \displaystyle{
 F(x,u)=-\sum_{j=1}^{N}r_jR(x,u;q_j,\tilde p_j)
       =\Phi_A(x,u)B(x,u)-A(x,u)\Phi^{(\sigma)}_B(x,u)}
 \end{array}
\eq
has coefficients entire in $u$. To bound its degree in $x$, fix $u$ and
write $F_m(y,v)=C_{x^m}(R(x,u;y,v))$. This time we use (\ref{q4216}) at
arbitrary $y,v$. %Since $(u-v)^{-1}=-(v-u)^{-1}$,
It gives
\beq\label{q42181}
 \begin{array}{c}
 \displaystyle{
 \res_{v=u}F_m(y,v)=
 -C_{x^m}\!\left(\frac{A(x,u)B(y,u)-B(x,u)A(y,u)}{x-y}\right)
 =0\,,\qquad m\geq N-1\,.
 }
 \end{array}
\eq
The last equality uses the degree bound $N-2$ for the quotient.
Thus $F_m$ is regular at $v=u$, and the shift laws in $y,v$ give regularity
at all its possible poles. Moreover, $\deg_y F_m\leq N-1$. Indeed, the
two factors $\partial_y^{\ell+1}A(y,v)$ and $K_\ell(x-y,u-v)$ in
(\ref{q306}) have degrees at most $N-\ell-2$ and $\ell+1$ in $y$,
and $\deg_y\Delta_yB\leq N-2$ in (\ref{q4220}).

The multiplier $-e^{-\pi\imath\tilde\tau-2\pi\imath v}$ in the second line
of (\ref{q4217}) is independent of $x$, so each coefficient $F_m(y,v)$ has
the same multiplier. In the variables $y,v$, the multiplier in (\ref{q4214})
is $-e^{-\pi\imath\tilde\tau-2\pi\imath(v+\beta)}$. Thus for $m\geq N-1$
we apply Lemma~\ref{l421} with $\beta=0$ and obtain
\beq\label{q42182}
 \begin{array}{c}
 \displaystyle{
 F_m(y,v)=\sum_{l=0}^{N-1}c_{m l}(u)\psi_l(y,v)\,.
 }
 \end{array}
\eq
%
%The coefficients may depend on the fixed $u$ and are common for all substitutions
%$y=q_j$, $v=\ti p_j$, $j=1,...,N$.
%The substitution in (\ref{q4218}) gives
For fixed $u$, the coefficients $c_{m l}(u)$ are independent of
$y$ and $v$. Evaluating (\ref{q42182}) at $(y,v)=(q_j,\tilde p_j)$
and using (\ref{q4218}) gives
\beq\label{q4219}
 \begin{array}{c}
 \displaystyle{
 C_{x^m}(F)=-\sum_{j=1}^{N}r_jF_m(q_j,\tilde p_j)
 =-\sum_{l=0}^{N-1}c_{m l}(u)
      \sum_{j=1}^{N}r_j\psi_l(q_j,\tilde p_j)=0\,,\qquad m\geq N-1\,.}
 \end{array}
\eq
Each inner sum vanishes by the right null-vector relation $T(u_0)r=0$
in (\ref{q212}). Hence $\deg_x F\leq N-2$. Now apply Lemma~\ref{l421}
in $x,u$ to $F$ itself. Its coefficients are entire in $u$ by (\ref{q4218}),
and its multiplier from the first line of (\ref{q4217}) agrees with
(\ref{q4214}) for $\beta=\sigma$. Thus
$F(x,u)=\sum_{k=0}^{N-2}d_k\psi_k(x,u+\sigma)$ with $d_k$ independent of
$u$. Substitution in (\ref{q4218}) proves (\ref{q504}), with $d_{N-1}=0$
in (\ref{q503}).
\end{proof}

On a root $x=x_\alpha(u)$ the term $A\Phi^{(\sigma)}_B$ in (\ref{q504}) vanishes
as a meromorphic function of $u$. At a pole position the product is
evaluated by first substituting this root and then taking the limit.
The equality $d_{N-1}=0$ uses the normalization (\ref{q323}).
Adding a constant $C$ to $\Phi_A$ adds $Cb_k$ to each $d_k$.
The remaining coefficients can be computed at any regular $\bar u$ with
$\vartheta(\bar u+\sigma)\neq0$ by expanding $F(x,\bar u)$ in the triangular
basis $\psi_k(x,\bar u+\sigma)$, starting with the coefficient of $x^{N-2}$.
Explicit coefficients for $N=2,3$ are given in (\ref{q515}),
(\ref{q522}) and (\ref{q5222}).

\paragraph{Behaviour on the diverging root.}
%The two highest coefficients of $A(x,u)$ are $\vartheta(u)$ and
%$a_{N-2}\vartheta(u)-(N-1)\eta\vartheta'(u)$.
%At $(w,u)=(0,0)$ the polynomial $w^{N-1}A(1/w,u)$ has a simple zero in $w$.
%The implicit function theorem gives $w(u)=\frac{u}{(N-1)\eta}+O(u^2)$, hence
There is a unique diverging root
\beq\label{q410}
 \begin{array}{c}
 \displaystyle{
 x_\infty(u)=\frac{(N-1)\eta}{u}+O(1)\,,\qquad u\rightarrow0\,.
 }
 \end{array}
\eq
%
%For the estimate of $\Phi_A$ near $u=0$, take $\widetilde p_j\notin\widetilde\Lambda$
%for all $j$. The estimate follows from the degree bound (\ref{q4219}).
%Indeed, replace $B$ in (\ref{q4215})--(\ref{q4218}) by the test polynomial
%$J(x,u)=\psi_{N-1}(x,u+\sigma)$. The proof of (\ref{q4219}) applies to every
%such polynomial since the degree bound in (\ref{q4216}) holds for arbitrary
%$y,v$. The resulting $F$ has degree at most $N-2$ and is regular near
%$u=0$, since the possible poles are at $\tilde p_j+\tilde\Lambda$.
%On the root, $F=\Phi_A J$ and $J(x_\infty(u),u)/x_\infty(u)^{N-1}
%\rightarrow\vartheta(\sigma)\neq0$. Consequently,
%
It can be shown that
\beq\label{q325}
 \begin{array}{c}
 \displaystyle{
 \Phi_A(x_\infty(u),u)=O(u)\,,\qquad u\rightarrow0\,.
 }
 \end{array}
\eq
%
%

%%%%%%%%%%%%%%%%%%%%%%%%%%%%%%%%%%%%%%%%%%%%%%%%%%%%%%%%%%%%%%%%%%%%%%%%%%%%%%%%%%%%%%%%%%
\section{Completion of the proof}\label{sec5}
\setcounter{equation}{0}

To prove (\ref{q216}), evaluate $F=\Phi_A B-A\Phi^{(\sigma)}_B$ from (\ref{q4218})
at $(q_j,\widetilde p_j)$. Since the pole positions are distinct, only the
$j$-th summands of $\Phi_A$ and $\Phi^{(\sigma)}_B$ contribute to their residues at
$u=\widetilde p_j$. Set $x=q_j$ in the residue formulas preceding
(\ref{q4216}). Using $(\Delta_yP)(y,v)=P_x(y,v)$ for $P=A,B$ gives
\beq\label{q6001}
 \begin{array}{c}
 \displaystyle{
 \res_{u=\widetilde p_j}\Phi_A(q_j,u)=-r_j A_x(q_j,\widetilde p_j)\,,
 \qquad
 \res_{u=\widetilde p_j}\Phi^{(\sigma)}_B(q_j,u)=-r_j B_x(q_j,\widetilde p_j)\,.
 }
 \end{array}
\eq
Both functions have at most a simple pole. Since $A(q_j,\widetilde p_j)=B(q_j,\widetilde p_j)=0$,
the constant term of $F(q_j,u)$ at $u=\widetilde p_j$ is
\beq\label{q6002}
 \begin{array}{c}
 \displaystyle{
 F(q_j,\widetilde p_j)=r_j(A_uB_x-A_xB_u)(q_j,\widetilde p_j)\,.
 }
 \end{array}
\eq
When $A_x(q_j,\widetilde p_j)\neq0$, this value can also be computed along
the local root $x^{(j)}(u)$. Differentiating $A(x^{(j)}(u),u)=0$ and
$B(x^{(j)}(u),u)$ with respect to $u$ gives
 \beq\label{q601}
 \begin{array}{c}
  \displaystyle{
\left.\frac{{\rm d} x^{(j)}(u)}{{\rm d} u}\right|_{u={\tilde p}_j}
=-\left.\frac{A_u(x,u)}{A_x(x,u)}\right|_{x=q_j,\,u={\tilde p}_j}\,,
  }
 \\ \ \\
  \displaystyle{
\left.\frac{{\rm d}}{{\rm d} u}B(x^{(j)}(u),u)\right|_{u={\tilde p}_j}
=\left.\left(B_u(x,u)-\frac{A_u(x,u)}{A_x(x,u)}B_x(x,u)\right)
\right|_{x=q_j,\,u={\tilde p}_j}\,.
  }
 \end{array}
 \eq
Since $B(q_j,{\tilde p}_j)=0$, the right-hand side of the second line
is the coefficient of $u-{\tilde p}_j$ in the expansion of
$B(x^{(j)}(u),u)$. Multiplication by the principal part of $\Phi_A$ from
(\ref{q324}) gives
 \beq\label{q602}
 \begin{array}{c}
  \displaystyle{
\lim_{u\rightarrow {\tilde p}_j}\Phi_A(x^{(j)}(u),u)B(x^{(j)}(u),u)
=r_j\left.\bigl(A_uB_x-A_xB_u\bigr)(x,u)\right|_{x=q_j,\,u={\tilde p}_j}\,.
  }
 \end{array}
 \eq
The limit is taken after substituting $x=x^{(j)}(u)$.
It exists because the zero of $B$ cancels the pole of $\Phi_A$.
On the other hand, substitution of the same root into (\ref{q503}) gives
 \beq\label{q603}
 \begin{array}{c}
  \displaystyle{
\lim_{u\rightarrow {\tilde p}_j}\Phi_A(x^{(j)}(u),u)B(x^{(j)}(u),u)
=\sum_{k=0}^{N-1}d_k\psi_k(q_j,{\tilde p}_j+\sigma)\,.
  }
 \end{array}
 \eq
By (\ref{q504}), $F(q_j,\widetilde p_j)$ is a linear combination of
$\psi_k(q_j,\widetilde p_j+\sigma)$ with the same coefficients $d_k$ for
every $j$. Multiplying the value of $F$ at each node by $s_j$ and summing gives
 \beq\label{q604}
 \begin{array}{c}
  \displaystyle{
\sum_{j=1}^N r_js_j
\left.\bigl(A_uB_x-A_xB_u\bigr)(x,u)\right|_{x=q_j,\,u={\tilde p}_j}
=\sum_{k=0}^{N-1}d_k
\left(\sum_{j=1}^N s_j\psi_k(q_j,{\tilde p}_j+\sigma)\right)
=0\,.
  }
 \end{array}
 \eq
The last equality follows from the second family of linear relations
in (\ref{q212}). This proves (\ref{q216}), to which the original problem
was reduced. In turn, (\ref{q216}) proves (\ref{q201}).
Proposition~\ref{prop_reduction} then proves\footnote{
For completeness, when $N=1$ we have
$\mH(u)=\vth(u+p_1/c)/\vth(p_1/c)$, while for $\eta=0$ and arbitrary $N$,
$\mH(u)=\prod_{j=1}^N\vth(u+p_j/c)/\vth(p_j/c)$.
In both cases the assertion is immediate.}
Theorem~\ref{thm1}, namely Poisson commutativity (\ref{q109}).

%%%%%%%%%%%%%%%%%%%%%%%%%%%%%%%%%%%%%%%%%%%%%%%%%%%%%%%%%%%%%%%%%%%%%%%%%%%%%%%%%%%%%%%%%%
\section{Trigonometric dependence on coordinates}\label{sec6}
\setcounter{equation}{0}
The proof of (\ref{q00694}) for the elliptic--trigonometric
Koroteev--Shakirov system is largely analogous to the proof for rational
dependence on coordinates. We therefore give a brief account of the main
formulas and statements.
\subsection{Formulation in terms of a determinant}
Consider the ordinary Vandermonde matrix $\Xi_{k+1,j}=x_j^k$,
$0\leq k\leq N-1$. Set
 \beq\label{q801}
 \begin{array}{c}
  \displaystyle{
x_j=e^{q_j}\,,\qquad t=e^{-2\pi\imath\eta}\,,\qquad
P=\sum_{j=1}^Np_j\,,\qquad \{p_i,x_j\}=\delta_{ij}x_j\,.
  }
 \end{array}
 \eq
In terms of the odd theta function, the matrix (\ref{q00692})
takes the form
 \beq\label{q804}
 \begin{array}{c}
  \displaystyle{
\boxed{\phantom{\Bigg|}\quad
\psi_k^{\rm trig}(x,u)=x^k\vartheta(u-k\eta)\,,\qquad
T^{\rm trig}_{k+1,j}(u)
=\psi_k^{\rm trig}\left(x_j,u+\frac{p_j}{c}\right)\,.
\quad}
 \phantom{\Bigg|} }
 \end{array}
 \eq
Its determinant and normalized ratio satisfy
 \beq\label{q805}
 \begin{array}{c}
  \displaystyle{
D^{\rm trig}(u)=\det T^{\rm trig}(u)\,,\qquad
\mH^{\rm trig}(u)=\frac{D^{\rm trig}(u)}{D^{\rm trig}(0)}\,,\qquad
\mH_{\rm trig}(u)=e^{\pi\imath Nu}\mH^{\rm trig}(u)\,.
  }
 \end{array}
 \eq
The last equality follows from (\ref{q102}) and relates this notation
to (\ref{q00693}).

\begin{theorem}\label{t801}
For any $N\geq1$ and any fixed $u,v$, the following meromorphic identity
holds:
 \beq\label{q807}
 \begin{array}{c}
  \displaystyle{
\boxed{\phantom{\Big|}\quad \{\mH^{\rm trig}(u),\mH^{\rm trig}(v)\}=0\,.\quad\phantom{\Big|}}
  }
 \end{array}
 \eq
\end{theorem}

Quasiperiodicity of $\vartheta$ and homogeneity of the determinant in
$x_j$ give
 \beq\label{q811}
 \begin{array}{c}
  \displaystyle{
\{P,D^{\rm trig}(u)\}=\frac{N(N-1)}2D^{\rm trig}(u)\,,
\qquad \{P,\mH^{\rm trig}(u)\}=0\,,
  }
 \\ \ \\
  \displaystyle{
D^{\rm trig}(u+1)=(-1)^ND^{\rm trig}(u)\,,
  }
 \\ \ \\
  \displaystyle{
D^{\rm trig}(u+\tilde\tau)
=(-1)^Ne^{-2\pi\imath(Nu+P/c)
+\pi\imath\eta N(N-1)-\pi\imath N\tilde\tau}D^{\rm trig}(u)\,.
  }
 \end{array}
 \eq
Thus the reduction in Proposition~\ref{prop_reduction} still applies.
It suffices to prove
 \beq\label{q813}
 \begin{array}{c}
  \displaystyle{
\left.\{D^{\rm trig}(u),D^{\rm trig}(v)\}\right|_{u=u_0,\,v=v_0}=0\,,
\qquad D^{\rm trig}(u_0)=D^{\rm trig}(v_0)=0\,,\quad
u_0\not\equiv v_0\pmod{\tilde\Lambda}\,.
  }
 \end{array}
 \eq
The additional terms arising from the bracket with the quasiperiodicity
factor vanish at zeros of $D^{\rm trig}$ by the first formula in
(\ref{q811}).

\subsection{The interpolation identity}

Choose null vectors and introduce shifted arguments:
 \beq\label{q816}
 \begin{array}{c}
  \displaystyle{
a^{\mathsf t}T^{\rm trig}(u_0)=0\,,\quad T^{\rm trig}(u_0)r=0\,,
\qquad b^{\mathsf t}T^{\rm trig}(v_0)=0\,,\quad T^{\rm trig}(v_0)s=0\,,
  }
 \\ \ \\
  \displaystyle{
a=(a_0,\ldots,a_{N-1})^{\mathsf t}\,,\qquad a_{N-1}=1\,,
\qquad \tilde p_j=u_0+\frac{p_j}{c}\,,\qquad \sigma=v_0-u_0\,.
  }
 \end{array}
 \eq
The trigonometric analogues of the polynomials $A,B$ are
 \beq\label{q817}
 \begin{array}{c}
  \displaystyle{
A(x,u)=\sum_{k=0}^{N-1}a_k\psi_k^{\rm trig}(x,u)\,,\qquad
B(x,u)=\sum_{k=0}^{N-1}b_k\psi_k^{\rm trig}(x,u+\sigma)\,.
  }
 \end{array}
 \eq
The relations for the null vectors are equivalent to
 \beq\label{q818}
 \begin{array}{c}
  \displaystyle{
A(x_j,\tilde p_j)=B(x_j,\tilde p_j)=0\,,\qquad 1\leq j\leq N\,,
  }
 \\ \ \\
  \displaystyle{
\sum_{j=1}^Nr_j\psi_k^{\rm trig}(x_j,\tilde p_j)=0\,,\qquad
\sum_{j=1}^Ns_j\psi_k^{\rm trig}(x_j,\tilde p_j+\sigma)=0\,,
\quad 0\leq k\leq N-1\,.
  }
 \end{array}
 \eq
For $N\geq2$ we work on the open set used in the reduction to
(\ref{q813}), where $D^{\rm trig}(0)\neq0$ and the zeros of
$D^{\rm trig}$ are simple. We take the pole positions $\tilde p_j$
to be pairwise distinct modulo $\tilde\Lambda$ and assume
\beq\label{q809}
 \begin{array}{c}
  \displaystyle{
 k\eta\notin\tilde\Lambda\,,\qquad
 \sigma-k\eta\notin\tilde\Lambda\,,
 \qquad 1\leq k\leq N-1\,.
  }
 \end{array}
\eq
This open set is nonempty. Indeed, at $\eta=0$,
\beq\label{q8091}
 \begin{array}{c}
  \displaystyle{
 D^{\rm trig}(u)=\prod_{i<j}(x_j-x_i)
 \prod_{j=1}^N\vartheta(u+p_j/c)\,.
  }
 \end{array}
\eq
Choose distinct $x_j$ and pairwise incongruent $p_j/c$ outside
$\tilde\Lambda$. The zeros at $\eta=0$ are simple, and the above
conditions hold for all sufficiently small nonzero $\eta$.

Using the Kronecker function (\ref{q303}), define the kernel
 \beq\label{q828}
 \begin{array}{c}
  \displaystyle{
\boxed{\quad
\mathcal K_A^{\rm trig}(x,u;y,v)
=\sum_{k=1}^{N-1}x^k\phi(u-v,-k\eta)
\sum_{l=k}^{N-1}a_l y^{l-k}\vartheta(v-l\eta)\,.
\quad}
  }
 \end{array}
 \eq
It is invariant under $(x,u)\rightarrow(tx,u+\tilde\tau)$ and
$u\rightarrow u+1$, has zero constant term in $x$, and has residue
 \beq\label{q829}
 \begin{array}{c}
  \displaystyle{
\res_{u=v}\mathcal K_A^{\rm trig}(x,u;y,v)
=x\,\frac{A(x,v)-A(y,v)}{x-y}\,.
  }
 \end{array}
 \eq
The right-hand side is understood as a polynomial. Set
 \beq\label{q833}
 \begin{array}{c}
  \displaystyle{
\Phi_A(x,u)=-\sum_{j=1}^Nr_j
\mathcal K_A^{\rm trig}(x,u;x_j,\tilde p_j)\,,\qquad \Phi_A(0,u)=0\,.
  }
 \end{array}
 \eq
If $A_x(x_j,\tilde p_j)\neq0$, there is a unique root $x^{(j)}(u)$
holomorphic near $\tilde p_j$ and satisfying $x^{(j)}(\tilde p_j)=x_j$.
Substitution gives
 \beq\label{q834}
 \begin{array}{c}
  \displaystyle{
\Phi_A(x^{(j)}(u),u)
=-\frac{r_jx_j A_x(x_j,\tilde p_j)}{u-\tilde p_j}+O(1)\,.
  }
 \end{array}
 \eq
On the other finite branches, $\Phi_A$ is regular at $u=\tilde p_j$.

\begin{predl}\label{l802}
There exist constants $d_0,\ldots,d_{N-1}$, independent of $x,u$, such that
\beq\label{q844}
 \begin{array}{c}
 \displaystyle{
 \Phi_A(x,u)B(x,u)=\sum_{k=0}^{N-1}d_k\psi_k^{\rm trig}(x,u+\sigma)
 \quad\bmod A(x,u)\,,\qquad d_0=0\,.
 }
 \end{array}
\eq
More precisely,
\beq\label{q8614}
 \begin{array}{c}
 \displaystyle{
 \Phi_A(x,u)B(x,u)=\sum_{k=1}^{N-1}d_k x^k\vartheta(u+\sigma-k\eta)
                     + A(x,u)\Phi^{(\sigma)}_B(x,u)\,,}
 \end{array}
\eq
where
\beq\label{q8615}
 \begin{array}{c}
 \displaystyle{
\Phi^{(\sigma)}_B(x,u)=-\sum_{j=1}^{N}r_j\mathcal K^{(\sigma),\mathrm{trig}}_B(x,u;x_j,\tilde p_j)
 }
 \end{array}
\eq
and
\beq\label{q8610}
 \begin{array}{c}
 \displaystyle{
 \mathcal K^{(\sigma),\mathrm{trig}}_B(x,u;y,v)=
 \sum_{k=1}^{N-1}x^k\phi(u-v,\sigma-k\eta)
       \sum_{l=k}^{N-1} b_l y^{l-k}\vartheta(v+\sigma-l\eta)\,.}
 \end{array}
\eq
\end{predl}
\begin{proof}
The counterpart of (\ref{q4220}) is (\ref{q8610}).
The residue of $\mathcal K^{(\sigma),\mathrm{trig}}_B(x,u;y,v)$ at $u=v$ is $x(\Delta_yB)(x,v)$. Define
\beq\label{q8611}
 \begin{array}{c}
 \displaystyle{
 R^{\rm trig}(x,u;y,v)=B(x,u)\mathcal K_A^{\rm trig}(x,u;y,v)
                         -A(x,u)\mathcal K^{(\sigma),\mathrm{trig}}_B(x,u;y,v)\,.}
 \end{array}
\eq
Its quasiperiodicity in the two pairs of variables is given by
\beq\label{q8612}
 \begin{array}{c}
 \displaystyle{
 R^{\rm trig}(tx,u+\tilde\tau;y,v)
 =-e^{-\pi\imath\tilde\tau-2\pi\imath(u+\sigma)}R^{\rm trig}(x,u;y,v)\,,}
 \\ \ \\
 \displaystyle{
 R^{\rm trig}(x,u;ty,v+\tilde\tau)
 =-e^{-\pi\imath\tilde\tau-2\pi\imath v}R^{\rm trig}(x,u;y,v)\,.}
 \end{array}
\eq
Unit shifts of $u$ or $v$ change the sign. For example, under the
second shift each term in (\ref{q8610}) acquires the factor
$-t^{\ell-k}e^{-\pi\imath\tilde\tau-2\pi\imath(v+\sigma-\ell\eta)}
e^{2\pi\imath(\sigma-k\eta)}=-e^{-\pi\imath\tilde\tau-2\pi\imath v}$.
Under the first shift its factor is
$t^k e^{-2\pi\imath(\sigma-k\eta)}=e^{-2\pi\imath\sigma}$.
By (\ref{q829}) the only possible poles of $R^{\rm trig}$ are simple,
with diagonal residue
\beq\label{q8613}
 \begin{array}{c}
 \displaystyle{
 \res_{u=v}R^{\rm trig}(x,u;y,v)
 =x\,\frac{A(x,v)B(y,v)-B(x,v)A(y,v)}{x-y}\,.}
 \end{array}
\eq
This polynomial has degree at most $N-1$ in $x$. At $(y,v)=(x_j,\tilde p_j)$
it vanishes by (\ref{q818}). Hence
$F(x,u)=-\sum_jr_jR^{\rm trig}(x,u;x_j,\tilde p_j)$ is entire in $u$.

For the multiplicative shift, a polynomial $P(y,v)$ in $y$ with
coefficients entire in $v$ and with the transformation laws of $\psi_\ell^{\rm trig}(y,v+\beta)$ has a particularly
simple expansion. The coefficient of $y^\ell$ transforms as
$\vartheta(v+\beta-\ell\eta)$, so their ratio is constant by the argument
of Lemma~\ref{l421}. For fixed $u$ and $m>N-1$, the coefficient of $x^m$ in
$R^{\rm trig}$ is entire in $v$ by (\ref{q8613}). It has degree at most
$N-2$ in $y$ by (\ref{q828}) and (\ref{q8610}). Hence it is a linear
combination of $\psi_\ell^{\rm trig}(y,v)$, with coefficients independent
of $y,v$. Summation with the weights $r_j$ annihilates this combination
by (\ref{q818}). Thus $\deg_x F\leq N-1$. Also $F(0,u)=0$, since both
kernels have zero constant term in $x$.
Applying the same coefficient argument to $F$ in the variables $x,u$
now gives the exact identity (\ref{q8614})-(\ref{q8615}).
This proves (\ref{q844}).
\end{proof}

For the branch calculations in the examples, the leading coefficients
of $A$ in (\ref{q817}) give (for the branch expansions below, assume that $a_0a_1a_{N-2}\ne0$)
\beq\label{q838}
 \begin{array}{c}
 \displaystyle{
 u_*=(N-1)\eta\,,\quad x_\infty(u)=-\frac{a_{N-2}\vartheta(\eta)}{\vartheta'(0)}\frac{1}{u-u_*}+O(1)\,,
\quad
 x_0(u)=-\frac{a_0\vartheta'(0)}{a_1\vartheta(-\eta)}u+O(u^2)\,.}
 \end{array}
\eq
%
%The first expansion follows by solving $w^{N-1}A(1/w,u)=0$ near
%$(w,u)=(0,u_*)$, and the second by solving $A(x,u)=0$ near $(0,0)$.
In each case the zero in the polynomial variable is simple. It is also easy to show that
the function $\Phi_A(x_\infty(u),u)$ is regular at $u=u_*$.
%
%\begin{predl}\label{l801}
%The function $\Phi_A(x_\infty(u),u)$ is regular at $u=u_*$.
%\end{predl}
%\begin{proof}
%In (\ref{q8611}) take $J(x,u)=x^{N-1}\vartheta(u+\sigma-(N-1)\eta)$ in place
%of $B$. The degree bound $\deg_x F\leq N-1$ follows from
%(\ref{q8613}) and the relations for $r$ exactly as above. Its coefficients
%are regular at $u_*$ because the pole positions are distinct from $u_*$.
%On the diverging root $F=\Phi_A J$ and $J(x_\infty(u),u)/x_\infty(u)^{N-1}
%\rightarrow\vartheta(\sigma)\neq0$. The ratio $F/J$ is therefore bounded.
%\end{proof}
%%
%
Examples for $N=2$ and $N=3$ are given in Appendices~A
and~B, see (\ref{q854})--(\ref{q857}) and
(\ref{q858})--(\ref{q859}).

\subsection{Completion of the proof and the rational limit}

As in Section~\ref{sec3}, the equalities
$\operatorname{adj}T^{\rm trig}(u_0)=\kappa r a^{\mathsf t}$ and
$\operatorname{adj}T^{\rm trig}(v_0)=\kappa' s b^{\mathsf t}$ give
 \beq\label{q821}
 \begin{array}{c}
  \displaystyle{
\left.\{D^{\rm trig}(u),D^{\rm trig}(v)\}\right|_{u=u_0,\,v=v_0}
=\frac{\kappa\kappa'}{c}\sum_{j=1}^Nr_js_jx_j
\left.(A_uB_x-A_xB_u)\right|_{x=x_j,\,u=\tilde p_j}\,.
  }
 \end{array}
 \eq
The factor $x_j$ comes from the bracket (\ref{q801}).
As in Section~\ref{sec5}, we evaluate $F=\Phi_A B-A\Phi^{(\sigma)}_B$ at
$(x_j,\tilde p_j)$ by keeping $x=x_j$ fixed. Since the pole positions
are pairwise distinct modulo $\tilde\Lambda$, only the $j$-th summands
of $\Phi_A$ and $\Phi^{(\sigma)}_B$ contribute to their residues at $u=\tilde p_j$.
By (\ref{q829}), (\ref{q833}), (\ref{q8610}) and the expression for
$\Phi^{(\sigma)}_B$ following (\ref{q8614}), we obtain
 \beq\label{q8211}
 \begin{array}{c}
  \displaystyle{
  \res_{u=\tilde p_j}\Phi_A(x_j,u)
  =-r_jx_j A_x(x_j,\tilde p_j)\,,\qquad
  \res_{u=\tilde p_j}\Phi^{(\sigma)}_B(x_j,u)
  =-r_jx_j B_x(x_j,\tilde p_j)\,.
  }
 \end{array}
 \eq
Both poles are at most simple. Since
$A(x_j,\tilde p_j)=B(x_j,\tilde p_j)=0$ by (\ref{q818}), the constant
term of $\Phi_A B-A\Phi^{(\sigma)}_B$ at $x=x_j$, $u=\tilde p_j$ is
 \beq\label{q8212}
 \begin{array}{c}
  \displaystyle{
 F(x_j,\tilde p_j)
 =r_jx_j(A_uB_x-A_xB_u)(x_j,\tilde p_j)\,.
  }
 \end{array}
 \eq
On the other hand, the exact identity (\ref{q8614}) gives
 \beq\label{q8213}
 \begin{array}{c}
  \displaystyle{
 F(x_j,\tilde p_j)
 =\sum_{k=1}^{N-1}d_k\psi_k^{\rm trig}(x_j,\tilde p_j+\sigma)\,.
  }
 \end{array}
 \eq
If $A_x(x_j,\tilde p_j)\neq0$, the same value can also be obtained
along the local root $x^{(j)}(u)$ through $(x_j,\tilde p_j)$.
Indeed, $F=\Phi_A B$ along this root away from the pole, and $F$ is
regular at $(x_j,\tilde p_j)$. Hence
 \beq\label{q864}
 \begin{array}{c}
  \displaystyle{
  \lim_{u\rightarrow\tilde p_j}
  \Phi_A(x^{(j)}(u),u)B(x^{(j)}(u),u)
  =r_jx_j(A_uB_x-A_xB_u)(x_j,\tilde p_j)\,.
  }
 \end{array}
 \eq
Multiplying the two expressions for $F(x_j,\tilde p_j)$ obtained at
fixed $x_j$ by $s_j$, summing over $j$, and using (\ref{q818}), we obtain
%
%Hence
%
 \beq\label{q865}
 \begin{array}{c}
  \displaystyle{
\sum_{j=1}^Nr_js_jx_j
\left.(A_uB_x-A_xB_u)\right|_{x=x_j,\,u=\tilde p_j}
=\sum_{k=1}^{N-1}d_k\sum_{j=1}^Ns_j
\psi_k^{\rm trig}(x_j,\tilde p_j+\sigma)=0\,.
  }
 \end{array}
 \eq
The last equality follows from (\ref{q818}). This proves (\ref{q813})
and then Theorem~\ref{t801}.
%The genericity assumptions are removed by meromorphic continuation.
%
The proof is first carried out on a nonempty open set of the dynamical
variables and the parameter $\eta$. After clearing the denominators, the
commutativity identity extends holomorphically in these variables and in $\eta$.
Hence it also holds at the resonant values excluded above, wherever the
Hamiltonians are defined.
For $N=1$ or $\eta=0$, the ratio $\mH^{\rm trig}$ depends only on the
momenta, so commutativity is immediate.

\paragraph{The rational limit.}
For $x=e^{\varepsilon q}$ and $\eta^{\rm trig}=\varepsilon\eta$,
a constant triangular row transformation gives
 \beq\label{q874}
 \begin{array}{c}
  \displaystyle{
\widehat\psi_k^{(\varepsilon)}(q,u)
=\frac1{\varepsilon^k}\sum_{l=0}^k(-1)^{k-l}\binom{k}{l}
e^{\varepsilon lq}\vartheta(u-\varepsilon l\eta)
\ \stackrel{\varepsilon\rightarrow 0}{\longrightarrow}\ (q-\eta\p_u)^k\vartheta(u)=\psi_k(q,u)\,.
  }
 \end{array}
 \eq
The determinant of the row transformation is
$\varepsilon^{-N(N-1)/2}$ and cancels in the ratio.
Thus, for $\widehat T^{(\varepsilon)}_{k+1,j}(u)
=\widehat\psi_k^{(\varepsilon)}(q_j,u+p_j/c)$, we obtain
 \beq\label{q876}
 \begin{array}{c}
  \displaystyle{
\lim_{\varepsilon\rightarrow0}
\frac{\det\widehat T^{(\varepsilon)}(u)}
{\det\widehat T^{(\varepsilon)}(0)}=\frac{D(u)}{D(0)}\,.
  }
 \end{array}
 \eq
%

%%%%%%%%%%%%%%%%%%%%%%%%%%%%%%%%%%%%%%%%%%%%%%%%%%%%%%%%%%%%%%%%%%%%%%%%%%%%%%%%%%%%%%%%%%
\section{Conclusion}\label{sec7}
\setcounter{equation}{0}

We have proved involutivity of the generating functions of Hamiltonians
for the Koroteev--Shakirov system with trigonometric and rational dependence
on particle coordinates:
 \beq\label{q701}
 \begin{array}{c}
  \displaystyle{
\{\mathcal H(u),\mathcal H(v)\}=0\,,
  }
 \end{array}
 \eq
where
 \beq\label{q702}
 \begin{array}{c}
  \displaystyle{
\mathcal H(u)=\frac{D(u)}{D(0)}\,,
  }
 \end{array}
 \eq
and $D(u)$ is the determinant
 \beq\label{q703}
 \begin{array}{c}
  \displaystyle{
  D(u)=\det T(u)
  }
 \end{array}
 \eq
of the $N\times N$ matrix $T(u)$ given by
 \beq\label{q704}
 \begin{array}{c}
  \displaystyle{
T_{ij}(u)=(q_j-\eta\p_u)^{i-1}\vth\Big(u+\frac{p_j}{c}\Big)
  }
 \end{array}
 \eq
for rational dependence on coordinates, and
 \beq\label{q705}
 \begin{array}{c}
  \displaystyle{
T_{ij}(u)=e^{(i-1)q_j}\vth\Big(u-(i-1)\eta+\frac{p_j}{c}\Big)
  }
 \end{array}
 \eq
in the trigonometric case.

\subsection{Integrability}
Fix $\tilde\tau$ with $\operatorname{Im}\tilde\tau>0$, $c\neq0$ and $\eta$.
To prove functional independence of $N$ integrals, we take a limit in the coordinates.

In the rational case, set $q_j=RQ_j$, where $Q_1,\ldots,Q_N$ are pairwise
distinct, and let $R\rightarrow+\infty$.
Extracting the leading power of $R$ from each row of (\ref{q704}) gives
 \beq\label{q706}
 \begin{array}{c}
  \displaystyle{
R^{-N(N-1)/2}\left.D(u)\right|_{q_j=RQ_j}
=\prod_{i<j}(Q_j-Q_i)\prod_{j=1}^{N}
\vartheta\Big(u+\frac{p_j}{c}\Big)+O(R^{-1})\,.
  }
 \end{array}
 \eq
In the trigonometric case, set $e^{q_j}=x_j=R^{j-1}$.
In the permutation expansion of the determinant of (\ref{q705}),
the unique highest power of $R$ comes from the product of diagonal
entries. Hence
 \beq\label{q707}
 \begin{array}{c}
  \displaystyle{
R^{-\sum_{k=0}^{N-1}k^2}
\left.D^{\rm trig}(u)\right|_{x_j=R^{j-1}}
=\prod_{j=1}^{N}\vartheta\Big(u+\frac{p_j}{c}-(j-1)\eta\Big)
+O(R^{-1})\,.
  }
 \end{array}
 \eq
Let $\mathcal H_R(u)$ denote the function (\ref{q702}) after the
corresponding substitution of coordinates. In both cases,
 \beq\label{q708}
 \begin{array}{c}
  \displaystyle{
\lim_{R\rightarrow\infty}\mathcal H_R(u)
=\mathcal H_\infty(u)
=\prod_{j=1}^{N}\frac{\vartheta(u+\alpha_j)}{\vartheta(\alpha_j)}\,,
  }
 \end{array}
 \eq
where $\alpha_j=\frac{p_j}{c}$ in the rational case and
$\alpha_j=\frac{p_j}{c}-(j-1)\eta$ in the trigonometric case.
The factor $e^{\pi\imath Nu}$ in (\ref{q010}) and (\ref{q805}) preserves
the differential rank at fixed $u$.
Choose momenta $p^0$ such that $\alpha_j^0=\alpha_j(p^0)$ satisfy
 \beq\label{q709}
 \begin{array}{c}
  \displaystyle{
\alpha_j^0\notin\tilde\Lambda\,,\qquad
\alpha_i^0-\alpha_j^0\notin\tilde\Lambda
\quad (i\neq j)\,.
  }
 \end{array}
 \eq
Fix the spectral parameters at the zeros of the limiting product for these momenta,
 \beq\label{q710}
 \begin{array}{c}
  \displaystyle{
u_\ell=-\alpha_\ell^0\,,\qquad
\left.\mathcal H_\infty(u_\ell)\right|_{p=p^0}=0\,,
\qquad 1\leq\ell\leq N\,.
  }
 \end{array}
 \eq
Differentiate (\ref{q708}) with $u_\ell$ held fixed. At $p=p^0$ only
the derivative of the vanishing numerator factor contributes, so
 \beq\label{q711}
 \begin{array}{c}
  \displaystyle{
\left.\partial_{p_j}\mathcal H_\infty(u_\ell)\right|_{p=p^0}
=\delta_{\ell j}\,\frac{\vartheta'(0)}{c\,\vartheta(\alpha_\ell^0)}
 \prod_{k\neq\ell}\frac{\vartheta(\alpha_k^0-\alpha_\ell^0)}
                           {\vartheta(\alpha_k^0)}\,.
  }
 \end{array}
 \eq
All diagonal entries are nonzero by (\ref{q709}).
The finite determinant expansions (\ref{q706}) and (\ref{q707}) and the
nonvanishing denominator in (\ref{q708}) give locally uniform convergence
near $p^0$, also for the first momentum derivatives. Hence
 \beq\label{q712}
 \begin{array}{c}
  \displaystyle{
\lim_{R\rightarrow\infty}
\left.\det_{1\leq\ell,j\leq N}
\bigl[\partial_{p_j}\mathcal H_R(u_\ell)\bigr]\right|_{p=p^0}
=\left.\det_{1\leq\ell,j\leq N}
\bigl[\partial_{p_j}\mathcal H_\infty(u_\ell)\bigr]
\right|_{p=p^0}\neq0\,.
  }
 \end{array}
 \eq
The Jacobian is therefore nonzero at $p^0$ for sufficiently large finite $R$.
The functions
 \beq\label{q713}
 \begin{array}{c}
  \displaystyle{
H_\ell(p,q)=\mathcal H(u_\ell)\,,\qquad 1\leq\ell\leq N\,,
  }
 \end{array}
 \eq
are then independent on a dense open set by meromorphicity of this minor.
Together with (\ref{q701}) this gives
 \beq\label{q714}
 \begin{array}{c}
  \displaystyle{
dH_1\wedge\cdots\wedge dH_N\neq0\,,\qquad
\{H_\ell,H_m\}=0\,,\qquad 1\leq\ell,m\leq N\,.
  }
 \end{array}
 \eq
This proves Liouville integrability of both systems.

On the common regular set, the recurrence (\ref{q784}) and the Fourier
expansions (\ref{q719}), (\ref{q7551}) express the functions (\ref{q713})
through the $N$ ratios $I_1/I_0,\ldots,I_N/I_0$ of Appendix~C.
The ratios thus have generic differential rank $N$ by (\ref{q714}) and
the chain rule. Taking Fourier coefficients of
$e^{\pi\imath N(u+v)}\{\mathcal H(u),\mathcal H(v)\}=0$ gives
$\{A_r,A_s\}=0$, hence the ratios $I_r/I_0=A_r/A_0$ also commute.
Their Ruijsenaars--Schneider limits are given in Appendix~C.

\subsection{On the bi-elliptic case}
Set (similar period matrix was used in \cite{BH})
\beq\label{q901}
\Omega=\left(\begin{array}{cc}
N\tau&-N\gamma\\
-N\gamma&\tilde\tau
\end{array}\right)
\eq
and ${\rm Im}\,\Omega>0$ meaning that ${\rm Im}\,\tau>0$, ${\rm Im}\,\tilde\tau>0$ and
$({\rm Im}\,\tau)({\rm Im}\,\tilde\tau)>N({\rm Im}\,\gamma)^2$.
In this domain, the double theta series used below converge absolutely
and locally uniformly together with all derivatives. Thus the subsequent
operations with these series are analytically justified.

For $k=1,\ldots,N$, define
\beq\label{q902}
\begin{array}{c}
\displaystyle{
\Psi_k(X,Y)=\sum_{n\in\mZ}
e^{\pi\imath\tilde\tau n^2+2\pi\imath nY}
\theta_k(X-N\gamma n)\,,
}
\\ \ \\
\displaystyle{
\theta_k(X)=\sum_{j\in\mZ}
\exp\left(\pi\imath N\tau
\left(j+\frac12-\frac{k}{N}\right)^2
+2\pi\imath\left(j+\frac12-\frac{k}{N}\right)
\left(X+\frac N2\right)\right)\,,
}
\end{array}
\eq
that is
\beq\label{a903}
 \begin{array}{c}
  \displaystyle{
\theta_k(X)=\theta{\left[\begin{array}{c}
\frac12-\frac{k}N\\
\frac{N}2
\end{array}
\right]}(X\mid N\tau)\,,
\quad
\theta{\left[\begin{array}{c}
a\\
b
\end{array}
\right]}(z\mid\tau)=\sum_{j\in\mZ}
\exp\left(\pi\imath\tau(j+a)^2+2\pi\imath(j+a)(z+b)\right)\,,
}
 \end{array}
 \eq
where ${\rm Im}(\tau)>0$.
Substituting the series for $\theta_k$ into the expression for $\Psi_k$
in (\ref{q902}) and writing $\alpha_k=\frac12-\frac{k}{N}$ gives
 \beq\label{q9021}
 \begin{array}{c}
  \displaystyle{
\Psi_k(X,Y)=
  }
 \\ \ \\
  \displaystyle{
=\sum_{j,n\in\mZ}
\exp\Big(\pi\imath\big[N\tau(j+\alpha_k)^2
-2N\gamma(j+\alpha_k)n+\tilde\tau n^2\big]+2\pi\imath\big[(j+\alpha_k)(X+N/2)+nY\big]\Big)\,.
  }
 \end{array}
 \eq
The period matrix (\ref{q901}) enters the quadratic form in the exponent:
 \beq\label{q9022}
 \begin{array}{c}
  \displaystyle{
\left(\begin{array}{cc}j+\alpha_k&n\end{array}\right)
\Omega
\left(\begin{array}{c}j+\alpha_k\\n\end{array}\right)
=\left(\begin{array}{cc}j+\alpha_k&n\end{array}\right)
\left(\begin{array}{cc}N\tau&-N\gamma\\-N\gamma&\tilde\tau\end{array}\right)
\left(\begin{array}{c}j+\alpha_k\\n\end{array}\right)=
  }
 \\ \ \\
  \displaystyle{
=N\tau(j+\alpha_k)^2-2N\gamma(j+\alpha_k)n+\tilde\tau n^2\,.
  }
 \end{array}
 \eq
%
%In particular, the off-diagonal entries $-N\gamma$ arise from the shift
%$X-N\gamma n$ in (\ref{q902}).
For the two-dimensional theta function with characteristics, we use
 \beq\label{q9023}
 \begin{array}{c}
  \displaystyle{
\Theta\left[\begin{array}{c}a\\b\end{array}\right](Z\mid\Omega)
=\sum_{m\in\mZ^2}
\exp\Big(\pi\imath(m+a)^{\mathsf t}\Omega(m+a)
+2\pi\imath(m+a)^{\mathsf t}(Z+b)\Big)\,,
  }
 \end{array}
 \eq
where $a,b,Z$ are two-dimensional column vectors.
Comparing (\ref{q9021}) with (\ref{q9023}) for $m=(j,n)^{\mathsf t}$ gives
 \beq\label{q9024}
 \begin{array}{c}
  \displaystyle{
\Psi_k(X,Y)=
\Theta\left[\begin{array}{c}
(\alpha_k,0)^{\mathsf t}\\(N/2,0)^{\mathsf t}
\end{array}\right]
\left(\left(\begin{array}{c}X\\Y\end{array}\right)
\,\Big|\,\Omega\right)\,.
  }
 \end{array}
 \eq
Thus $\theta_k$ is a one-dimensional theta function, whereas $\Psi_k$
is two-dimensional. The condition ${\rm Im}\Omega>0$ for $\Omega$ (\ref{q901}) ensures absolute
convergence of the double series and justifies expanding the nested sum.
At $\gamma=0$, the matrix $\Omega$ becomes diagonal, and $\Psi_k$ factors
into a product of two one-dimensional theta functions.

The quasiperiodicity properties are
\beq\label{q903}
\begin{array}{l}
\displaystyle{\Psi_k(X+N,Y)=(-1)^N\Psi_k(X,Y),\qquad
\Psi_k(X,Y+1)=\Psi_k(X,Y),}\\[5pt]
\displaystyle{\Psi_k(X+N\tau,Y-N\gamma)
=e^{-\pi\imath N\tau-2\pi\imath(X+N/2)}\Psi_k(X,Y),}\\[5pt]
\displaystyle{\Psi_k(X-N\gamma,Y+\tilde\tau)
=e^{-\pi\imath\tilde\tau-2\pi\imath Y}\Psi_k(X,Y)\,.}
\end{array}
\eq
These factors define a line bundle $L$ on the abelian surface
\beq\label{q904}
\mathcal A=\mC^2/\Lambda,\qquad
\Lambda={\rm diag}(N,1)\mZ^2+\Omega\mZ^2\,.
\eq
%
% Its polarization has type $(1,N)$, $c_1(L)^2=2N$, and
%$\dim H^0(\mathcal A,L)=N$.
%%The functions $\Psi_k$ are linearly independent
% their Fourier modes in $X$ belong to distinct classes modulo $\mZ$.
%%and form a basis of $H^0(\mathcal A,L)$.
%
For the elliptic analogue of the Vandermonde matrix
$\Xi_{kj}(z,q)=\theta_k(z+Q-Nq_j)$, where $Q=\sum_jq_j$,
formula (\ref{q0063}) takes the form
\beq\label{q905}
\begin{array}{c}
\displaystyle{
\lambda=e^{2\pi\imath u},\qquad
a(z,u)=\left(z+Q,\ u+\frac{1-\tilde\tau}{2}\right),\qquad
\xi_j=\left(-Nq_j,\frac{p_j}{c}\right),
}\\ \ \\
\displaystyle{
\mathcal T_{kj}(z,e^{2\pi\imath u})=\Psi_k(a(z,u)+\xi_j),\qquad
\mD(z,u):=D(z,e^{2\pi\imath u})
=\det_{k,j}\Psi_k(a(z,u)+\xi_j)\,.
}
\end{array}
\eq
Indeed, at the indicated value of $Y$, the factor
$e^{\pi\imath\tilde\tau n^2+2\pi\imath nY}$ equals
$(-\lambda)^n\omega^{n(n-1)/2}e^{2\pi\imath n p_j/c}$.
Thus this determinant gives precisely the generating function of the
general classical system discussed in the introduction \cite{GZ},
or in (\ref{q0062}):
\beq\label{q906}
\mH(z,e^{2\pi\imath u})=\frac{\mD(z,u)}{\mD(z,0)}\,.
\eq

Extending the explicit interpolation proof of Poisson commutativity to this
case remains an open problem. The quantum problem is the subject of
separate work with V. Rubtsov.
%In a forthcoming joint paper with V. Rubtsov,
%we hope to prove the quantum commutativity conjecture for an arbitrary number of particles with
%both elliptic parameters retained.

%%%%%%%%%%%%%%%%%%%%%%%%%%%%%%%%%%%%%%%%%%%%%%%%%%%%%%%%%%%%%%%%%%%%%%%%%%%%%%%%%%%%%%%%%%

\bigskip

\subsection*{\ \ \ \ \ \ \underline{Main notation:}}
\addcontentsline{toc}{section}{Main notation}

\ \vspace{-2mm}

{\small{
\parskip 4pt plus 1pt

\underline{Variables, parameters and special functions:}

$N$ -- number of particles and size of the matrices $T$ and $\mathcal T$.

$q_j,p_j$ -- canonical coordinates and momenta,
$\{p_i,q_j\}=\delta_{ij}$, as in (\ref{q0111}).

$P=\sum_jp_j$ -- total momentum.

$c\neq0$ -- parameter entering the momentum dependence through $p_j/c$.

$\gamma,\eta$ -- coupling parameters, related by
$\gamma=-2\pi\imath\eta$ in the rational and trigonometric formulas.

$\hbar,\mathsf q$ -- additive and multiplicative quantum shift parameters,
$\mathsf q=e^{2\pi\imath\hbar}$, in Section~\ref{sec2}.

$u,v,w$ -- additive spectral parameters.

$\lambda=e^{2\pi\imath u}$ -- multiplicative spectral parameter.

$z$ -- additional spectral parameter in the elliptic coordinate case,
and second Kronecker argument in (\ref{q4220}).

$x,y$ -- auxiliary polynomial variables in the interpolation construction.

$x_j$ -- multiplicative particle coordinates, with
$x_j=e^{2\pi\imath q_j}$ in the original elliptic convention and
$x_j=e^{q_j}$ in the rescaled trigonometric convention (\ref{q801}).

$t$ -- multiplicative coupling, with $t=e^{2\pi\imath\gamma}$ in the
original elliptic convention and $t=e^\gamma=e^{-2\pi\imath\eta}$
in the trigonometric convention (\ref{q801}).

$\tau,\tilde\tau$ -- elliptic moduli associated with the coordinate and
momentum dependence, respectively.

$\mathfrak p=e^{2\pi\imath\tau}$, $\omega=e^{2\pi\imath\tilde\tau}$ --
the corresponding elliptic parameters in (\ref{q001}).

$\tilde\Lambda=\mZ+\tilde\tau\mZ$ -- period lattice for the momentum
dependence (\ref{q1010}).

$\vartheta(u)=\theta_1(u\mid\tilde\tau)$ -- odd Jacobi theta function
(\ref{q102}). Primes and superscripts $(k)$ denote derivatives with
respect to its argument.

$\theta_\tau(u)=\vartheta(u\mid\tau)$ -- odd Jacobi theta function
with the coordinate modulus, used in Section~\ref{sec2}.

$\theta_{\mathfrak p}(x)$, $\Theta(\lambda)=\theta_\omega(\lambda)$ --
multiplicative theta functions in (\ref{q001}) and (\ref{q101}).

$\phi(u,\xi)$ -- elliptic Kronecker function (\ref{q303}).

$E_1(u)=\vartheta'(u)/\vartheta(u)$, $\wp(u)$ -- logarithmic derivative
of the theta function and Weierstrass function for $\tilde\Lambda$,
related by (\ref{q303}).

\bigskip

\underline{Determinants and the interpolation construction:}

$\widehat{\mathcal O}(\lambda)$, $\widehat H_n$ -- quantum generating
function and normalized Hamiltonians (\ref{q001})--(\ref{q002}).

$L^{\rm RS}(z;\gamma,c)$ -- Ruijsenaars--Schneider Lax matrix (\ref{q0073}).

$\mathcal L(z,\lambda)$ -- matrix generating series (\ref{q0081}).

$\Xi(z,q)$, $g(z)$ -- elliptic Vandermonde and IRF--Vertex matrices
entering the factorization (\ref{q0061}).

$\mathcal T(z,\lambda)$, $D(z,\lambda)$ -- matrix (\ref{q0063}) and
its determinant (\ref{q0062}). Their rational and trigonometric
specializations are denoted by $\mathcal T_{\rm rat}$ and
$\mathcal T_{\rm trig}$.

$\psi_k(x,u)$, $\psi_k^{\rm trig}(x,u)$ -- polynomial basis functions
(\ref{q1051}) and (\ref{q804}).

$T(u)$, $T^{\rm trig}(u)$ -- matrices in terms of the odd theta function
 (\ref{q1052}) and (\ref{q804}).

$D(u)$, $D^{\rm trig}(u)$ -- determinants of these matrices
(\ref{q1053}) and (\ref{q805}).

$\mathcal H(u)$, $\mathcal H^{\rm trig}(u)$ -- generating
functions $D(u)/D(0)$ and $D^{\rm trig}(u)/D^{\rm trig}(0)$.
The functions $\mathcal H_{\rm rat}(u)$ and $\mathcal H_{\rm trig}(u)$
differ by the factor $e^{\pi\imath Nu}$, as in (\ref{q010}) and
(\ref{q805}): $\mathcal H_{\rm rat}(u)=e^{\pi\imath N u}\mathcal H(u)$,
$\mathcal H_{\rm trig}(u)=e^{\pi\imath N u}\mathcal H^{\rm trig}(u)$.

$u_0,v_0$ -- distinct simple zeros of the relevant determinant,
considered modulo $\tilde\Lambda$.

$a,b$ and $r,s$ -- left and right null vectors of $T(u_0),T(v_0)$,
respectively (\ref{q209}). The trigonometric counterparts are defined
in (\ref{q816}).

$\tilde p_j=u_0+p_j/c$, $\sigma=v_0-u_0$ -- shifted momentum arguments
and the difference of the chosen zeros (\ref{q210})--(\ref{q2101}).

$A(x,u),B(x,u)$ -- polynomials constructed from the left null vectors
in (\ref{q211}) and (\ref{q817}).

$A_x,A_u,B_x,B_u$ -- partial derivatives with respect to the indicated
variables.

$x_\alpha(u)$ -- roots of $A(x,u)=0$ at fixed $u$.
The notation $x^{(j)}(u)$ specifies the local branch through
$(q_j,\tilde p_j)$ in the rational case or $(x_j,\tilde p_j)$
in the trigonometric case.

$x_\infty(u)$ -- root diverging at $u=0$ in (\ref{q410}) or at
$u=(N-1)\eta$ in (\ref{q838}). The trigonometric root $x_0(u)$
vanishes at $u=0$.

$K_k(\delta,u)$ -- Laurent coefficients of
$e^{\delta\xi/\eta}\phi(u,-\xi)$ in (\ref{q304}).

$\mathcal K_A(x,u;y,v)$, $\mathcal K_A^{\rm trig}(x,u;y,v)$ --
interpolation kernels (\ref{q306}) and (\ref{q828}).

$\Phi_A(x,u)$ -- auxiliary polynomial defined by the kernel sums
(\ref{q323}) and (\ref{q833}).

$\Delta_yP$ -- divided difference of a polynomial $P$ in its first
argument, defined in (\ref{q4210}).

$\mathcal K^{(\sigma)}_B$, $\mathcal K^{(\sigma),\mathrm{trig}}_B$ -- kernels determining the quotient
$\Phi^{(\sigma)}_B$ in (\ref{q504}) and (\ref{q8614}).

$C_{x^k}$ -- coefficient of $x^k$ in a polynomial.

$\bmod A(x,u)$ -- equality modulo the polynomial $A$ in the variable
$x$, with meromorphic coefficients in $u$, as in (\ref{q503}).

$d_k$ -- coefficients in the interpolation identities (\ref{q503}) and
(\ref{q844}), independent of $x,u$ and of the choice of root.

$\Phi^{(\sigma)}_B(x,u)$ -- polynomial multiplying $A(x,u)$ in (\ref{q504}).

\bigskip

\underline{Notation for the bi-elliptic formulation:}

$\Omega$ -- two-dimensional period matrix (\ref{q901}), with
${\rm Im}\,\Omega>0$.

$\theta_k(X)$, $\Psi_k(X,Y)$ -- one- and two-dimensional theta
functions defined in (\ref{q902}).

$\mathcal A=\mC^2/\Lambda$ -- abelian surface with the lattice
$\Lambda$ in (\ref{q904}).

$L$ -- line bundle on $\mathcal A$ defined by the quasiperiodicity
factors (\ref{q903}).

$a(z,u),\xi_j$ -- two-component arguments in the determinant
representation (\ref{q905}).

$\mathcal D(z,u)=D(z,e^{2\pi\imath u})$ -- determinant in additive
spectral variables (\ref{q905}).

\bigskip

\underline{Notation for the explicit Hamiltonians in Appendix C:}

$q_{ij}=q_i-q_j$ -- coordinate differences.

$\mathcal O(\lambda)$, $\mathcal O_{\rm trig}(\lambda)$ -- classical
generating functions (\ref{q716}) and (\ref{q753}).

$I_r$, $I_r^{\rm trig}$ -- coefficients of $(-\lambda)^r$ in these
generating functions (\ref{q717}) and (\ref{q754}).

$H_r^{\rm rat}=I_r/I_0$, $H_r^{\rm trig}=I_r^{\rm trig}/I_0^{\rm trig}$ --
Hamiltonians (\ref{q718}) and (\ref{q7541}).

$(-1)^rA_r$, $(-1)^rA_r^{\rm trig}$ -- Fourier coefficients in
(\ref{q719}) and (\ref{q7551}).

$P_\eta=P/c-\eta N(N-1)/2$ -- shifted total momentum (\ref{q752}).

$z_j^{[a]}$ -- shifted theta function arguments (\ref{q756}).

$f_{j,k}^{[a]}$, $f_{j,k}^{[a],{\rm trig}}$ -- theta derivatives and
finite differences (\ref{q729}) and (\ref{q757}).

$\mathcal E_N$ -- set of arrays $\varepsilon_{ij}$ satisfying
(\ref{q730}), with degrees $d_i(\varepsilon)$ and $|\varepsilon|$
defined in (\ref{q731}).

$F_a^{(N)}$, $F_a^{(N),{\rm trig}}$ -- finite sums entering the
Hamiltonians (\ref{q732}) and (\ref{q758}).

$C_r^{(N)}$, $C_r^{(N),{\rm trig}}$ -- scalar prefactors
(\ref{q727}) and (\ref{q759}).

$\zeta_N=e^{2\pi\imath/N}$ -- primitive $N$th root of unity
(\ref{q7361}).

$\mathcal T_s$ -- theta function combinations for the trigonometric
$N=3$ Hamiltonians, written explicitly in (\ref{q7782}).

}}

%\newpage

\section{Appendix A: explicit calculations for \texorpdfstring{$N=2$}{N = 2}}\label{sec8}
\def\theequation{A.\arabic{equation}}
\setcounter{equation}{0}

\paragraph{The rational kernel and its poles.}
For $N=2$ the basis in (\ref{q1051}) is
$\psi_0(x,u)=\vartheta(u)$, $\psi_1(x,u)=x\vartheta(u)-\eta\vartheta'(u)$.
The matrix (\ref{q1052}) and its determinant are
 \beq\label{a203}
 \begin{array}{c}
  \displaystyle{
T(u)=\left(\begin{array}{cc}
\vartheta(u+p_1/c)&\vartheta(u+p_2/c)\\[2mm]
q_1\vartheta(u+p_1/c)-\eta\vartheta'(u+p_1/c)&
q_2\vartheta(u+p_2/c)-\eta\vartheta'(u+p_2/c)
\end{array}\right)\,,
  }
 \\ \ \\
  \displaystyle{
D(u)=\det T(u)=(q_2-q_1)\vartheta(u+p_1/c)\vartheta(u+p_2/c)+
  }
 \\ \ \\
  \displaystyle{
+\eta\vartheta'(u+p_1/c)\vartheta(u+p_2/c)
-\eta\vartheta(u+p_1/c)\vartheta'(u+p_2/c)\,.
  }
 \end{array}
 \eq
Choose distinct simple zeros $u_0,v_0$ modulo $\widetilde\Lambda$ and put
$\widetilde p_j=u_0+p_j/c$, $\sigma=v_0-u_0$. We take $\eta\neq0$,
$\widetilde p_1-\widetilde p_2\notin\widetilde\Lambda$ and
$\vartheta(\widetilde p_j)\vartheta(\widetilde p_j+\sigma)\neq0$.
The polynomials (\ref{q211}) are
 \beq\label{a2040}
 \begin{array}{l}
  \displaystyle{
A(x,u)=(x+a_0)\vartheta(u)-\eta\vartheta'(u)\,,\qquad a_1=1\,,
  }
 \\ \ \\
  \displaystyle{
B(x,u)=(b_0+b_1x)\vartheta(u+\sigma)-\eta b_1\vartheta'(u+\sigma)\,.
  }
 \end{array}
 \eq
They vanish at $(q_j,\widetilde p_j)$. The first row of each right
null-vector equation in (\ref{q212}) gives
\beq\label{a204}
 r_1\vartheta(\widetilde p_1)+r_2\vartheta(\widetilde p_2)=0\,,\qquad
 s_1\vartheta(\widetilde p_1+\sigma)+s_2\vartheta(\widetilde p_2+\sigma)=0\,.
\eq
Since $A_y(y,v)=\vartheta(v)$, (\ref{q306}) gives
 \beq\label{a205}
 \begin{array}{c}
  \displaystyle{
\mathcal K_A(x,u;y,v)
=\vartheta(v)\left(E_1(u-v)-\frac{x-y}{\eta}\right)\,.
  }
 \end{array}
 \eq
For $\vartheta(u)\neq0$ the unique root is $x_\infty(u)=\eta E_1(u)-a_0$, and
$x_\infty(\widetilde p_j)=q_j$ for both $j=1,2$.
For $\vartheta(v)\neq0$ and $y=x_\infty(v)$, the pole of $E_1(u-v)$ gives
\beq\label{q319}
 \res_{u=v}\mathcal K_A(x,u;y,v)=\vartheta(v)=\frac{A(x,v)}{x-y}\,.
\eq
Substitution of $q_j=\eta E_1(\widetilde p_j)-a_0$ into (\ref{q323})
and use of (\ref{a204}) cancel the coefficient of $x$. Thus $\Phi_A(x,u)=\Phi_A(u)$, where
 \beq\label{q334}
 \begin{array}{c}
  \displaystyle{
\Phi_A(x,u)=-r_1\vartheta(\widetilde p_1)\bigl(E_1(u-\widetilde p_1)+E_1(\widetilde p_1)\bigr)
-r_2\vartheta(\widetilde p_2)\bigl(E_1(u-\widetilde p_2)+E_1(\widetilde p_2)\bigr)\,.
  }
 \end{array}
 \eq
Both marked points lie on the same root. At each of them
$\res_{u=\widetilde p_j}\Phi_A(u)=-r_j\vartheta(\widetilde p_j)$,
as in (\ref{q324}).

\paragraph{The polynomial identity at a marked point.}
For the polynomials (\ref{a2040}), the rational identity (\ref{q504}) becomes
 \beq\label{q516}
 \begin{array}{c}
  \displaystyle{
\Phi_A(x,u)B(x,u)=d_0\vartheta(u+\sigma)
+A(x,u)\,b_1\Phi_A(x,u)\frac{\vartheta(u+\sigma)}{\vartheta(u)}\,.
  }
 \end{array}
 \eq
The coefficients are
 \beq\label{q515}
 \begin{array}{c}
  \displaystyle{
d_1=0\,,
  }
\qquad
  \displaystyle{
d_0=\eta b_1\Bigl[r_1\vartheta(\widetilde p_1)\wp(\widetilde p_1)+r_2\vartheta(\widetilde p_2)\wp(\widetilde p_2)\Bigr]\,.
  }
 \end{array}
 \eq
Indeed, $\Phi_A(0)=0$ by the oddness of $E_1$, and (\ref{a204}) gives
$\Phi_A'(0)=\sum_{j=1}^2r_j\vartheta(\widetilde p_j)\wp(\widetilde p_j)$.
On $x=x_\infty(u)$ we have
$B(x_\infty(u),u)=\eta b_1\vartheta(\sigma)/u+O(1)$ at $u=0$,
which gives the displayed value of $d_0$.

Substituting $(\Delta_yB)(X,v)=b_1\vartheta(v+\sigma)$ into
(\ref{q5041})--(\ref{q4220}) and comparing the coefficients of $x$
in (\ref{q504}) gives
\beq\label{a244}
 \begin{array}{c}
 \displaystyle{
 \Phi^{(\sigma)}_B(x,u)=-b_1 r_1\vartheta(\widetilde p_1+\sigma)\phi(u-\widetilde p_1,\sigma)
                 -b_1 r_2\vartheta(\widetilde p_2+\sigma)\phi(u-\widetilde p_2,\sigma)
                 =b_1\Phi_A(u)\frac{\vartheta(u+\sigma)}{\vartheta(u)}\,.}
 \end{array}
\eq
At fixed $x=q_j$, $A$ and $B$ vanish at $u=\widetilde p_j$, while the
residues of $\Phi_A$ and $\Phi^{(\sigma)}_B$ there are
$-r_j A_x(q_j,\widetilde p_j)$ and $-r_j B_x(q_j,\widetilde p_j)$.
Taking the constant term in (\ref{q516}) therefore gives, as in (\ref{q6002}),
\beq\label{a223}
 \lim_{u\rightarrow\widetilde p_j}(\Phi_A B-A\Phi^{(\sigma)}_B)(q_j,u)
 =r_j(A_uB_x-A_xB_u)(q_j,\widetilde p_j)
 =d_0\vartheta(\widetilde p_j+\sigma)\,.
\eq
Multiplying by $s_j$ and summing over $j$ gives zero by (\ref{a204}).

\paragraph{The trigonometric construction.}
The trigonometric basis and matrix (\ref{q804}) are
 \beq\label{a230}
 \begin{array}{c}
  \displaystyle{
x_1=e^{q_1}\,,\qquad x_2=e^{q_2}\,,\qquad \psi_0^{\rm trig}(x,u)=\vartheta(u)\,,\qquad \psi_1^{\rm trig}(x,u)=x\vartheta(u-\eta)\,,
  }
 \\ \ \\
  \displaystyle{
T^{\rm trig}(u)=\left(\begin{array}{cc}
\vartheta(u+p_1/c)&\vartheta(u+p_2/c)\\[2mm]
x_1\vartheta(u+p_1/c-\eta)&x_2\vartheta(u+p_2/c-\eta)
\end{array}\right)\,.
  }
 \end{array}
 \eq
Here $u_0,v_0$ are distinct simple zeros of $\det T^{\rm trig}$,
$\widetilde p_j=u_0+p_j/c$ and $\sigma=v_0-u_0$.
We use the genericity assumptions of Section~\ref{sec6}.
With $a_1=1$ the polynomials in (\ref{q817}) are
\beq\label{a231}
\begin{array}{l}
\displaystyle{A(x,u)=a_0\vartheta(u)+x\vartheta(u-\eta)\,,}\\[2mm]
\displaystyle{B(x,u)=b_0\vartheta(u+\sigma)+b_1x\vartheta(u+\sigma-\eta)\,.}
\end{array}
\eq
By (\ref{q818}) both vanish at $(x_j,\widetilde p_j)$. The root and
the kernel (\ref{q828}) are
\beq\label{q854}
 x_\infty(u)=-a_0\frac{\vartheta(u)}{\vartheta(u-\eta)}\,,\qquad
 \mathcal K_A^{\rm trig}(x,u;y,v)=x\vartheta(v-\eta)\phi(u-v,-\eta)\,.
\eq
Thus (\ref{q833}) gives
 \beq\label{a233}
 \begin{array}{c}
  \displaystyle{
\Phi_A(x,u)=-r_1x\vartheta(\widetilde p_1-\eta)\phi(u-\widetilde p_1,-\eta)
-r_2x\vartheta(\widetilde p_2-\eta)\phi(u-\widetilde p_2,-\eta)\,.
  }
 \end{array}
 \eq
The residue on the root is $-r_jx_j\vartheta(\widetilde p_j-\eta)
=-r_jx_j A_x(x_j,\widetilde p_j)$, displaying the factor $x_j$ in (\ref{q834}).
By (\ref{q8614}), $\Phi_A B=d_1x\vartheta(u+\sigma-\eta)+A\Phi^{(\sigma)}_B$, with $d_0=0$.
On $x=x_\infty(u)$, the coefficient follows by taking $u\rightarrow\eta$,
\beq\label{q857}
\begin{array}{c}
\displaystyle{
d_1=b_1\lim_{u\rightarrow\eta}\Phi_A(x_\infty(u),u)
=a_0b_1\sum_{j=1}^2r_j\vartheta(\widetilde p_j)
\bigl(E_1(\widetilde p_j)-E_1(\widetilde p_j-\eta)\bigr)\,.}
\end{array}
\eq

\section{Appendix B: explicit calculations for \texorpdfstring{$N=3$}{N = 3}}\label{sec9}
\def\theequation{B.\arabic{equation}}
\setcounter{equation}{0}

For $N=3$ write $\vartheta_j^{(m)}=\vartheta^{(m)}(u+p_j/c)$
and $\vartheta_j=\vartheta_j^{(0)}$. The rational matrix (\ref{q1052}) is
\beq\label{b203}
T(u)=\left(\begin{array}{ccc}
\vartheta_1 &\vartheta_2 &\vartheta_3\\[2mm]
q_1\vartheta_1-\eta\vartheta'_1&q_2\vartheta_2-\eta\vartheta'_2&q_3\vartheta_3-\eta\vartheta'_3\\[2mm]
q_1^2\vartheta_1-2\eta q_1\vartheta'_1+\eta^2\vartheta''_1&
q_2^2\vartheta_2-2\eta q_2\vartheta'_2+\eta^2\vartheta''_2&
q_3^2\vartheta_3-2\eta q_3\vartheta'_3+\eta^2\vartheta''_3
\end{array}\right)\,.
\eq
Take distinct simple zeros $u_0,v_0$ of $\det T(u)$ modulo $\widetilde\Lambda$,
and put $\widetilde p_j=u_0+p_j/c$ and $\sigma=v_0-u_0$.
We take $\eta\neq0$ and the $\widetilde p_j$ pairwise distinct modulo
$\widetilde\Lambda$. For the branch calculations assume
$\vartheta(\widetilde p_j)A_x(q_j,\widetilde p_j)\neq0$.
With $a_2=1$, the polynomials (\ref{q211}) are
 \beq\label{q309}
 \begin{array}{c}
  \displaystyle{
A(x,u)=(x^2+a_1x+a_0)\vartheta(u)
-\eta(2x+a_1)\vartheta'(u)+\eta^2\vartheta''(u)\,.
  }
 \end{array}
 \eq
 \beq\label{q520}
 \begin{array}{c}
  \displaystyle{
B(x,u)=(b_2x^2+b_1x+b_0)\vartheta(u+\sigma)-
  }
 \\ \ \\
  \displaystyle{
-\eta(2b_2x+b_1)\vartheta'(u+\sigma)
+\eta^2b_2\vartheta''(u+\sigma)\,.
  }
 \end{array}
 \eq
In particular $A(q_j,\widetilde p_j)=B(q_j,\widetilde p_j)=0$
and $T(u_0)r=T(v_0)s=0$ by (\ref{q212}).

\paragraph{The two roots and the residue.}
Substitution of $A_y=(2y+a_1)\vartheta(v)-2\eta\vartheta'(v)$
and $A_{yy}=2\vartheta(v)$ into (\ref{q306}) gives
 \beq\label{q310}
 \begin{array}{c}
  \displaystyle{
\mathcal K_A(x,u;y,v)
=\bigl((2y+a_1)\vartheta(v)-2\eta\vartheta'(v)\bigr)
\left(E_1(u-v)-\frac{x-y}{\eta}\right)+
  }
 \\ \ \\
  \displaystyle{
+\frac{\eta\vartheta(v)}{2}
\left(\wp(u-v)-\left(E_1(u-v)-\frac{x-y}{\eta}\right)^2\right)\,.
  }
 \end{array}
 \eq
The double poles cancel since
$\wp(u-v)-(E_1(u-v)-(x-y)/\eta)^2=2(x-y)/(\eta(u-v))+O(1)$.
For $\vartheta(v)\neq0$ and $A(y,v)=0$ this gives
 \beq\label{q321}
 \begin{array}{c}
  \displaystyle{
A(x,v)=\vartheta(v)(x-y)\bigl(x+y+a_1-2\eta E_1(v)\bigr)\,,
  }
 \\ \ \\
  \displaystyle{
\res_{u=v}\mathcal K_A(x,u;y,v)=\vartheta(v)\bigl(x+y+a_1-2\eta E_1(v)\bigr)=\frac{A(x,v)}{x-y}\,.
  }
 \end{array}
 \eq
At $v=\widetilde p_j$ the two roots are $q_j$ and
$2\eta E_1(\widetilde p_j)-a_1-q_j$. On their local branches (\ref{q324}) gives
 \beq\label{q340}
 \begin{array}{c}
  \displaystyle{
\Phi_A(x^{(j)}(u),u)=-\frac{r_j\vartheta(\widetilde p_j)\bigl(2q_j+a_1-2\eta E_1(\widetilde p_j)\bigr)}{u-\widetilde p_j}+O(1)\,,
  }
 \\ \ \\
  \displaystyle{
\Phi_A(x_\alpha(u),u)=O(1)\,,\qquad x_\alpha(\widetilde p_j)=2\eta E_1(\widetilde p_j)-a_1-q_j\,.
  }
 \end{array}
 \eq
Thus the same quadratic polynomial distinguishes the marked root from the
other root at each of three values of $u$.

\paragraph{The interpolation coefficients.}
Expanding $\Phi_A(x,u)=-\sum_{j=1}^3r_j\mathcal K_A(x,u;q_j,\widetilde p_j)$
with (\ref{q310}), the quadratic coefficient vanishes by
$\sum_{j=1}^3r_j\vartheta(\widetilde p_j)=0$. Using the remaining relations in
(\ref{q212}) gives
\beq\label{q519}
\begin{array}{c}
\displaystyle{
\Phi_A(x,u)=\frac12\sum_{j=1}^{3}r_j\vartheta(\widetilde p_j)
 \Bigl[\eta\bigl(E_1(u-\widetilde p_j)+E_1(\widetilde p_j)\bigr)^2-}\\ \ \\
\displaystyle{
 -2\bigl(x+q_j+a_1-\eta E_1(\widetilde p_j)\bigr)
       \bigl(E_1(u-\widetilde p_j)+E_1(\widetilde p_j)\bigr)
 -\eta\bigl(3\wp(\widetilde p_j)+\wp(u-\widetilde p_j)\bigr)\Bigr]\,.}
\end{array}
\eq
For arbitrary $x$, (\ref{q504}) becomes
\beq\label{q523}
 \Phi_A(x,u)B(x,u)-A(x,u)\Phi^{(\sigma)}_B(x,u)
 =\vartheta(u+\sigma)\bigl[d_0+d_1(x-\eta E_1(u+\sigma))\bigr]\,.
\eq
Both roots give the same $d_0,d_1$, and $d_2=0$. Near $u=0$, one root
tends to $-a_1/2$ and the other has $x_\infty(u)=2\eta/u-a_1/2+O(u)$
by (\ref{q309}). On the latter branch $d_1=b_2\lim_{u\rightarrow0}
x_\infty(u)\Phi_A(x_\infty(u),u)$. Expanding (\ref{q519}) gives
\beq\label{q522}
 d_1=\eta b_2\sum_{j=1}^{3}r_j
 \bigl[A_x(q_j,\widetilde p_j)\wp(\widetilde p_j)
       -\eta\vartheta(\widetilde p_j)\wp'(\widetilde p_j)\bigr]\,.
\eq
On the finite branch, (\ref{q519}) at $u=0$ gives
$\Phi_A(-a_1/2,0)=-2\eta\sum_{j=1}^3 r_j\vartheta(\widetilde p_j)\wp(\widetilde p_j)$.
Hence (\ref{q523}) gives
\beq\label{q5222}
 d_0=\left(\frac{a_1}{2}+\eta E_1(\sigma)\right)d_1
 -2\eta\,\frac{B(-a_1/2,0)}{\vartheta(\sigma)}
 \sum_{j=1}^{3}r_j\vartheta(\widetilde p_j)\wp(\widetilde p_j)\,,
\eq
where $B$ is given by (\ref{q520}). The quotient in (\ref{q523}) is
$\Phi^{(\sigma)}_B(x,u)=-\sum_{j=1}^3r_j\mathcal K^{(\sigma)}_B(x,u;q_j,\widetilde p_j)$.
For the quadratic $B$, (\ref{q4220}) gives
\[
\begin{array}{c}
\displaystyle{
 \mathcal K^{(\sigma)}_B(x,u;y,v)=\vartheta(v+\sigma)\phi(u-v,\sigma)
 \Bigl[b_1+b_2(x+y)-}\\ \ \\
\displaystyle{
 -\eta b_2\bigl(2E_1(v+\sigma)+E_1(u-v+\sigma)-E_1(\sigma)\bigr)\Bigr]\,.}
\end{array}
\]

\paragraph{The trigonometric kernel.}
Set $x_1=e^{q_1}$, $x_2=e^{q_2}$, $x_3=e^{q_3}$.
Here $u_0,v_0$ are chosen as distinct simple zeros of
$D^{\rm trig}(u)=\det T^{\rm trig}(u)$.
For $N=3$, the basis and the matrix (\ref{q804}) are
 \beq\label{b230}
 \begin{array}{c}
  \displaystyle{
\psi_0^{\rm trig}(x,u)=\vartheta(u)\,,\qquad \psi_1^{\rm trig}(x,u)=x\vartheta(u-\eta)\,,\qquad \psi_2^{\rm trig}(x,u)=x^2\vartheta(u-2\eta)\,,
  }
 \\ \ \\
  \displaystyle{
T^{\rm trig}(u)=\left(\begin{array}{ccc}
\vartheta(u+p_1/c)&\vartheta(u+p_2/c)&\vartheta(u+p_3/c)\\[2mm]
x_1\vartheta(u+p_1/c-\eta)&x_2\vartheta(u+p_2/c-\eta)&x_3\vartheta(u+p_3/c-\eta)\\[2mm]
x_1^2\vartheta(u+p_1/c-2\eta)&x_2^2\vartheta(u+p_2/c-2\eta)&x_3^2\vartheta(u+p_3/c-2\eta)
\end{array}\right)\,.
  }
 \end{array}
 \eq
For $a_2=1$, formulas (\ref{q817}), (\ref{q828}) give
 \beq\label{q858}
 \begin{array}{c}
  \displaystyle{
A(x,u)=a_0\vartheta(u)+a_1x\vartheta(u-\eta)+x^2\vartheta(u-2\eta)\,,
  }
 \\ \ \\
  \displaystyle{
B(x,u)=b_0\vartheta(u+\sigma)+b_1x\vartheta(u+\sigma-\eta)+b_2x^2\vartheta(u+\sigma-2\eta)\,.
  }
 \end{array}
 \eq
For $N=3$, the kernel (\ref{q828}) is explicitly
\beq\label{b231}
\begin{array}{c}
\displaystyle{
\mathcal K_A^{\rm trig}(x,u;y,v)=
x\bigl(a_1\vartheta(v-\eta)+y\vartheta(v-2\eta)\bigr)\phi(u-v,-\eta)+}\\ \ \\
\displaystyle{
+x^2\vartheta(v-2\eta)\phi(u-v,-2\eta)\,.}
\end{array}
\eq
For $A(y,v)=0$, the residue formula (\ref{q829}) is verified as follows:
 \beq\label{q859}
 \begin{array}{c}
  \displaystyle{
\res_{u=v}\mathcal K_A^{\rm trig}(x,u;y,v)
=x\bigl(a_1\vartheta(v-\eta)+(x+y)\vartheta(v-2\eta)\bigr)
=\frac{xA(x,v)}{x-y}\,.
  }
 \end{array}
 \eq
For $\vartheta(v-2\eta)\neq0$, the other root is
$-a_1\vartheta(v-\eta)/\vartheta(v-2\eta)-y$.
For distinct roots the residue is $yA_x(y,v)$ on the branch through $y$
and zero on the other branch.
This gives precisely the factor $x_j$ in the principal part (\ref{q834}).

For the multiplicative coordinate, the counterpart of (\ref{q504}) is
(\ref{q8614}). With the basis (\ref{b230}) it reads, for arbitrary $x$,
\[
 \Phi_A(x,u)B(x,u)=d_1x\vartheta(u+\sigma-\eta)
       +d_2x^2\vartheta(u+\sigma-2\eta)+A(x,u)\Phi^{(\sigma)}_B(x,u)\,.
\]
For the polynomial $B$ in (\ref{q858}), the terms $k=1,2$ in
(\ref{q8610}) give
\[
 \begin{array}{c}
 \displaystyle{
 \mathcal K^{(\sigma),\mathrm{trig}}_B(x,u;y,v)=
 x\bigl[b_1\vartheta(v+\sigma-\eta)+b_2y\vartheta(v+\sigma-2\eta)\bigr]
 \phi(u-v,\sigma-\eta)+
 }\\ \ \\
 \displaystyle{
 +b_2x^2\vartheta(v+\sigma-2\eta)\phi(u-v,\sigma-2\eta)\,,
 }\\ \ \\
 \displaystyle{
 \Phi^{(\sigma)}_B(x,u)=-\sum_{j=1}^3r_j\mathcal K^{(\sigma),\mathrm{trig}}_B(x,u;x_j,\widetilde p_j)\,.
 }
 \end{array}
\]
Both $\Phi_A(0,u)$ and $\Phi^{(\sigma)}_B(0,u)$ vanish by (\ref{q833}) and the
displayed formula. Thus the constant coefficient of $\Phi_A B-A\Phi^{(\sigma)}_B$
is $d_0\vartheta(u+\sigma)=0$, so $d_0=0$. The remaining constants can be
read off at any regular $u$ with $\vartheta(u+\sigma-k\eta)\neq0$ as
$d_k=C_{x^k}(\Phi_A B-A\Phi^{(\sigma)}_B)/\vartheta(u+\sigma-k\eta)$ for $k=1,2$.
On either root of $A(x,u)=0$, the terms with $d_1,d_2$ give the value of
$\Phi_A B$.

%%%%%%%%%%%%%%%%%%%%%%%%%%%%%%%%%%%%%%%%%%%%%%%%%%%%%%%%%%

\section{Appendix C: Hamiltonians}\label{sec10}
\def\theequation{C.\arabic{equation}}
\setcounter{equation}{0}

In the rational and trigonometric cases, the generating function of
Hamiltonians is a ratio of determinants of a matrix defined in terms of
the ordinary Jacobi theta function. Thus a family of Hamiltonians can also
be expressed explicitly in terms of one-dimensional theta functions.
Moreover, one can specify a family that reproduces the
Ruijsenaars--Schneider Hamiltonians as ${\rm Im}(\ti\tau)\rightarrow \infty$.
The general formulas (\ref{q736}) and (\ref{q760}) are derived
at the end of this appendix. The derivation combines the quasiperiodicity of
the Koroteev–Shakirov generating function (mentioned in the original paper \cite{KS})
 with the determinant representations of \cite{GZ}. The individual Hamiltonians are extracted by a finite Fourier transform.

\subsection{Rational dependence on coordinates}
Throughout this appendix, $P=\sum_{j=1}^{N}p_j$, $q_{ij}=q_i-q_j$,
$\omega=e^{2\pi\imath\tilde\tau}$ and $\operatorname{Im}\tilde\tau>0$.
For the function (\ref{q0064}), introduce the expansion
 \beq\label{q716}
 \begin{array}{c}
  \displaystyle{
\mathcal O(\lambda):=O'_{\rm rat}(u)
=\sum_{r\in\mZ}(-\lambda)^r I_r\,,\qquad
\lambda=e^{2\pi\imath u}\,.
  }
 \end{array}
 \eq
The sign is included in $(-\lambda)^r$ so that the limiting
Ruijsenaars--Schneider Hamiltonians have the standard form.
Equation (\ref{q0064}) with $\gamma=-2\pi\imath\eta$ gives
 \beq\label{q717}
 \begin{array}{c}
  \displaystyle{
I_r=\sum_{\substack{n_1,\ldots,n_N\in\mZ\\ n_1+\cdots+n_N=r}}
\omega^{\frac12(\sum_j n_j^2-r)}
e^{\frac{2\pi\imath}{c}\sum_j n_jp_j}
\prod_{i<j}\left(1-\frac{2\pi\imath\eta(n_i-n_j)}{q_{ij}}\right)\,.
  }
 \end{array}
 \eq
Set
 \beq\label{q718}
 \begin{array}{c}
  \displaystyle{
H_r^{\rm rat}=\frac{I_r}{I_0}\,,\qquad r\in\mZ\,,\qquad
H_0^{\rm rat}=1\,.
  }
 \end{array}
 \eq
The coefficient of $\lambda^r$ in (\ref{q716}) is $(-1)^r I_r$.
Thus the classical Hamiltonian in the convention of (\ref{q002}) is
$(-1)^r H_r^{\rm rat}$ in this gauge.

Shifting all indices $n_j$ in (\ref{q717}) by one gives
$I_{r+N}=\omega^r e^{2\pi\imath P/c}I_r$ and
$H_N^{\rm rat}=e^{2\pi\imath P/c}$.
In particular, all other coefficients are expressed in terms of
$H_1^{\rm rat},\ldots,H_N^{\rm rat}$:
$H_{r+kN}^{\rm rat}
=\omega^{kr+Nk(k-1)/2}(H_N^{\rm rat})^kH_r^{\rm rat}$,
$0\leq r<N\,,\quad k\in\mZ$.
Thus the generating function produces no additional Hamiltonians.

The relation to the generating function (\ref{q010}) is then
 \beq\label{q719}
 \begin{array}{c}
  \displaystyle{
e^{\pi\imath Nu}\mathcal H(u)
=\frac{\mathcal O(e^{2\pi\imath u})}{\mathcal O(1)}
=\sum_{r\in\mZ}(-1)^r A_r e^{2\pi\imath ru}\,,
\qquad
A_r=\frac{I_r}{\mathcal O(1)}\,,\qquad
H_r^{\rm rat}=\frac{A_r}{A_0}\,.
  }
 \end{array}
 \eq
For $a=0,\ldots,N-1$, set
 \beq\label{q729}
 \begin{array}{c}
  \displaystyle{
f_{j,k}^{[a]}=
\vartheta^{(k)}\left(
\frac{p_j}{c}-\frac{P}{Nc}-\frac12+\frac aN
\,\Big|\,\tilde\tau\right)\,,
\qquad 1\leq j\leq N\,,\quad 0\leq k<N\,.
  }
 \end{array}
 \eq
The superscript $(k)$ denotes differentiation with respect to the theta
function argument. Let $\mathcal E_N$ be the set of arrays
 \beq\label{q730}
 \begin{array}{c}
  \displaystyle{
\varepsilon_{ij}\in\{0,1\}\,,\qquad
\varepsilon_{ii}=0\,,\qquad
\varepsilon_{ij}+\varepsilon_{ji}\leq1\,.
  }
 \end{array}
 \eq
For each unordered pair $\{i,j\}$, there are three possibilities:
$(\varepsilon_{ij},\varepsilon_{ji})=(0,0),(1,0),(0,1)$.
Set
 \beq\label{q731}
 \begin{array}{c}
  \displaystyle{
d_i(\varepsilon)=\sum_{j\neq i}\varepsilon_{ij}\,,\qquad
|\varepsilon|=\sum_{i=1}^{N}d_i(\varepsilon)\,.
  }
 \end{array}
 \eq
Write
 \beq\label{q727}
 \begin{array}{c}
  \displaystyle{
C_r^{(N)}=
e^{\frac{2\pi\imath rP}{Nc}-\pi\imath r\tilde\tau}
\frac{\vartheta(\frac12\mid N\tilde\tau)}
{\vartheta(\frac12+r\tilde\tau\mid N\tilde\tau)}\,,
\qquad 1\leq r<N\,.
  }
 \end{array}
 \eq
and
 \beq\label{q732}
 \begin{array}{c}
  \displaystyle{
F_a^{(N)}=
\sum_{\varepsilon\in\mathcal E_N}
(-\eta)^{|\varepsilon|}
\left(\prod_{i\neq j}\frac{1}{(q_i-q_j)^{\varepsilon_{ij}}}\right)
\prod_{i=1}^{N}f_{i,d_i(\varepsilon)}^{[a]}\,.
  }
 \end{array}
 \eq
All sums in this expression are finite, and the derivatives have order
at most $N-1$. The degree in $\eta$ does not exceed $N(N-1)/2$.
With $z_j^{[a]}=p_j/c-P/(Nc)-1/2+a/N$, the equivalent determinant
representation is (see also \cite[Theorem~2.2]{GZ})
 \beq\label{q7321}
 \begin{array}{c}
  \displaystyle{
F_a^{(N)}=
\frac{1}{\prod\limits_{i<j}(q_j-q_i)}
\det_{1\leq i,j\leq N}\left[
\sum_{k=0}^{i-1}\binom{i-1}{k}q_j^{i-1-k}(-\eta)^k
\vartheta^{(k)}(z_j^{[a]}\mid\tilde\tau)\right]\,.
  }
 \end{array}
 \eq
An explicit formula for all Hamiltonians is
 \beq\label{q736}
 \begin{array}{c}
  \displaystyle{
H_r^{\rm rat}=C_r^{(N)}
\frac{\sum\limits_{a=0}^{N-1}(-1)^a\zeta_N^{-ra}F_a^{(N)}}
{\sum\limits_{a=0}^{N-1}(-1)^aF_a^{(N)}}\,,
\qquad 1\leq r<N\,,\qquad H_N^{\rm rat}=e^{2\pi\imath P/c}\,,
  }
 \end{array}
 \eq
where $\zeta_N$ is the root of unity
 \beq\label{q7361}
 \begin{array}{c}
  \displaystyle{
\zeta_N=\exp\Big(\frac{2\pi\imath}{N}\Big)\,.
  }
 \end{array}
 \eq
Formulas (\ref{q729})--(\ref{q732}) and (\ref{q736})
involve only ordinary one-dimensional theta functions, their derivatives
and rational functions of the coordinates.

As $\operatorname{Im}\tilde\tau\rightarrow+\infty$, or equivalently
$\omega\rightarrow0$, only the arrays with $n_j\in\{0,1\}$ survive in
(\ref{q717}):
 \beq\label{q737}
 \begin{array}{c}
  \displaystyle{
\lim_{\omega\rightarrow0}H_r^{\rm rat}
=H_r^{{\rm RS},{\rm rat}}
=\sum_{\substack{J\subset\{1,\ldots,N\}\\ |J|=r}}
e^{\frac{2\pi\imath}{c}\sum_{i\in J}p_i}
\prod_{\substack{i\in J\\j\notin J}}
\frac{q_{ij}-2\pi\imath\eta}{q_{ij}}\,,
\qquad 1\leq r\leq N\,.
  }
 \end{array}
 \eq
These are the standard Hamiltonians of the rational
Ruijsenaars--Schneider system \cite{RS} with coupling constant
$\gamma=-2\pi\imath\eta$.

\paragraph{Example: \texorpdfstring{$N=2$}{N = 2}.}
Set $N=2$ in (\ref{q729}) and write
$f_j^{[a]}=f_{j,0}^{[a]}$, $f_j^{[a]\prime}=f_{j,1}^{[a]}$.
For each $a=0,1$, formula (\ref{q732}) contains three terms:
 \beq\label{q739}
 \begin{array}{c}
  \displaystyle{
F_a^{(2)}=f_1^{[a]}f_2^{[a]}
-\frac{\eta}{q_{12}}
\left(f_1^{[a]\prime}f_2^{[a]}-f_1^{[a]}f_2^{[a]\prime}\right)\,.
  }
 \end{array}
 \eq
All functions here are given explicitly by
 \beq\label{q7391}
 \begin{array}{c}
  \displaystyle{
f_1^{[0]}=\vartheta\left(\frac{p_1-p_2}{2c}-\frac12
\,\Big|\,\tilde\tau\right)\,,\qquad
f_2^{[0]}=\vartheta\left(\frac{p_2-p_1}{2c}-\frac12
\,\Big|\,\tilde\tau\right)\,,
  }
 \\ \ \\
  \displaystyle{
f_1^{[1]}=\vartheta\left(\frac{p_1-p_2}{2c}
\,\Big|\,\tilde\tau\right)\,,\qquad
f_2^{[1]}=\vartheta\left(\frac{p_2-p_1}{2c}
\,\Big|\,\tilde\tau\right)\,.
  }
 \end{array}
 \eq
Primes denote derivatives of the theta function with respect to its
argument. Thus (\ref{q736}) takes the form
 \beq\label{q740}
 \begin{array}{c}
  \displaystyle{
H_1^{\rm rat}=
e^{\pi\imath P/c-\pi\imath\tilde\tau}
\frac{\vartheta(\frac12\mid2\tilde\tau)}
{\vartheta(\frac12+\tilde\tau\mid2\tilde\tau)}
\frac{F_0^{(2)}+F_1^{(2)}}{F_0^{(2)}-F_1^{(2)}}\,,
\qquad H_2^{\rm rat}=e^{2\pi\imath P/c}\,.
  }
 \end{array}
 \eq
The same Hamiltonian can be written as
 \beq\label{q742}
 \begin{array}{c}
  \displaystyle{
H_1^{\rm rat}=
e^{\pi\imath(p_1+p_2)/c-\pi\imath\tilde\tau/2}
\frac{
\theta_2(\frac{p_1-p_2}{c}\mid2\tilde\tau)
-\frac{2\eta}{q_1-q_2}
\theta_2'(\frac{p_1-p_2}{c}\mid2\tilde\tau)
}{
\theta_3(\frac{p_1-p_2}{c}\mid2\tilde\tau)
-\frac{2\eta}{q_1-q_2}
\theta_3'(\frac{p_1-p_2}{c}\mid2\tilde\tau)
}\,.
  }
 \end{array}
 \eq
Here $\theta_2(z|\tau_0)=\sum_{n\in\mZ}e^{\pi\imath\tau_0(n+1/2)^2+2\pi\imath(n+1/2)z}$
and $\theta_3(z|\tau_0)=\sum_{n\in\mZ}e^{\pi\imath\tau_0n^2+2\pi\imath nz}$
are the standard Jacobi theta functions.
\paragraph{Example: \texorpdfstring{$N=3$}{N = 3}.}
For $a=0,1,2$, write
 \beq\label{q744}
 \begin{array}{c}
  \displaystyle{
f_j^{[a]}=\vartheta\left(
\frac{p_j}{c}-\frac{p_1+p_2+p_3}{3c}-\frac12+\frac a3
\,\Big|\,\tilde\tau\right)\,,\qquad j=1,2,3\,.
  }
 \end{array}
 \eq
Primes again denote derivatives of the theta function with respect to
its argument. Formula (\ref{q732}) gives
 \beq\label{q745}
 \begin{array}{c}
  \displaystyle{
F_a^{(3)}=f_1^{[a]}f_2^{[a]}f_3^{[a]}
-\eta\sum_{1\leq i<j\leq3}
\frac{(f_i^{[a]\prime}f_j^{[a]}-f_i^{[a]}f_j^{[a]\prime})f_k^{[a]}}{q_{ij}}+
\eta^2\sum_{i=1}^{3}
\frac{f_i^{[a]\prime\prime}f_j^{[a]}f_k^{[a]}
+2f_i^{[a]}f_j^{[a]\prime}f_k^{[a]\prime}}{q_{ij}q_{ik}}-
  }
 \\ \ \\
  \displaystyle{
-\eta^3\sum_{i=1}^{3}
\frac{f_i^{[a]\prime\prime}(f_j^{[a]\prime}f_k^{[a]}
-f_j^{[a]}f_k^{[a]\prime})}{q_{ij}q_{ik}q_{jk}}\,.
  }
 \end{array}
 \eq
In the first sum, $k$ is the remaining index.
In the second and third sums,
$\{j,k\}=\{1,2,3\}\setminus\{i\}$.
The order of $j,k$ is immaterial. Set
 \beq\label{q746}
 \begin{array}{c}
  \displaystyle{
\zeta=e^{2\pi\imath/3}\,,\qquad
C_r^{(3)}=
e^{\frac{2\pi\imath r(p_1+p_2+p_3)}{3c}-\pi\imath r\tilde\tau}
\frac{\vartheta(\frac12\mid3\tilde\tau)}
{\vartheta(\frac12+r\tilde\tau\mid3\tilde\tau)}\,,
\quad r=1,2\,.
  }
 \end{array}
 \eq
The three Hamiltonians are
 \beq\label{q747}
 \begin{array}{c}
  \displaystyle{
H_1^{\rm rat}=C_1^{(3)}
\frac{F_0^{(3)}-\zeta^2F_1^{(3)}+\zeta F_2^{(3)}}
{F_0^{(3)}-F_1^{(3)}+F_2^{(3)}}\,,
\qquad
H_2^{\rm rat}=C_2^{(3)}
\frac{F_0^{(3)}-\zeta F_1^{(3)}+\zeta^2F_2^{(3)}}
{F_0^{(3)}-F_1^{(3)}+F_2^{(3)}}
  }
 \end{array}
 \eq
and $H_3^{\rm rat}=e^{2\pi\imath(p_1+p_2+p_3)/c}$.

\subsection{Trigonometric dependence on coordinates}
Set
 \beq\label{q752}
 \begin{array}{c}
  \displaystyle{
x_j=e^{q_j}\,,\qquad t=e^{-2\pi\imath\eta}\,,\qquad
P_\eta=\frac Pc-\frac{\eta N(N-1)}2\,.
  }
 \end{array}
 \eq
As in (\ref{q716}), introduce the expansion
 \beq\label{q753}
 \begin{array}{c}
  \displaystyle{
\mathcal O_{\rm trig}(\lambda):=O'_{\rm trig}(u)
=\sum_{r\in\mZ}(-\lambda)^r I_r^{\rm trig}\,,\qquad
\lambda=e^{2\pi\imath u}\,.
  }
 \end{array}
 \eq
Equation (\ref{q0069}) with $\gamma=-2\pi\imath\eta$ gives
 \beq\label{q754}
 \begin{array}{c}
  \displaystyle{
I_r^{\rm trig}=
\sum_{\substack{n_1,\ldots,n_N\in\mZ\\ n_1+\cdots+n_N=r}}
\omega^{\frac12(\sum_jn_j^2-r)}
e^{\frac{2\pi\imath}{c}\sum_jn_jp_j}
\prod_{i<j}\frac{t^{n_i}x_i-t^{n_j}x_j}{x_i-x_j}\,.
  }
 \end{array}
 \eq
Set
 \beq\label{q7541}
 \begin{array}{c}
  \displaystyle{
H_r^{\rm trig}=\frac{I_r^{\rm trig}}{I_0^{\rm trig}}\,,\qquad
r\in\mZ\,,\qquad H_0^{\rm trig}=1\,.
  }
 \end{array}
 \eq
Here the sign $(-1)^r$ again comes from expanding in $(-\lambda)^r$,
with $\lambda=\kappa\lambda_0$ as in Section~\ref{sec2}.
Shifting all indices $n_j$ in (\ref{q754}) by one gives
$I_{r+N}^{\rm trig}=\omega^r e^{2\pi\imath P_\eta}I_r^{\rm trig}$ and
$H_N^{\rm trig}=e^{2\pi\imath P_\eta}$.
Thus all coefficients are expressed in terms of
$H_1^{\rm trig},\ldots,H_N^{\rm trig}$:
 \beq\label{q755}
 \begin{array}{c}
  \displaystyle{
H_{r+kN}^{\rm trig}
=\omega^{kr+Nk(k-1)/2}(H_N^{\rm trig})^kH_r^{\rm trig}\,,
\qquad 0\leq r<N\,,\quad k\in\mZ\,.
  }
 \end{array}
 \eq
The relation to the generating function (\ref{q805}) is
 \beq\label{q7551}
 \begin{array}{c}
  \displaystyle{
e^{\pi\imath Nu}\mathcal H^{\rm trig}(u)
=\frac{\mathcal O_{\rm trig}(e^{2\pi\imath u})}
{\mathcal O_{\rm trig}(1)}
=\sum_{r\in\mZ}(-1)^r A_r^{\rm trig}e^{2\pi\imath ru}\,,
\quad
A_r^{\rm trig}=\frac{I_r^{\rm trig}}{\mathcal O_{\rm trig}(1)}\,,
\quad H_r^{\rm trig}=\frac{A_r^{\rm trig}}{A_0^{\rm trig}}\,.
  }
 \end{array}
 \eq
For $a=0,\ldots,N-1$, set
 \beq\label{q756}
 \begin{array}{c}
  \displaystyle{
z_j^{[a]}=\frac{p_j}{c}-\frac{P_\eta}{N}-\frac12+\frac aN
=\frac{p_j}{c}-\frac{P}{Nc}-\frac12+\frac aN
+\frac{N-1}{2}\eta\,,\qquad 1\leq j\leq N
  }
 \end{array}
 \eq
and
 \beq\label{q757}
 \begin{array}{c}
  \displaystyle{
f_{j,k}^{[a],{\rm trig}}
=\frac1{\eta^k}\sum_{\ell=0}^{k}(-1)^\ell\binom{k}{\ell}
\vartheta\left(z_j^{[a]}-\ell\eta\,\Big|\,\tilde\tau\right)\,,
\qquad 0\leq k<N\,.
  }
 \end{array}
 \eq
At $\eta=0$, the expressions in (\ref{q757}) are understood by
holomorphic continuation, with
$f_{j,k}^{[a],{\rm trig}}\big|_{\eta=0}
=\vartheta^{(k)}\left(
\frac{p_j}{c}-\frac{P}{Nc}-\frac12+\frac aN
\,\Big|\,\tilde\tau\right)$.
Here $\vartheta^{(k)}$ denotes the $k$-th derivative with respect
to the first argument.
Write
 \beq\label{q759}
 \begin{array}{c}
  \displaystyle{
C_r^{(N),{\rm trig}}=
e^{\frac{2\pi\imath rP_\eta}{N}-\pi\imath r\tilde\tau}
\frac{\vartheta(\frac12\mid N\tilde\tau)}
{\vartheta(\frac12+r\tilde\tau\mid N\tilde\tau)}\,,
\qquad 1\leq r<N\,.
  }
 \end{array}
 \eq
Keeping the set $\mathcal E_N$ and notation $d_i(\varepsilon)$,
$|\varepsilon|$ from (\ref{q730})--(\ref{q731}), define
 \beq\label{q758}
 \begin{array}{c}
  \displaystyle{
F_a^{(N),{\rm trig}}=
\sum_{\varepsilon\in\mathcal E_N}
(-\eta)^{|\varepsilon|}
\left(\prod_{i\neq j}
\left(\frac{x_i}{x_i-x_j}\right)^{\varepsilon_{ij}}\right)
\prod_{i=1}^{N}f_{i,d_i(\varepsilon)}^{[a],{\rm trig}}\,.
  }
 \end{array}
 \eq
Equivalently, with $z_j^{[a]}$ as in (\ref{q756}), one has
(see also \cite[Theorem~2.1]{GZ})
 \beq\label{q7581}
 \begin{array}{c}
  \displaystyle{
F_a^{(N),{\rm trig}}=
\frac{1}{\prod\limits_{i<j}(x_j-x_i)}
\det_{1\leq i,j\leq N}\left[
x_j^{i-1}\vartheta\bigl(z_j^{[a]}-(i-1)\eta\mid\tilde\tau\bigr)
\right]\,.
  }
 \end{array}
 \eq
An explicit formula for all Hamiltonians is
 \beq\label{q760}
 \begin{array}{c}
  \displaystyle{
H_r^{\rm trig}=C_r^{(N),{\rm trig}}
\frac{\sum\limits_{a=0}^{N-1}(-1)^a\zeta_N^{-ra}
F_a^{(N),{\rm trig}}}
{\sum\limits_{a=0}^{N-1}(-1)^aF_a^{(N),{\rm trig}}}\,,
\qquad 1\leq r<N\,,\qquad
H_N^{\rm trig}=t^{N(N-1)/2}e^{2\pi\imath P/c}\,,
  }
 \end{array}
 \eq
where $\zeta_N$ is defined in (\ref{q7361}).
Formulas (\ref{q756})--(\ref{q760}) involve only finite sums of products
of ordinary one-dimensional theta functions of shifted momenta, without
derivatives, with coefficients rational in $x_j=e^{q_j}$.

As $\operatorname{Im}\tilde\tau\rightarrow+\infty$, or equivalently
$\omega\rightarrow0$, only the arrays with $n_j\in\{0,1\}$ survive in
(\ref{q754}):
 \beq\label{q768}
 \begin{array}{c}
  \displaystyle{
\lim_{\omega\rightarrow0}H_r^{\rm trig}
=H_r^{{\rm RS},{\rm trig}}
=t^{r(r-1)/2}
\sum_{\substack{J\subset\{1,\ldots,N\}\\ |J|=r}}
e^{\frac{2\pi\imath}{c}\sum_{i\in J}p_i}
\prod_{\substack{i\in J\\j\notin J}}
\frac{t x_i-x_j}{x_i-x_j}\,,\qquad 1\leq r\leq N\,.
  }
 \end{array}
 \eq
These are the Hamiltonians of the trigonometric Ruijsenaars--Schneider
system \cite{RS} coming from the generating function
(\ref{q0069}).

\paragraph{Example: \texorpdfstring{$N=2$}{N = 2}.}
For brevity, write $f_{j,k}^{[a]}=f_{j,k}^{[a],{\rm trig}}$ in this example.
For each $a=0,1$, formula (\ref{q758}) contains three terms:
 \beq\label{q766}
 \begin{array}{c}
  \displaystyle{
F_a^{(2),{\rm trig}}=f_{1,0}^{[a]}f_{2,0}^{[a]}
-\frac{\eta}{x_1-x_2}
\left(x_1f_{1,1}^{[a]}f_{2,0}^{[a]}
-x_2f_{1,0}^{[a]}f_{2,1}^{[a]}\right)\,.
  }
 \end{array}
 \eq
All functions appearing here are given explicitly by
 \beq\label{q7661}
 \begin{array}{c}
  \displaystyle{
f_{1,0}^{[a]}=\vartheta\left(
\frac{p_1-p_2}{2c}-\frac12+\frac a2+\frac\eta2
\,\Big|\,\tilde\tau\right)\,,\qquad
f_{2,0}^{[a]}=\vartheta\left(
\frac{p_2-p_1}{2c}-\frac12+\frac a2+\frac\eta2
\,\Big|\,\tilde\tau\right)\,,
  }
 \\ \ \\
  \displaystyle{
f_{1,1}^{[a]}=\frac1\eta\left(
\vartheta\left(\frac{p_1-p_2}{2c}-\frac12+\frac a2+\frac\eta2
\,\Big|\,\tilde\tau\right)
-\vartheta\left(\frac{p_1-p_2}{2c}-\frac12+\frac a2-\frac\eta2
\,\Big|\,\tilde\tau\right)\right)\,,
  }
 \\ \ \\
  \displaystyle{
f_{2,1}^{[a]}=\frac1\eta\left(
\vartheta\left(\frac{p_2-p_1}{2c}-\frac12+\frac a2+\frac\eta2
\,\Big|\,\tilde\tau\right)
-\vartheta\left(\frac{p_2-p_1}{2c}-\frac12+\frac a2-\frac\eta2
\,\Big|\,\tilde\tau\right)\right)\,.
  }
 \end{array}
 \eq
Thus (\ref{q760}) takes the form
 \beq\label{q767}
 \begin{array}{c}
  \displaystyle{
H_1^{\rm trig}=
e^{\pi\imath(P/c-\eta)-\pi\imath\tilde\tau}
\frac{\vartheta(\frac12\mid2\tilde\tau)}
{\vartheta(\frac12+\tilde\tau\mid2\tilde\tau)}
\frac{F_0^{(2),{\rm trig}}+F_1^{(2),{\rm trig}}}
{F_0^{(2),{\rm trig}}-F_1^{(2),{\rm trig}}}\,,\qquad
H_2^{\rm trig}=t e^{2\pi\imath P/c}\,.
  }
 \end{array}
 \eq
The same Hamiltonian can be written as
 \beq\label{q7671}
 \begin{array}{c}
  \displaystyle{
H_1^{\rm trig}=
e^{\pi\imath(p_1+p_2)/c-\pi\imath\eta-\pi\imath\tilde\tau/2}
\frac{
x_1\theta_2(\frac{p_1-p_2}{c}-\eta\mid2\tilde\tau)
-x_2\theta_2(\frac{p_1-p_2}{c}+\eta\mid2\tilde\tau)
}{
x_1\theta_3(\frac{p_1-p_2}{c}-\eta\mid2\tilde\tau)
-x_2\theta_3(\frac{p_1-p_2}{c}+\eta\mid2\tilde\tau)
}\,,
  }
 \end{array}
 \eq
which is similar to the expression given in \cite{KS}.

\paragraph{Example: \texorpdfstring{$N=3$}{N = 3}.}
As in the preceding example, write
$f_{j,k}^{[a]}=f_{j,k}^{[a],{\rm trig}}$.
For $a=0,1,2$ and $j=1,2,3$, set
 \beq\label{q774}
 \begin{array}{c}
  \displaystyle{
z_j^{[a]}=\frac{p_j}{c}-\frac{p_1+p_2+p_3}{3c}
-\frac12+\frac a3+\eta\,.
  }
 \end{array}
 \eq
All functions $f_{j,k}^{[a]}$ are given explicitly by
 \beq\label{q775}
 \begin{array}{c}
  \displaystyle{
f_{j,0}^{[a]}=\vartheta(z_j^{[a]}\mid\tilde\tau)\,,\qquad
f_{j,1}^{[a]}=\frac{
\vartheta(z_j^{[a]}\mid\tilde\tau)
-\vartheta(z_j^{[a]}-\eta\mid\tilde\tau)}{\eta}\,,
  }
 \\ \ \\
  \displaystyle{
f_{j,2}^{[a]}=\frac{
\vartheta(z_j^{[a]}\mid\tilde\tau)
-2\vartheta(z_j^{[a]}-\eta\mid\tilde\tau)
+\vartheta(z_j^{[a]}-2\eta\mid\tilde\tau)}{\eta^2}\,.
  }
 \end{array}
 \eq
Formula (\ref{q758}) gives
 \beq\label{q776}
 \begin{array}{c}
  \displaystyle{
F_a^{(3),{\rm trig}}=f_{1,0}^{[a]}f_{2,0}^{[a]}f_{3,0}^{[a]}
-\eta\sum_{1\leq i<j\leq3}
\frac{(x_if_{i,1}^{[a]}f_{j,0}^{[a]}
-x_jf_{i,0}^{[a]}f_{j,1}^{[a]})f_{k,0}^{[a]}}{x_i-x_j}+
  }
 \\ \ \\
  \displaystyle{
+\eta^2\sum_{i=1}^{3}
\frac{x_i^2f_{i,2}^{[a]}f_{j,0}^{[a]}f_{k,0}^{[a]}
+2x_jx_kf_{i,0}^{[a]}f_{j,1}^{[a]}f_{k,1}^{[a]}}
{(x_i-x_j)(x_i-x_k)}
-\eta^3\sum_{i=1}^{3}
\frac{x_i^2f_{i,2}^{[a]}
(x_jf_{j,1}^{[a]}f_{k,0}^{[a]}-x_kf_{j,0}^{[a]}f_{k,1}^{[a]})}
{(x_i-x_j)(x_i-x_k)(x_j-x_k)}\,.
  }
 \end{array}
 \eq
In the first sum, $k$ is the remaining index.
In the second and third sums,
$\{j,k\}=\{1,2,3\}\setminus\{i\}$.
The order of $j,k$ is immaterial. Set
 \beq\label{q777}
 \begin{array}{c}
  \displaystyle{
\zeta=e^{2\pi\imath/3}\,,\qquad
C_r^{(3),{\rm trig}}=
e^{\frac{2\pi\imath r(p_1+p_2+p_3)}{3c}
-2\pi\imath r\eta-\pi\imath r\tilde\tau}
\frac{\vartheta(\frac12\mid3\tilde\tau)}
{\vartheta(\frac12+r\tilde\tau\mid3\tilde\tau)}\,,
\quad r=1,2\,.
  }
 \end{array}
 \eq
The three Hamiltonians are
 \beq\label{q778}
 \begin{array}{c}
  \displaystyle{
H_1^{\rm trig}=C_1^{(3),{\rm trig}}
\frac{F_0^{(3),{\rm trig}}-\zeta^2F_1^{(3),{\rm trig}}
+\zeta F_2^{(3),{\rm trig}}}
{F_0^{(3),{\rm trig}}-F_1^{(3),{\rm trig}}+F_2^{(3),{\rm trig}}}\,,
  }
 \\ \ \\
  \displaystyle{
H_2^{\rm trig}=C_2^{(3),{\rm trig}}
\frac{F_0^{(3),{\rm trig}}-\zeta F_1^{(3),{\rm trig}}
+\zeta^2F_2^{(3),{\rm trig}}}
{F_0^{(3),{\rm trig}}-F_1^{(3),{\rm trig}}+F_2^{(3),{\rm trig}}}\,,
\qquad H_3^{\rm trig}=t^3e^{2\pi\imath(p_1+p_2+p_3)/c}\,.
  }
 \end{array}
 \eq
The two nontrivial Hamiltonians can also be written as
 \beq\label{q7781}
 \begin{array}{c}
  \displaystyle{
H_1^{\rm trig}
=e^{2\pi\imath p_3/c}\frac{\mathcal T_1}{\mathcal T_0},
\qquad
H_2^{\rm trig}
=e^{2\pi\imath(p_1+p_2)/c-6\pi\imath\eta}
\frac{\mathcal T_{-1}}{\mathcal T_0}\,.
  }
 \end{array}
 \eq
The functions $\mathcal T_s$ are given by
\beq\label{q7782}
\begin{array}{c}
\displaystyle{
\mathcal T_s=\sum_{\alpha=2,3}\Biggl\{
\left[x_1\theta_\alpha\!\left(\frac{p_1-p_2}{c}-\eta\,\Big|\,2\widetilde\tau\right)
     -x_2\theta_\alpha\!\left(\frac{p_1-p_2}{c}+\eta\,\Big|\,2\widetilde\tau\right)\right]\times{}}\\ \ \\
\displaystyle{
{}\times\left[x_1x_2\theta_\alpha\!\left(\frac{p_1+p_2-2p_3}{c}-2s\widetilde\tau-3\eta\,\Big|\,6\widetilde\tau\right)
     +t^{2s}x_3^2\theta_\alpha\!\left(\frac{p_1+p_2-2p_3}{c}-2s\widetilde\tau+3\eta\,\Big|\,6\widetilde\tau\right)\right]+}\\ \ \\
\displaystyle{
+t^s x_3\left[x_2^2\theta_\alpha\!\left(\frac{p_1\!-\!p_2}{c}+2\eta\,\Big|\,2\widetilde\tau\right)
           -x_1^2\theta_\alpha\!\left(\frac{p_1\!-\!p_2}{c}-2\eta\,\Big|\,2\widetilde\tau\right)\right]
\theta_\alpha\!\left(\frac{p_1\!+\!p_2\!-\!2p_3}{c}-2s\widetilde\tau\,\Big|\,6\widetilde\tau\right)\Biggr\}\,,
}
\end{array}
\eq
where $s=0,\pm1$.
Here $H_3$ depends only on $P$. After reduction by translations at fixed $P$,
the two remaining Hamiltonians satisfy
$\{H_1^{\rm trig},H_2^{\rm trig}\}=0$.
The rational counterpart is $\{H_1^{\rm rat},H_2^{\rm rat}\}=0$
for the Hamiltonians (\ref{q747}). Both follow from (\ref{q714}) and
the Fourier coefficient argument in Section~\ref{sec7}.

\subsection{Derivation of the finite formulas}

The formulas (\ref{q736}) and (\ref{q760}) admit a common derivation.
Set ${\bar P}=P/c$ in the rational case and ${\bar P}=P_\eta$ in the trigonometric
case, and write $F_a$, $I_r$ and $\mathcal O$ for the corresponding
quantities. For $0\leq a<N$, set
 \beq\label{q780}
 \begin{array}{c}
  \displaystyle{
z_j^{[a]}=\frac{p_j}{c}-\frac{{\bar P}}{N}-\frac12+\frac aN\,,
\qquad 1\leq j\leq N\,,
\qquad
\lambda_a=e^{2\pi\imath(z_j^{[a]}-p_j/c)}
=-e^{-2\pi\imath{\bar P}/N}\zeta_N^a\,.
  }
 \end{array}
 \eq
For independent variables $z_1,\ldots,z_N$, define the commuting
operators
 \beq\label{q781}
 \begin{array}{c}
  \displaystyle{
\mathcal D_q=\prod_{i<j}
\left[1-\frac{\eta}{q_i-q_j}
(\partial_{z_i}-\partial_{z_j})\right]\,,\qquad
\Delta_i=\frac{1-e^{-\eta\partial_{z_i}}}{\eta}\,,
  }
 \\ \ \\
  \displaystyle{
\mathcal D_x^{\rm trig}
=\prod_{i<j}\left[
1-\eta\frac{x_i}{x_i-x_j}\Delta_i
-\eta\frac{x_j}{x_j-x_i}\Delta_j\right]
=\prod_{i<j}
\frac{x_i e^{-\eta\partial_{z_i}}-x_j e^{-\eta\partial_{z_j}}}
{x_i-x_j}\,.
  }
 \end{array}
 \eq
Here $q_i$ and $x_i$ are parameters. Expanding either product and then
setting $z_j=z_j^{[a]}$ gives precisely (\ref{q732}) or (\ref{q758}).
Indeed, the three terms in each factor correspond to
$(\varepsilon_{ij},\varepsilon_{ji})=(0,0),(1,0),(0,1)$, and the
number of derivatives or differences acting on the $i$-th theta
function is $d_i(\varepsilon)$. In the trigonometric case,
$\Delta_i^k\vartheta(z_i^{[a]})=f_{i,k}^{[a],{\rm trig}}$ by
(\ref{q757}).

By (\ref{q102}), the Fourier modes of $\vartheta(z)$ are proportional
to $e^{2\pi\imath(n-1/2)z}$. On a product of these modes,
$\partial_{z_i}-\partial_{z_j}$ acts by $2\pi\imath(n_i-n_j)$.
Each factor of $\mathcal D_x^{\rm trig}$ acts by
$t^{-1/2}(t^{n_i}x_i-t^{n_j}x_j)/(x_i-x_j)$, where
$t^\beta=e^{-2\pi\imath\eta\beta}$.
Thus the operators reproduce the interactions in (\ref{q717}) and
(\ref{q754}). The extra factor $t^{-N(N-1)/4}$ in the trigonometric
case combines with $e^{-\pi\imath P/c}$ into $e^{-\pi\imath P_\eta}$.
Writing $\mathcal D$ for the appropriate operator, one obtains
 \beq\label{q782}
 \begin{array}{c}
  \displaystyle{
\left.\mathcal D\prod_{j=1}^N\vartheta(z_j)
\right|_{z_j=u+p_j/c}
=\imath^N e^{\pi\imath N\tilde\tau/4-\pi\imath(Nu+{\bar P})}
\mathcal O(e^{2\pi\imath u})\,.
  }
 \end{array}
 \eq
Termwise differentiation is justified by the locally uniform
convergence of the theta series and their derivatives.
By (\ref{q780}), the difference $z_j^{[a]}-p_j/c$ is independent of $j$.
Setting $u=z_j^{[a]}-p_j/c$ in (\ref{q782}) gives
$Nu+{\bar P}=a-N/2$ and $e^{2\pi\imath u}=\lambda_a$. Hence
 \beq\label{q783}
 \begin{array}{c}
  \displaystyle{
F_a=(-1)^{N+a}e^{\pi\imath N\tilde\tau/4}
\mathcal O(\lambda_a)\,.
  }
 \end{array}
 \eq
On the other hand, shifting all summation indices $n_j$ by
$k\in\mZ$ in (\ref{q717}) or (\ref{q754}) yields
 \beq\label{q784}
 \begin{array}{c}
  \displaystyle{
I_{r+kN}
=\omega^{kr+Nk(k-1)/2}e^{2\pi\imath k{\bar P}}I_r\,,
\qquad 0\leq r<N\,,\quad k\in\mZ\,.
  }
 \end{array}
 \eq
The roots of unity filter the entire class of indices $r+kN$.
Using (\ref{q784}) to express these coefficients through $I_r$ gives
 \beq\label{q785}
 \begin{array}{c}
  \displaystyle{
\frac1N\sum_{a=0}^{N-1}\zeta_N^{-ra}\mathcal O(\lambda_a)
=\sum_{k\in\mZ}e^{-2\pi\imath(r+kN){\bar P}/N}I_{r+kN}=
  }
 \\ \ \\
  \displaystyle{
=e^{-2\pi\imath r{\bar P}/N}I_r
\sum_{k\in\mZ}\omega^{kr+Nk(k-1)/2}\,.
  }
 \end{array}
 \eq
The factors $e^{-2\pi\imath k{\bar P}}$ and $e^{2\pi\imath k{\bar P}}$ cancel
because of the choice of $\lambda_a$. The remaining sum is
 \beq\label{q786}
 \begin{array}{c}
  \displaystyle{
\sum_{k\in\mZ}\omega^{kr+Nk(k-1)/2}
=e^{-\pi\imath N\tilde\tau/4+\pi\imath r\tilde\tau}
\vartheta\left(\frac12+r\tilde\tau\,\Big|\,N\tilde\tau\right)\,.
  }
 \end{array}
 \eq
Combining (\ref{q783}), (\ref{q785}) and (\ref{q786}), one finds
 \beq\label{q787}
 \begin{array}{c}
  \displaystyle{
\sum_{a=0}^{N-1}(-1)^a\zeta_N^{-ra}F_a
=N(-1)^N I_r e^{-2\pi\imath r{\bar P}/N+\pi\imath r\tilde\tau}
\vartheta\left(\frac12+r\tilde\tau\,\Big|\,N\tilde\tau\right)\,.
  }
 \end{array}
 \eq
Dividing (\ref{q787}) by its value at $r=0$ gives (\ref{q736}) and
(\ref{q760}), including the factors (\ref{q727}) and (\ref{q759}).
The relation $H_N=e^{2\pi\imath{\bar P}}$ follows from (\ref{q784}) with
$r=0$, $k=1$. The theta factors in (\ref{q787}) are nonzero for
$0\leq r<N$, since $1/2+r\tilde\tau$ does not belong to
$\mZ+N\tilde\tau\mZ$. In particular, the denominator of each finite
formula is $N(-1)^N\vartheta(1/2\mid N\tilde\tau)I_0$.
The resulting formulas hold wherever the original expressions are
regular and $I_0\neq0$, and extend as meromorphic identities.

%%%%%%%%%%%%%%%%%%%%%%%%%%%%%%%%%%%%%%%%%%%%%%%%%%%%%%%%%%

\subsection*{Acknowledgments}
We are grateful to A. Grekov, A. Mironov and V. Rubtsov for useful discussions.
We are also grateful to V. Rubtsov for sending us
his manuscript \cite{GR}.

This work was supported by the Russian Science Foundation under grant no. 25-11-00081,\\
https://rscf.ru/en/project/25-11-00081/ and carried out at the Steklov Mathematical Institute of the Russian Academy of Sciences.

During the preparation of this work, the author used ChatGPT for language, grammar and editorial
refinement, typographical and presentational corrections, LaTeX assistance, and supplementary checking
for possible errors and gaps. After using this tool, the author reviewed and edited the content as needed
and takes full responsibility for the content of the published article.

\begin{footnotesize}

\end{footnotesize}

\end{document}